\documentclass{aa}
\usepackage[LGR,T1]{fontenc}   
\usepackage{textalpha}         
\usepackage{CJKutf8}           
\usepackage[varg]{txfonts}
\usepackage{orcidlink}
\usepackage{amsmath, multirow}
\usepackage{longtable}
\usepackage{mathrsfs}

\usepackage[scr=rsfs,cal=boondox]{mathalfa}
\usepackage{threeparttable}
\usepackage[many]{tcolorbox}
\usepackage{xcolor}
\usepackage{colortbl}
\usepackage{stfloats}

\definecolor{rowgray}{gray}{0.93}
\definecolor{rowpink}{rgb}{1.0, 0.91, 0.95}
\newcommand{\HeI}{He\,\textsc{i}}

\newcommand{\Rp}{R_{\rm p}}

\newcommand{\mdot}{\dot{M}}

\bibpunct{(}{)}{;}{a}{}{,}
\begin{document}
\title{Molecular escape from sub-Neptune atmospheres constrained by JWST and \HeI\ \textcolor{black}{$\lambda$}10830\,\AA}

\author{Anna Ruth Taylor\orcidlink{0009-0003-5882-9663}\inst{1} \and Tommi T. Koskinen\orcidlink{0000-0003-3071-8358}\inst{1} \and Chenliang Huang \begin{CJK*}{UTF8}{gbsn}(黄辰亮)\end{CJK*} \orcidlink{0000-0001-9446-6853}\inst{2} \and Panayotis Lavvas \orcidlink{0000-0002-5360-3660}\inst{3,4}}

\institute{
Lunar and Planetary Laboratory, University of Arizona, Tucson, AZ 85721, USA\label{inst1}
\and
Shanghai Astronomical Observatory, Chinese Academy of Sciences, Shanghai 200030, China\label{inst2}
\and
Laboratoire Environnements et Atmosph\`eres Terrestres et Plan\'etaires, Universit\'e de Reims Champagne-Ardenne, Reims, France\label{inst3}
\and
Institut d'Astrophysique de Paris, UMR CNRS 7095, Paris, France\label{inst4}
}

\abstract{Sub-Neptunes orbiting M dwarfs are increasingly found to host metal-enriched, water-bearing atmospheres, in which molecules can survive to the low pressures where an escaping wind is launched. We present hydrodynamic escape simulations for three \textcolor{black}{M-dwarf} sub-Neptunes, GJ~1214b, GJ~3470b, and GJ~3090b, \textcolor{black}{which} include an updated ion-molecule water chemistry network and infrared radiative cooling from H$_2$O, OH, OH$^+$, and H$_3$O$^+$. Lower boundary conditions are set from self-consistent photochemical models of the lower and middle atmosphere at metallicities of 2000$\times$ solar (GJ~1214b) and 200$\times$ solar (GJ~3470b and GJ~3090b), consistent with JWST and ground-based constraints. We find that increasing metallicity can drive escape in opposite directions, depending on the thermospheric energy balance\textcolor{black}{. For} GJ~3470b and GJ~3090b, higher metallicity \textcolor{black}{increases the net radiative heating} and \textcolor{black}{slightly} increases the mass-loss rate and the \HeI\ \textcolor{black}{$\lambda$}10830~\AA\ signal. For GJ~1214b, molecular cooling and mean molecular weight \textcolor{black}{weaken} escape, \textcolor{black}{and diffusive separation of helium, which does not occur on the other two planets,} drives the predicted \HeI\ depth to near zero. The water chemistry model brings predicted \HeI\ depths into agreement with observations for all three planets: GJ~1214b is consistent with a suppressed transit depth, GJ~3090b with the JWST detection, and GJ~3470b in line with some observations. \textcolor{black}{Realistic lower boundary conditions drive significant differences in mass-loss rates and upper atmosphere structure} compared to H/He-only models, demonstrating that coupling escape to lower atmosphere photochemical models is essential for interpreting \HeI\ observations of metal-enriched sub-Neptunes.}


\date{Received 16 August 2026 / Accepted 21 December 2026}

\maketitle
\nolinenumbers

\section{Introduction} \label{sec:intro}
\noindent
Exoplanets orbiting close to their host stars receive intense stellar X-ray and ultraviolet (XUV) radiation that can drive atmospheric escape. This process sculpts the observed exoplanet population by altering planetary radii, compositions, and atmospheric retention over time. Features such as the small-planet radius valley near 1.8~R$_\oplus$ \citep{Fulton2017AJ....154..109F} and the hot Neptune desert \citep{Mazeh2016A&A...589A..75M} can be explained by models of photoevaporation and Roche lobe overflow \citep[e.g.,][]{Owen2017ApJ...847...29O, 2022ApJ...929...52K}, highlighting the importance of understanding atmospheric escape in shaping planet demographics. Sub-Neptunes and warm Neptunes are of particular interest in this context: they occupy the transition region between rocky planets stripped of their envelopes and gas-rich giants, and their atmospheric retention or loss directly sets the observed distribution of radii and bulk densities around the radius valley and hot-Neptune desert. Whether a close-in sub-Neptune retains an envelope at all, or is stripped to a high mean molecular weight atmosphere depends sensitively on the interplay between stellar irradiation, planetary gravity, composition, and thermal structure of the escaping atmosphere.

Early observational studies of upper atmospheric escape relied on far-ultraviolet transit observations with the Hubble Space Telescope, primarily targeting H~Ly$\alpha$ \citep[e.g.,][]{v-m2003Natur.422..143V, Ben-Jaffel2010ApJ...709.1284B}. However, Ly$\alpha$ is strongly absorbed by the interstellar medium, cannot be observed from the ground, and is strongly influenced by stellar activity, limiting both the number and precision of detections. More recently, ground-based and space-based detections of \HeI~$\lambda$10830\,\AA\ absorption have emerged as a powerful complementary probe \textcolor{black}{\citep[e.g.,][]{Spake2018Natur.557...68S, allart_spectrally_2018, Nortmann2018,Salz_2018}}. Population-level studies suggest that \HeI\ transit depths may correlate with incident stellar XUV flux \citep{Sanz-Forcada2025A&A...693A.285S} or mass-loss rate \citep{Ballabio2025MNRAS.537.1305B}, though substantial scatter and null trends with global parameters indicate that \textcolor{black}{composition, multi-species transport, and detailed energy balance, which simple parameterizations do not capture, are important} \citep{Linssen2024arXiv241003228L, Allan2025arXiv250402578A}. Specifically, self-consistent modeling has shown that diffusive separation, realistic thermal structure, and coupling to the lower atmosphere are all necessary to \textcolor{black}{interpret} \HeI\ transit depths \citep{Taylor2025ApJ...989...68T, Taylor2026}.

Current JWST observations have begun to reveal the atmospheric compositions of sub-Neptunes around M dwarfs in unprecedented detail, and the emerging picture is one of \textcolor{black}{metal-enriched lower atmospheres with a high mean molecular weight, in which molecules survive up to the $\sim$1~$\mu$bar level near the base of the escaping flow. These lower atmospheres differ from the H/He envelopes often assumed in escape models, although the upper atmosphere above them can still be dominated by H and He. Inferred metallicities span a wide range, from about a hundred to more than a thousand times solar for the planets studied here. Non-detections of molecular absorption in high-resolution spectra of sub-Neptunes and Neptunes can be explained either by a high metallicity or by high-altitude clouds \citep{PelaezTorres2026a, PelaezTorres2026b}, but for the planets studied here, analyses that include clouds and hazes still require elevated metallicities \citep[e.g.,][]{Kempton_Zhang_Bean_Steinrueck_Piette_Parmentier_Malsky_Roman_Rauscher_Gao_etal._2023, schlawin_possible_2024, Lavvas_Paraskevaidou_Arfaux_2024,Ohno2025ApJ...979L...7O}.} GJ~1214b, orbiting an M4.5 dwarf, has a relatively flat transmission spectrum over 1.1--1.7~$\mu$m \citep{Berta2012, kreidberg_clouds_2014}, consistent with high-altitude aerosols, a high mean molecular weight atmosphere\textcolor{black}{, or both}; JWST thermal emission observations are consistent with high metallicity \citep{Kempton_Zhang_Bean_Steinrueck_Piette_Parmentier_Malsky_Roman_Rauscher_Gao_etal._2023}, and photochemical modeling including clouds and hazes \textcolor{black}{that was used to match the observations} points to a metal-rich composition \citep{Lavvas_Paraskevaidou_Arfaux_2024}. GJ~3470b, a warm Neptune orbiting an M2 dwarf, has a large hydrogen exosphere detected in Ly$\alpha$ \citep{bourrier_hubble_2018} and a robust \HeI\ detection \citep{ninan_evidence_2020, palle_he_2020}. \textcolor{black}{Parker wind fits to these observations require a sub-solar He/H ratio in the escaping gas \citep{Lampon2021}. Because the temperature, mass-loss rate, and He/H ratio are free and degenerate parameters in these models, such fits cannot by themselves establish whether the low He/H ratio is physical or compensates for processes that the models do not include, such as the energy balance that sets the temperature profile, diffusive separation, and the chemistry of a molecular lower and middle atmosphere. A lower stellar XUV flux, which reduces the metastable helium population, would weaken the line in a similar way, so the uncertainty in stellar flux adds to this degeneracy.} \citet{ahrer_escaping_2025} presented JWST transit spectroscopy of the sub-Neptune GJ~3090b, orbiting an M3 dwarf, detecting the \HeI\ line with 5.5$\sigma$ significance with an amplitude of $434 \pm 79$~ppm and found tentative evidence for a high-metallicity atmosphere exceeding 100$\times$ solar. \textcolor{black}{Taken together, these three systems show \HeI\ signals that are weaker than predicted by models that include only H and He with a solar He/H ratio. While sub-solar He/H ratios have been used to fit such observations, \textcolor{black}{confirming those He/H values requires} escape models that compute the temperature, composition, and mass-loss rate self-consistently and are coupled to a lower atmosphere constrained by JWST data.}

Water is an important radiatively active species in metal-rich atmospheres. It is not merely a passive tracer in the upper atmosphere. Once H$_2$O is transported from the lower atmosphere to altitudes where stellar UV radiation is intense, it is rapidly photodissociated into OH and H, with OH further dissociating to O and H. These photolysis products alter the upper atmosphere in several ways that are consequential for escape and its observational signatures. First, water dissociation releases atomic hydrogen, augmenting the escape flux and potentially increasing the mass-loss rate. Second, oxygen and its ions introduce new chemical pathways, charge exchange between O and H$^+$, and ion-molecule reactions producing OH$^+$, H$_2$O$^+$, and H$_3$O$^+$, that modify the ionization balance and electron density, which in turn affects the metastable helium population and the predicted \HeI\ transit depth. \textcolor{black}{Molecular ions such as H$_3$O$^+$ recombine much faster than H$^+$, so where they are important, the electron density is lower, as in the ionospheres of the Solar System giant planets, where an influx of water can convert long-lived H$^+$ into short-lived molecular ions \citep{Moses2000, Moore2018}.} Third, H$_2$O, \textcolor{black}{OH, and related molecular ions are radiatively active in the infrared, and their} rotational and vibrational emissions provide a cooling channel that is absent in H/He and H/He + H$_2$ models, potentially altering the thermal structure and therefore the escape rate. \textcolor{black}{These molecules are destroyed in the lowest part of the thermosphere, so their cooling is confined to the base of the escaping flow.}

Several recent studies have begun to incorporate water chemistry and cooling into hydrodynamic
escape models. \citet{yoshida_water-cooled_2025} modeled H$_2$/H$_2$O outflows for temperate sub-Neptunes
and found that increasing the H$_2$O/H$_2$ ratio \textcolor{black}{from 0 to 0.1} at the base of the flow drives an order-of-magnitude
decline in the escape rate, primarily through enhanced infrared cooling; their model, however, does not include helium, so it cannot predict \HeI\ transit depths.
\citet{garcia_munoz_nlte_2024} presented a \textcolor{black}{non-local thermodynamic equilibrium (non-LTE)} treatment of H$_2$O cooling relevant to the region where
the gas accelerates to escape, but did not couple this to a self-consistent hydrodynamic or
ionization solution. 

In this work, we extend the multi-species hydrodynamic escape framework of \citet{Taylor2025ApJ...989...68T, Taylor2026} to include a full ion-molecule water chemistry network for three M dwarf sub-Neptunes and warm Neptunes: GJ~1214b, GJ~3470b, and GJ~3090b. The network includes H$_2$O, OH, O, O$^+$, OH$^+$, H$_2$O$^+$, and H$_3$O$^+$, and other radicals, as well as infrared radiative cooling computed from the HITEMP and ExoMol line lists \citep{Rothman_2010, tennyson_exomol_2016}. Our framework couples the escape model directly to lower/middle atmosphere photochemical models benchmarked against JWST observations for each planet, using an updated and vetted set of water and oxygen reaction rates and photolysis cross sections. Together, these ingredients let us predict \HeI\ transit depths that can be directly compared to existing and future observations, providing a self-consistent, JWST-informed test of atmospheric escape in metal-enriched sub-Neptunes. First, we quantify how the inclusion of water chemistry alters the thermal structure, mass-loss rate, and ionization balance of each planet's upper atmosphere relative to H/He and H/He + H$_2$ baselines. Then, we assess how this richer chemistry changes the predicted \HeI\ transit depths for each system and whether it can explain the weak signals seen in JWST and ground-based observations.  The paper is organized as follows. Section~\ref{sec:methods} describes the modeling framework, including the new water chemistry network and cooling treatment. Section~\ref{sec:results} presents results for all three planets across the model hierarchy. Section~\ref{sec:dis} discusses the implications for interpreting \HeI\ observations and for the atmospheric evolution of M dwarf sub-Neptunes. Section~\ref{sec:conclusions} summarizes our conclusions.

\section{Methods}\label{sec:methods}
\noindent
Here we summarize our methods for simulating the atmospheres of GJ~1214b, GJ~3470b, and GJ~3090b and computing predicted transit depths. The modeling chain follows the framework developed in \citet{Taylor2025ApJ...989...68T, Taylor2026}, which couples a lower/middle atmosphere model to a one-dimensional hydrodynamic escape model and a ray-tracing transit depth calculation. \textcolor{black}{The modeling chain has three steps. A lower/middle atmosphere model (Sect.~\ref{sec:lowmid}) provides the structure and composition up to 1~$\mu$bar, which sets the lower boundary of a hydrodynamic escape model of the upper atmosphere (Sect.~\ref{sec:uppermodel}). The two models are designed for different regions. The lower/middle atmosphere model solves the radiative transfer of stellar and thermal radiation, the photochemistry of about 150 species, and aerosol microphysics in detail, calculations that are too costly to couple to a time-dependent hydrodynamic model for the upper atmosphere. The escape model therefore solves its own photochemistry and ion chemistry (Table~\ref{table:waterchem}), diffusion, and energy balance above 1~$\mu$bar, with simplified radiative processes appropriate for the low densities of this region: optically thin infrared cooling (Sect.~\ref{sec:h2ocooling}) and a parameterized near-infrared heating near its lower boundary. The simpler chemistry and radiative processes apply only to the escape model. The combined structure is then used to compute transit depths (Sect.~\ref{sec:radtran}). Here, ``upper atmosphere'' and ``thermosphere'' refer to the region covered by the escape model.} We focus on water chemistry in this work because H$_2$O is a significant
molecular species at the lower boundary for all three planets (Sect.~\ref{sec:lowmid})
and is a radiatively and chemically active species of broad interest to the
exoplanet atmosphere community. Its photodissociation releases atomic
hydrogen and oxygen directly into the escaping flow, introducing an
ion-molecule network, OH$^+$, H$_2$O$^+$, and H$_3$O$^+$, that we couple
self-consistently to the ionization balance and the metastable He($2\,^3$S)
population setting the predicted \HeI\ signal. A full
treatment of CO$_2$, CO, and N$_2$ chemistry is beyond the scope of the
present work; these species are instead carried as passive tracers
(Sect.~\ref{sec:chem}), and extending the network to include them is left for
future work. Section~\ref{sec:lowmid} describes the lower/middle atmosphere models used to set the lower boundary conditions, including the H$_2$O abundance, temperature, and altitude at 1~$\mu$bar for each planet. \textcolor{black}{The mixing ratios of H$_2$, He, H, H$_2$O, CO, CO$_2$ and N$_2$ at 1~$\mu$bar (Table~\ref{tab:vmr}) are held fixed at the lower boundary of the escape model. Above the boundary, the escape model solves the continuity equations for all species, including production and loss by photochemistry and the reactions in Table~\ref{table:waterchem}, together with molecular and eddy diffusion and advection, so the H$_2$O profile is determined by the chemistry and transport in the escape model, not prescribed. CO, CO$_2$ and N$_2$ are treated as passive tracers (Sect.~\ref{sec:chem}). The escape model does not feed back into the lower/middle atmosphere. We join the models at 1~$\mu$bar because this level lies below the region where escape processes matter. More than 90\% of the stellar XUV energy is deposited at pressures below $\sim$0.03~$\mu$bar, and the outflow at 1~$\mu$bar is negligible (bulk velocities $<10^{-4}$ of the sound speed), so the atmosphere there is still hydrostatic and its temperature is set by the lower/middle atmosphere. At the same time, H$_2$O, CO, and CO$_2$ are still abundant at this level (Table~\ref{tab:vmr}), so the photolysis of H$_2$O is computed in the escape model. Despite the one-way coupling, the temperature and composition computed by the escape model join smoothly with those of the lower/middle atmosphere model across the 1~$\mu$bar level (Figs.~\ref{fig:gj1214_lowmid}, \ref{fig:gj3470_lowmid}, and \ref{fig:gj3090_lowmid}), due to sufficient physics being included in the upper atmosphere model to enable this.}  Section~\ref{sec:stellar} describes the stellar flux inputs for each M dwarf host. Finally, Sect.~\ref{sec:radtran} describes the ray-tracing framework used to compute simulated helium transit depths. The stellar and planetary parameters are given in Table~\ref{tab:params}.  \textcolor{black}{The system parameters for GJ~1214b are from \citet{Cloutier_2021} and for GJ~3470b from \citet{morrell_using_2026}. The system parameters for GJ~3090b are from \citet{lamontagne_nirps_2026}. \textcolor{black}{We retrieved all parameters from TEPCat} \citep{southworth_tepcat_2026}. Lower boundary temperature and altitude at 1~$\mu$bar are from the lower/middle atmosphere models described in Sect.~\ref{sec:lowmid}. XUV fluxes at the planet are derived from the stellar SEDs described in Sect.~\ref{sec:stellar}.}

\begin{table*}
\centering
\begin{threeparttable}
\caption{Stellar and planetary parameters\textcolor{black}{.}}
\label{tab:params}
\begin{tabular}{lccc}
\hline\hline
Parameter & GJ~1214b & GJ~3470b & GJ~3090b \\
\hline
Stellar \textcolor{black}{m}ass ($M_*$)        & 0.178 $M_\odot$  & 0.476 $M_\odot$  & 0.519 $M_\odot$ \\
Stellar \textcolor{black}{r}adius ($R_*$)      & 0.215 $R_\odot$  & 0.513 $R_\odot$  & 0.516 $R_\odot$ \\
Spectral \textcolor{black}{t}ype               & M4.5V            & M2.0V            & M3.0V \\
$T_{\rm eff}$               & 3250 K            & 3577 K            & 3556 K \\
Planet \textcolor{black}{m}ass ($M_p$)         & 0.0257 $M_{\text{Jup}}$     & 0.0350 $M_{\text{Jup}}$     & 0.0142 $M_{\text{Jup}}$ \\
Planet \textcolor{black}{r}adius ($R_p$)       & 0.245 $R_{\text{Jup}}$      & 0.388 $R_{\text{Jup}}$      & 0.1945 $R_{\text{Jup}}$   \\
Semi-major \textcolor{black}{a}xis ($a$)       & 0.01490 au       & 0.03557 au       & 0.03160 au \\
Orbital \textcolor{black}{p}eriod (P)             & 1.580 d          & 3.337 d          & 2.853 d \\
\textcolor{black}{Temperature at 1 $\mu$bar} ($T_{\rm 1\mu bar})$   & 450  K            & 474  K            & 500 K \\
Altitude at 1~$\mu$bar & 173 km             & 1318 km           & 884 km \\
$F_{\rm XUV,H}$ [1--912~\AA]  & 0.483 W m$^{-2}$& 3.246 W m$^{-2}$& 3.284 W m$^{-2}$ \\
$F_{\rm XUV,He}$ [1--504~\AA] & 0.478 W m$^{-2}$& 2.598 W m$^{-2}$ & 2.628 W m$^{-2}$\\
\hline
\end{tabular}
\end{threeparttable}
\end{table*}

\subsection{Lower and middle atmosphere} \label{sec:lowmid}
\noindent
Consistency with the lower and middle atmosphere is important for accurately modeling the upper atmosphere and escape and for providing the link between transit depths in the thermosphere and those at neighboring wavelengths probed by the continuum. To this end, we use the lower and middle atmosphere model of \citet{Lavvas2021MNRAS.502.5643L}, which self-consistently calculates the thermal and compositional structure from 1000~bar to the lower thermosphere, and we use results from this model up to the 1~$\mu$bar pressure level where we set the lower boundary of our upper atmosphere simulations. The model solves photochemistry and thermal structure simultaneously, incorporating approximately 150 species connected by more than 1600 reactions. The dominant opacity sources include H$_2$, H$_2$O, CH$_4$, NH$_3$, HCN, H$_2$S, CO$_2$, Na, K, collision-induced absorption by H$_2$--H$_2$ and He--H$_2$, and numerous atomic metal lines, with cross-sections following \citet{Lavvas2021MNRAS.502.5643L}. Aerosol microphysics and haze extinction are also included. \textcolor{black}{The model solves the thermal structure, photochemistry, vertical transport of the gas, and the formation and transport of aerosols consistently with each other.} Further description is given \textcolor{black}{by} \citet{Arfaux_2022, Arfaux2023MNRAS.522.2525A}; \citet{Lavvas_Paraskevaidou_Arfaux_2024}.

We use the temperature, altitude, and species mixing ratios at 1~$\mu$bar directly as the lower boundary conditions for the upper atmosphere model. We select the metallicity of the lower/middle atmosphere model for each planet by requiring consistency with available JWST observations. \textcolor{black}{Metallicity is defined here as the uniform enhancement of the abundances of all elements heavier than He relative to their solar values, at fixed solar He/H, as in \citet{Zhang_Knutson_Wang_Dai_Barragan_2022}, rather than as a metal mass fraction. The He/H ratio is therefore solar in the deep atmosphere; above the lower boundary of the escape model it is computed, and its values in the escaping gas are given in Sect.~\ref{sec:results}. The resulting mixing ratios at the 1~$\mu$bar lower boundary are listed in Table~\ref{tab:vmr}.} We identify the best-fit model from a grid of varying metallicity and aerosol production rate, selecting the model whose reduced $\chi^2$ is closest to unity. \textcolor{black}{The aerosols include photochemical hazes for all three planets. For GJ~1214b, the model also includes condensate clouds of KCl, NaCl, and ZnS, but their opacity is too small to explain the flat transit spectrum, which requires the hazes \citep{Lavvas_Paraskevaidou_Arfaux_2024}. The models of GJ~3470b and GJ~3090b do not include cloud formation because clouds are expected to form too deep in the atmosphere to significantly alter the transmission spectrum.} For GJ~1214b, we adopt the 2000$\times$ solar metallicity model of
\citet{Lavvas_Paraskevaidou_Arfaux_2024}, which provides the closest agreement with JWST
thermal emission and transit observations
\citep{Kempton_Zhang_Bean_Steinrueck_Piette_Parmentier_Malsky_Roman_Rauscher_Gao_etal._2023};
for GJ~3470b and GJ~3090b, we adopt 200$\times$ solar metallicity models, consistent with the JWST NIRCam detections of H$_2$O, CO$_2$, SO$_2$, and CH$_4$ for GJ~3470b \citep{beatty2024sulfur} and with the metallicity constraints from JWST NIRISS \citep{ahrer_escaping_2025} and high-resolution spectroscopy \citep{parker_limits_2025} for GJ~3090b. We note that this is a lower limit to the metallicity
since we find that the models with higher metallicities lead to equally good fits to the observations.

\begin{table}[t]
\caption{Volume mixing ratios at the 1~$\mu$bar lower boundary of the escape model\textcolor{black}{, for Model~3 at the JWST-consistent metallicity (Sect.~\ref{sec:uppermodel})}.}
\label{tab:vmr}
\centering
\begin{tabular}{l c c c}
\hline\hline
Species & GJ~1214b & GJ~3470b & GJ~3090b \\
\hline
\textcolor{black}{Solar metallicity}        & 2000$\times$ & 200$\times$ & 200$\times$ \\

H$_2$  & 0.237 & 0.733 & 0.730 \\
He     & 0.0826 & 0.129 & 0.128 \\
H      & $7.2\times10^{-8}$ & $1.5\times10^{-4}$ & $4.6\times10^{-3}$ \\
H$_2$O & 0.208 & 0.0340 & 0.0337 \\
CO     & 0.191 & 0.0803 & 0.0811 \\
CO$_2$ & 0.213 & $8.3\times10^{-3}$ & $7.5\times10^{-3}$ \\
N$_2$  & 0.0688 & 0.0106 & 0.0106 \\
\hline
\end{tabular}
\end{table}

\textcolor{black}{For GJ~1214b, the 2000$\times$ solar model yields a temperature of 450~K at an altitude of 173~km at 1~$\mu$bar and is heavily enriched in H$_2$O, CO$_2$ and CO (Table~\ref{tab:vmr}). For GJ~3470b and GJ~3090b, our best-match models yield temperatures of 474~K and 500~K at altitudes of 1318~km and 884~km, respectively, and both atmospheres are H$_2$-dominated at 1~$\mu$bar (Table~\ref{tab:vmr}).}  The abundances of molecules such as H$_2$O, CO$_2$, and CO at the lower boundary are substantially higher for GJ~1214b than for GJ~3470b and GJ~3090b, reflecting the much higher metallicity of that atmosphere. The range of lower boundary abundances across the three planets therefore provides a natural test of how the escape signatures depend on the degree of molecular enrichment.

\textcolor{black}{In the low-resolution JWST spectra, the continuum near the \HeI\ line probes pressures higher than the 1~$\mu$bar lower boundary of the escape model and is primarily set by H$_2$O absorption, along with cloud and haze extinction.} Level population calculations for metastable helium therefore extend below the upper atmosphere boundary, following the same approach as \citet{Taylor2026}: for metastable helium in the lower/middle atmosphere we assume a balance between production via recombination and loss through radiative decay and Penning ionization.

\subsection{Upper atmosphere escape model} \label{sec:uppermodel}
\noindent
We employ the one-dimensional, time-dependent hydrodynamic escape model described in \citet{2022ApJ...929...52K} and \citet{Taylor2025ApJ...989...68T}, which solves the coupled equations of mass, momentum, and energy conservation in the radial direction self-consistently. Physical processes included are photoionization by stellar XUV radiation, thermal ionization, recombination, charge exchange, advection and escape of both ions and neutrals, molecular and atomic diffusion, viscous drag, adiabatic heating and cooling, thermal conduction, and viscous dissipation. Radiative cooling includes recombination, H~\textsc{i} line emission \citep{Huang__2023}, H$_3^+$ cooling \textcolor{black}{including departures from LTE} \citep{Koskinen2007, 2022ApJ...929...52K}, and, in the model presented here, infrared cooling from H$_2$O, OH, OH$^+$, and H$_3$O$^+$ (Sect.~\ref{sec:h2ocooling}). Photochemistry and population kinetics are solved using the open-source Kinetic Preprocessor (\textcolor{black}{\texttt{KPP}}-3.0.0) \citep{KPP}, fully integrated with the hydrodynamic solver.

Photoionization by stellar XUV radiation deposits energy into the thermosphere through two channels, depending on
whether the absorbed photon has enough energy to ionize the absorbing species. Photons with energy above a
species' ionization threshold produce photoelectrons; the fraction of their kinetic energy thermalized locally within
the flow is the photoelectron heating efficiency, $\eta_{\rm pe}$. Photons with energy below that threshold are
instead absorbed through bound-bound line and band transitions; the fraction of that energy thermalized locally is
the molecular line heating efficiency, $\eta_{\rm ml}$. We set $\eta_{\rm ml} = 30\%$ for all models presented here,
based on typical photolysis yields. We also ran models with $\eta_{\rm ml} = 100\%$ and found no significant difference in the
predicted transit depths. We treated the photoelectron heating efficiency as a free parameter and set it to the value that best matches the observed He~\textsc{i}~depths for each planet: $\eta_{\rm pe} = 35\%$ for GJ~1214b, and $\eta_{\rm pe} = 70\%$ for GJ~3470b and GJ~3090b.

Neither $\eta_{\rm pe}$ nor $\eta_{\rm ml}$ should be confused with the bulk heating efficiency parameter used in
energy-limited or parametric mass-loss estimates [e.g., $\eta$ in $\dot{M} \sim \eta L_{\rm XUV} R_p^3/(G M_p a^2)$],
which folds the entire chain of photoionization, thermalization, radiative losses, and \textcolor{black}{$P\,\mathrm{d}V$} work into a single
factor applied to an approximate analytic mass-loss formula, rather than a self-consistent energy balance. We note that a
factor-of-few change in $\eta_{\rm pe}$ has a similar effect on the thermospheric energy budget as a comparable
change in the assumed XUV level, though the two are not fully interchangeable: increasing the XUV flux also raises
the photoionization rate directly, which affects the electron density and recombination balance controlling the
metastable He($2\,^3S$) population, an effect that a change in $\eta_{\rm pe}$ alone does not reproduce.

We considered three classes of upper atmosphere models, forming a hierarchy that allows us to isolate the effect of each additional chemical component. \textcolor{black}{The three models differ only in the species included in the escape model above 1~$\mu$bar, while the boundary conditions for temperature and altitude at 1~$\mu$bar set by the lower and middle atmosphere model remain the same.}
\begin{enumerate}
   \item H/He model: \textcolor{black}{the escape model} includes \textcolor{black}{only} H, He, H$^+$, He$^+$, He$^{2+}$, He($2^3$S), and electrons. Reaction rates are listed in Table~2 of \citet{Taylor2025ApJ...989...68T}. The atoms included here match the H/He-only setups used in Parker wind frameworks implemented in \texttt{p-winds} \citep{Dossantos2022A&A...659A..62D} and used by \textcolor{black}{\citeauthor{Lampon2021} (\citeyear{Lampon2020A&A...636A..13L}, \citeyear{Lampon2021})}, and serve as the baseline for comparison with prior work.
    \item H/He + H$_2$ model: extends the H/He model with H$_2$, H$_2^+$, H$_3^+$, and HeH$^+$, including H$_2$ photodissociation with wavelength-dependent branching ratios \citep{Backx1976, Dujardin1987, Chung1993} and H$_3^+$ radiative cooling. This model is described fully \textcolor{black}{by} \citet{2022ApJ...929...52K} and \citet{Taylor2026}.
    \item H/He + H$_2$ + H$_2$O model: the principal new contribution of this work, extending the H$_2$ model with an ion-molecule water chemistry network described in detail below.
\end{enumerate}

\subsubsection{Chemical network} \label{sec:chem}
The water and oxygen chemistry network added \textcolor{black}{to the upper atmosphere} in Model~3 includes the neutral species H$_2$O, OH, O, O$_2$, HO$_2$, and H$_2$O$_2$, and the ions O$^+$, OH$^+$, H$_2$O$^+$, H$_3$O$^+$, O$_2^+$, HO$_2^+$, and H$_2$O$_2^+$, in addition to all species from Models~1 and 2. The network is fully integrated with the existing H/He/H$_2$ chemistry through shared species (H, H$^+$, He, He$^+$, HeH$^+$, H$_2$, H$_2^+$, H$_3^+$, $e^-$) and reactions. We additionally included CO, CO$_2$, and N$_2$ as passive tracers; these species are advected with the flow but do not participate in the chemical network. Their inclusion as tracers lays the groundwork for a future full carbon and nitrogen chemistry network. The full set of reactions and rate coefficients for the active network is given in Table~\ref{table:waterchem} of Appendix~\ref{app:waterchem}.

Photolysis of OH proceeds through two channels, photodissociation (OH + $h\nu$ $\rightarrow$ O + H) and photoionization (OH + $h\nu$ $\rightarrow$ OH$^+$ + $e^-$). The corresponding cross sections were adopted from the photolysis cross-section compilation distributed with the \textcolor{black}{\texttt{VULCAN}} photochemical kinetics code \citep{Tsai2017,Tsai2021}, which combines the Leiden photodissociation and photoionization database \citep{Heays2017} for the long-wavelength dissociation bands with the PhiDrates compilation \citep{huebner_photoionization_2015} for wavelengths below $\sim$91 nm and the ionization continuum. Water photolysis is likewise treated through multiple channels: three neutral dissociation pathways (OH + H, O + H$_2$, O + H + H) and four ionizing channels producing H$_2$O$^+$, OH$^+$, O$^+$, and H$^+$ (Table~\ref{table:waterchem}). The neutral H$_2$O cross sections are adopted from the compilation of \citet{An2021}, and the ionizing channels from the photoionization cross sections of \citet{Ranjan2020}.

We checked all reaction rate coefficients in the network (Table~\ref{table:waterchem}) against
the most updated laboratory and theoretical determinations available, and updated the rate coefficients as appropriate, when more accurate new results exist. The photolysis cross sections for
OH and H$_2$O adopted here likewise represent the most current data available, drawing on
recently updated compilations \citep{Heays2017, Ranjan2020, An2021}. We
found, however, that the escape rate and predicted He~\textsc{i} depth are not strongly
sensitive to the precise choice of currently available cross sections.

\subsubsection{Infrared radiative cooling} \label{sec:h2ocooling}
The molecular species H$_2$O, OH, OH$^+$, and H$_3$O$^+$ introduce additional
radiative cooling through their rotational and vibrational emission in the
infrared. \textcolor{black}{For each species, the cooling rate per molecule (or ion) is the emission rate of an optically thin gas in LTE,
\begin{equation}
\Lambda(T) = \frac{1}{Q(T)} \sum_i g_i A_i\, h c \tilde\nu_i \exp\left(-\frac{c_2 E_i}{T}\right),
\label{eq:cooling}
\end{equation}
where the sum runs over transitions $i$ with Einstein coefficient $A_i$, wavenumber $\tilde\nu_i$, upper-state degeneracy $g_i$, and upper-state energy $E_i$, $Q(T)$ is the total internal partition function, and $c_2 = hc/k_{\rm B}$ is the second radiation constant. For OH$^+$ and H$_3$O$^+$, which are not included in HITEMP, we evaluated Eq.~(\ref{eq:cooling}) directly from the states and transitions of the ExoMol line lists (MoLLIST and eXeL, respectively; \citealt{tennyson_exomol_2016}); for H$_3$O$^+$ we included transitions with $A_i \geq 1$~s$^{-1}$, which omits only the weakest lines. For H$_2$O and OH we used the HITEMP line intensities \citep{Rothman_2010}, scaled from the reference temperature $T_{\rm ref} = 296$~K as
\begin{equation}
\begin{split}
S_i(T) = S_i(T_{\rm ref}) \frac{Q(T_{\rm ref})}{Q(T)} \exp\left[-c_2 E_i''\left(\frac{1}{T}-\frac{1}{T_{\rm ref}}\right)\right] \\ 
 \frac{1-\exp(-c_2\tilde\nu_i/T)}{1-\exp(-c_2\tilde\nu_i/T_{\rm ref})},
\end{split}
\end{equation}
where $E_i''$ is the lower-state energy and the final factor is the stimulated-emission correction, and computed $\Lambda(T) = 4\pi \sum_i S_i(T)\, B(\tilde\nu_i, T)$, with $B$ the Planck function at the line wavenumber. Using the definition of $S_i$, which contains the factor $[1-\exp(-c_2\tilde\nu_i/T)]$, and $E_i = E_i'' + \tilde\nu_i$, the product $4\pi S_i(T)\,B(\tilde\nu_i,T)$ reduces exactly to the corresponding term of Eq.~(\ref{eq:cooling}), so the two formulations give identical cooling rates.}
Both formulations assume the level
populations follow a Boltzmann distribution at the local kinetic temperature, and both adopt
the optically thin limit \textcolor{black}{(total escape to space; \citealt{LopezPuertas2001})}, in which each emitted photon is assumed to
escape directly without reabsorption, so that the resulting cooling rate depends only on the
local temperature and species number density rather than on a full radiative transfer solution
\citep{rodgers_computation_1966,green_division_1967}. \textcolor{black}{The optically thin limit} is justified in the upper
atmosphere but it breaks down at the higher pressures and column densities of the
lower/middle atmosphere, where our lower boundary conditions are instead set by the
self-consistent radiative transfer and photochemical model \textcolor{black}{presented in} Sect.~\ref{sec:lowmid}. We also note that, by assuming that these species follow the Boltzmann distribution, we calculated an effective upper limit on the cooling rate, compared to an NLTE treatment of \textcolor{black}{vibrational lines}. The
resulting $\Lambda(T)$ curves for all four species are shown in Appendix~\ref{app:cooling}, with coefficients given
in Table~\ref{tab:cooling}. \textcolor{black}{The coefficients of $\Lambda(T)$, in erg~s$^{-1}$~molecule$^{-1}$ (or ion$^{-1}$), are fitted to the LTE line sum over 200--5000~K for each species independently and are used directly in the escape model.}

\textcolor{black}{Near the lower boundary of the escape model, H$_2$O also absorbs stellar near-infrared radiation, which the lower/middle atmosphere model computes with full radiative transfer below 1~$\mu$bar. Instead of calculating this heating rate explicitly in the upper atmosphere model, we parameterized it as a constant times the H$_2$O number density squared, with the constant chosen so that the escape model reproduces the temperature at 1~$\mu$bar given by the lower/middle atmosphere model \citep{Lavvas_Paraskevaidou_Arfaux_2024}. The radiative cooling of the thermosphere by water-group species is dominated by the products of H$_2$O, mainly OH and H$_3$O$^+$. We did not pursue a more detailed calculation of the H$_2$O heating here, since our interest is in the thermal structure and escape at higher altitudes.} CO$_2$ and CO are not included as radiatively active species in the present models, consistent with their treatment as passive tracers in the chemistry network (Sect.~\ref{sec:chem}); a full treatment of carbon chemistry and related radiative transfer is left for future work.

The lower boundary abundances are set directly by the lower/middle atmosphere model output at 1~$\mu$bar, as described in Sect.~\ref{sec:lowmid}. The principal tunable inputs remain the photoelectron heating efficiency $\eta_{\rm pe}$, the eddy diffusion coefficient $K_{zz}$, and the incident stellar XUV level. \textcolor{black}{The $K_{zz}$ profile of the lower/middle atmosphere model follows the parametrization of \citet{Arfaux2023MNRAS.522.2525A}, which is derived from the physical processes that drive vertical mixing rather than prescribed ad hoc. Below the radiative-convective boundary, $K_{zz}$ follows the convective heat transport. Above it, $K_{zz}$ increases with decreasing density as $\rho^{-1/2}$, as expected for mixing by breaking gravity waves \citep{Arfaux2023MNRAS.522.2525A}, from a minimum value at the radiative-convective boundary to a constant value at the homopause. The value of $K_{zz}$ at the homopause is obtained by scaling the homopause eddy coefficient of Jupiter with the gravity, temperature, and characteristic turbulent velocity of the planet \citep{2010ApJ...723..116K}. \citet{Arfaux2023MNRAS.522.2525A} showed that common values of these parameters give transit spectra consistent with observations for most of the planets they studied. In the escape model we adopted the $K_{zz}$ of the lower/middle atmosphere model at the 1~$\mu$bar boundary, so that the mixing is continuous across the two models. \textcolor{black}{We assumed a constant $K_{zz}$ profile in the upper atmosphere model.} Its value near the homopause controls where diffusive separation sets in, and we test the sensitivity of our results to it in Sect.~\ref{sec:dis}.}
\begin{table*}
\centering
\begin{threeparttable}
\caption{Infrared radiative cooling function fit coefficients $\Lambda(T) = aT^b/(1 + cT^d)$.}
\label{tab:cooling}
\begin{tabular}{lccccl}
\hline\hline
Species & $a$ \textcolor{black}{(erg~s$^{-1}$~molecule$^{-1}$K$^{-b}$)} & $b$ & $c$ \textcolor{black}{(K$^{-d}$)} & $d$ & Line list \\
\hline
H$_2$O   & $1.807 \times 10^{-21}$ & $2.998$ & $4.666 \times 10^{-9}$  & $2.412$ & HITEMP 2010 \\
OH        & $2.825 \times 10^{-19}$ & $5.450$ & $1.337 \times 10^{3}$   & $2.452$ & HITEMP 2020 \\
OH$^+$    & $7.983 \times 10^{-55}$ & $15.323$ & $2.137 \times 10^{-30}$ & $11.157$ & ExoMol MoLLIST \\
H$_3$O$^+$ & $6.340 \times 10^{-23}$ & $3.761$ & $3.273 \times 10^{-15}$ & $4.349$ & ExoMol eXeL \\
\hline
\end{tabular}

\end{threeparttable}
\end{table*}

\subsection{Stellar fluxes} \label{sec:stellar}
\noindent
All three host stars are M dwarfs, and the stellar spectral energy distribution, particularly in the FUV and EUV, is both critically important for driving escape and highly uncertain due to M dwarf variability and limited observational coverage \citep{France2016ApJ...820...89F}. We describe the adopted SED for each star below.

For GJ~1214b we use the custom stellar spectrum described by \citet{Taylor2026}, based on the MUSCLES composite spectrum for GJ~1214 and a scaled version of the GJ~436 model spectrum from \citet{Lavvas2019ApJ...878..118L}. The X-ray portion (0.5--10~nm) is taken from the MUSCLES spectrum based on \textcolor{black}{\textit{XMM-Newton}} observations modeled with the \textcolor{black}{\texttt{APEC}} code \citep{Lalitha2014ApJ...790L..11L, Loyd2016ApJ...824..102L}. The EUV region (10--117~nm) is replaced with the GJ~436 spectrum scaled using band-specific factors: 0.194 (10--40~nm), 0.0198 (40--91~nm), and 0.168 (91--117~nm), based on the empirical scaling of \citet{Linsky2014ApJ...780...61L}. The Ly$\alpha$ core (121.4--121.7~nm) is scaled by a factor of 0.113 relative to GJ~436, and the FUV (122--305~nm) is scaled consistently. The unmodified MUSCLES spectrum is used for wavelengths longer than 305~nm.

For GJ~3470b, we adopt the observed stellar spectrum of GJ~649, an M2V star from the mega-MUSCLES Treasury Survey \citep{wilson_mega-muscles_2024}, as a proxy for GJ~3470. GJ~649 has a very similar effective temperature and rotation period to GJ~3470, and an $L(\text{N\,\textsc{v}})/L_{\rm bol}$ activity indicator within a factor of two of GJ~3470, making it a suitable spectral analog. The observed flux of GJ~649, in units of erg~cm$^{-2}$~s$^{-1}$~\AA$^{-1}$ at Earth, is scaled to the GJ~3470 system by
\begin{equation}
    F_{\rm GJ3470}(\lambda) = F_{\rm GJ649}(\lambda) \left(\frac{d_{\rm GJ649}}{d_{\rm GJ3470}}\right)^2 \left(\frac{R_{\rm GJ3470}}{R_{\rm GJ649}}\right)^2,
\end{equation}
where $d_{\rm GJ649} = 10.39$~pc is the distance to GJ~649 and $d_{\rm GJ3470}$ and $R_{\rm GJ3470}$ are the distance and stellar radius of GJ~3470. This scaling preserves the spectral shape of the observed SED while accounting for the difference in stellar radii and distances between the two systems.

For GJ~3090b, we follow the same approach as for GJ~3470b, adopting the GJ~649 mega-MUSCLES spectrum \citep{wilson_mega-muscles_2024} as a proxy for GJ~3090 and scaling it to the GJ~3090 system using the stellar radii and distances of both stars. GJ~649 and GJ~3090 have similar effective temperatures (M2--M3 spectral types) and the GJ~649 spectrum provides the best currently available analog for an M dwarf of this activity level with wavelength coverage from X-rays to the optical. We note that the true XUV luminosity of all host stars is uncertain, and the use of a proxy spectra introduces systematic uncertainty to the models.

\subsection{Simulated transit depths} \label{sec:radtran}
\noindent
We compute transit depths using the ray-tracing approach described in \citet{Taylor2025ApJ...989...68T}, integrating the wavelength-dependent opacity along parallel chords through the modeled pressure--temperature--density structure and averaging over the stellar disk following equation~(11) of \citet{Brown2001ApJ...553.1006B}. Line parameters for atomic transitions are taken from the NIST database.\footnote{\url{https://physics.nist.gov/PhysRefData/ASD/lines_form.html}} Atomic line profiles are computed as Voigt profiles including natural and thermal broadening, with line-of-sight outflow velocity and rotational broadening added to the Gaussian component.

\begin{figure*}[!htb]
    \centering
    \includegraphics[width=0.45\textwidth]{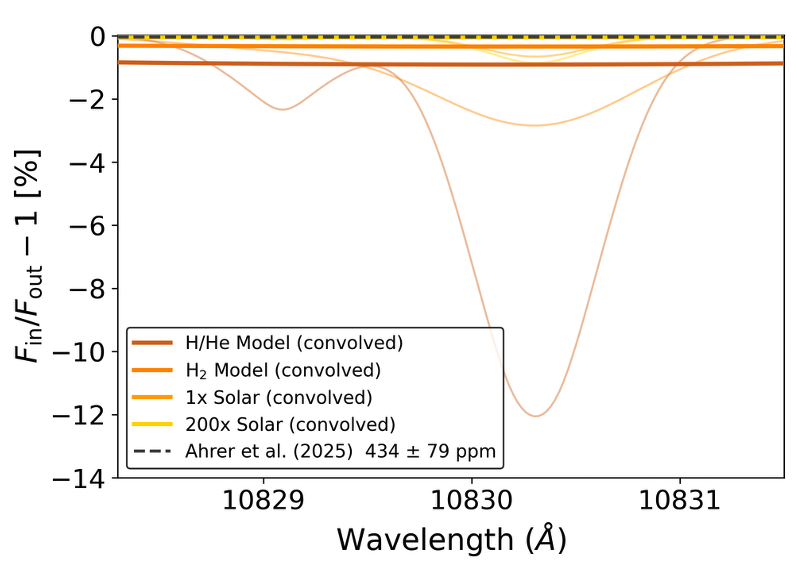}
    \includegraphics[width=0.45\textwidth]{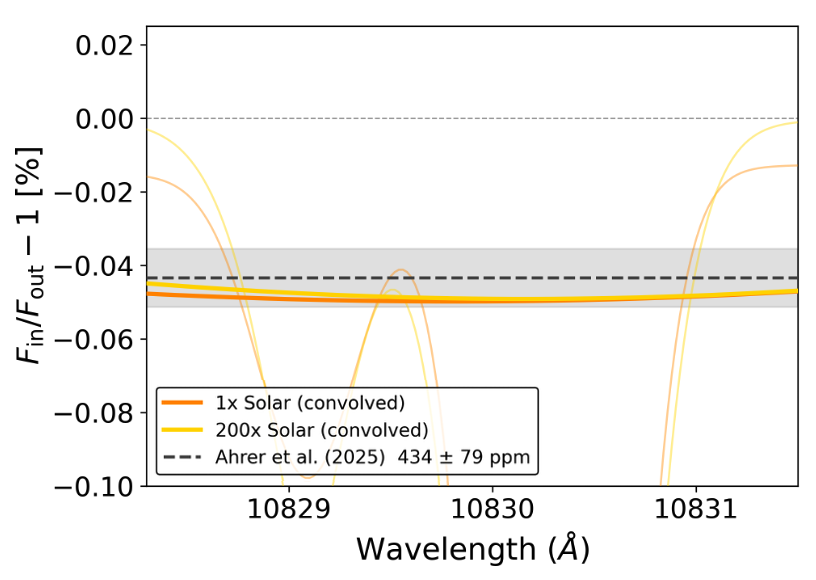}
   \caption{Predicted \HeI\ transit depth spectra for GJ~3090b \textcolor{black}{for Models~1 and~2 and for Model~3 at 1$\times$ and 200$\times$ solar,} convolved to the NIRISS/SOSS instrumental resolution, compared to the JWST detection of $434 \pm 79$~ppm from \citet{ahrer_escaping_2025} (dashed line). The H/He-only model (yellow) dramatically overpredicts the signal at $\sim$13\%. \textcolor{black}{Model~3 at 1$\times$ and 200$\times$ solar} predict $\sim$500~ppm, in good agreement with the observed detection.}
   \label{fig:gj3090_hei}
\end{figure*}

The lower/middle atmosphere model additionally produces a theoretical transmission spectrum based on the predicted
temperature, composition, and aerosol structure described in Sect.~\ref{sec:lowmid}. This spectrum includes Rayleigh scattering, molecular absorption, and Mie scattering by
aerosols where present, with dominant opacity from H$_2$, H$_2$O, CH$_4$, NH$_3$, HCN,
H$_2$S, CO$_2$, Na, and K, collision-induced absorption by H$_2$--H$_2$ and He--H$_2$, and
numerous atomic metal lines, using cross-sections following \citet{Lavvas2021MNRAS.502.5643L}.
Further description of this model is given \textcolor{black}{by} \citet{Arfaux_2022, Arfaux2023MNRAS.522.2525A,
Lavvas_Paraskevaidou_Arfaux_2024} and references therein. This lower/middle atmosphere
continuum sets the baseline transit depth against which the upper atmosphere He~\textsc{i}
line depths computed in this work are measured (Figs.~\ref{fig:gj1214_hei}, \ref{fig:gj3470_hei}, and \ref{fig:gj3090_hei}).

\section{Results} \label{sec:results}
\noindent
We present upper atmosphere escape model results for GJ~1214b, GJ~3470b, and GJ~3090b across a three-model hierarchy: an H/He-only baseline (Model~1), an H/He + H$_2$ model (Model~2), and the full H/He + H$_2$ + H$_2$O model (Model~3). \textcolor{black}{Model~3 is run at two metallicities, 1$\times$ solar, which isolates the effect of the water chemistry network, and the JWST-consistent metallicity (2000$\times$ solar for GJ~1214b, 200$\times$ solar for GJ~3470b and GJ~3090b), giving four cases per planet.} For each planet, we begin with the lower and middle atmosphere structure constrained by JWST data, which provides the thermal profile, altitude, and composition below the 1~$\mu$bar lower boundary of the escape model, as well as the predicted continuum transit spectrum in the vicinity of the \HeI\ line. We present results for each model in turn, isolating the effect of each additional chemical component on the thermal structure of the upper atmosphere, mass-loss rate, ionization balance, and metastable helium population. For each planet, we compare the predicted \HeI\ transit depth across the model hierarchy to available observations. The three planets span a range of masses, radii, host star SEDs, and lower boundary abundances, allowing us to assess which physical parameters most strongly control the degree of \HeI\ \textcolor{black}{reduction} by molecular chemistry.

\subsection{GJ~1214b} \label{sec:gj1214}
GJ~1214b is a warm sub-Neptune orbiting an M4.5 dwarf with an equilibrium temperature of $\sim$596~K and one of the most extensively studied atmospheres among small exoplanets. Its transmission spectrum appears flat and featureless \citep{kreidberg_clouds_2014, Kempton_Zhang_Bean_Steinrueck_Piette_Parmentier_Malsky_Roman_Rauscher_Gao_etal._2023}, consistent with a high mean molecular weight atmosphere, high-altitude aerosols, or both.  Observed \HeI\ transit depths for GJ~1214b are variable, with one tentative detection \citep{Orell_2022} and multiple non-detections and upper limits \citep{Kasper_2022, Allart_2023, masson2024probing}. GJ~1214b represents the archetype of the high \textcolor{black}{mean molecular weight} sub-Neptune class, and the \HeI\ observations directly motivate the water chemistry escape modeling presented here. We present results for GJ~1214b \textcolor{black}{across the hierarchy: an H/He baseline (Model~1), an H/He + H$_2$ model following \citet{Taylor2026} (Model~2), and the new H/He + H$_2$ + H$_2$O model (Model~3) at 1$\times$ and 2000$\times$ solar.} We use a photoelectron heating efficiency of $\eta_{\rm pe} = 35\%$ for all models of
GJ~1214b, following \citet{Taylor2026}.

\subsubsection{Lower/middle atmosphere model}
\begin{figure*}[!h]
    \centering
    \includegraphics[width=0.45\textwidth]{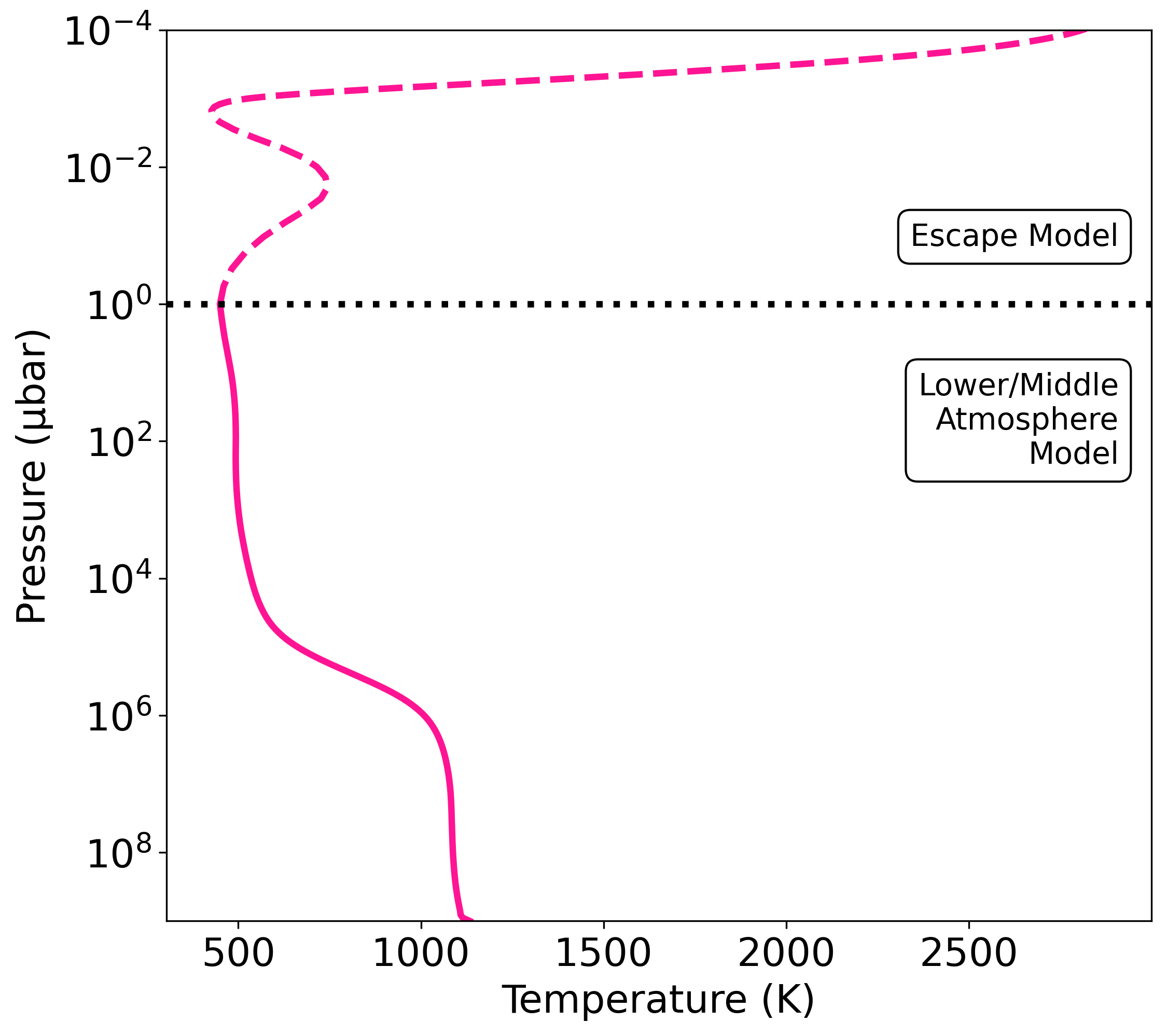}
    \includegraphics[width=0.45\textwidth]{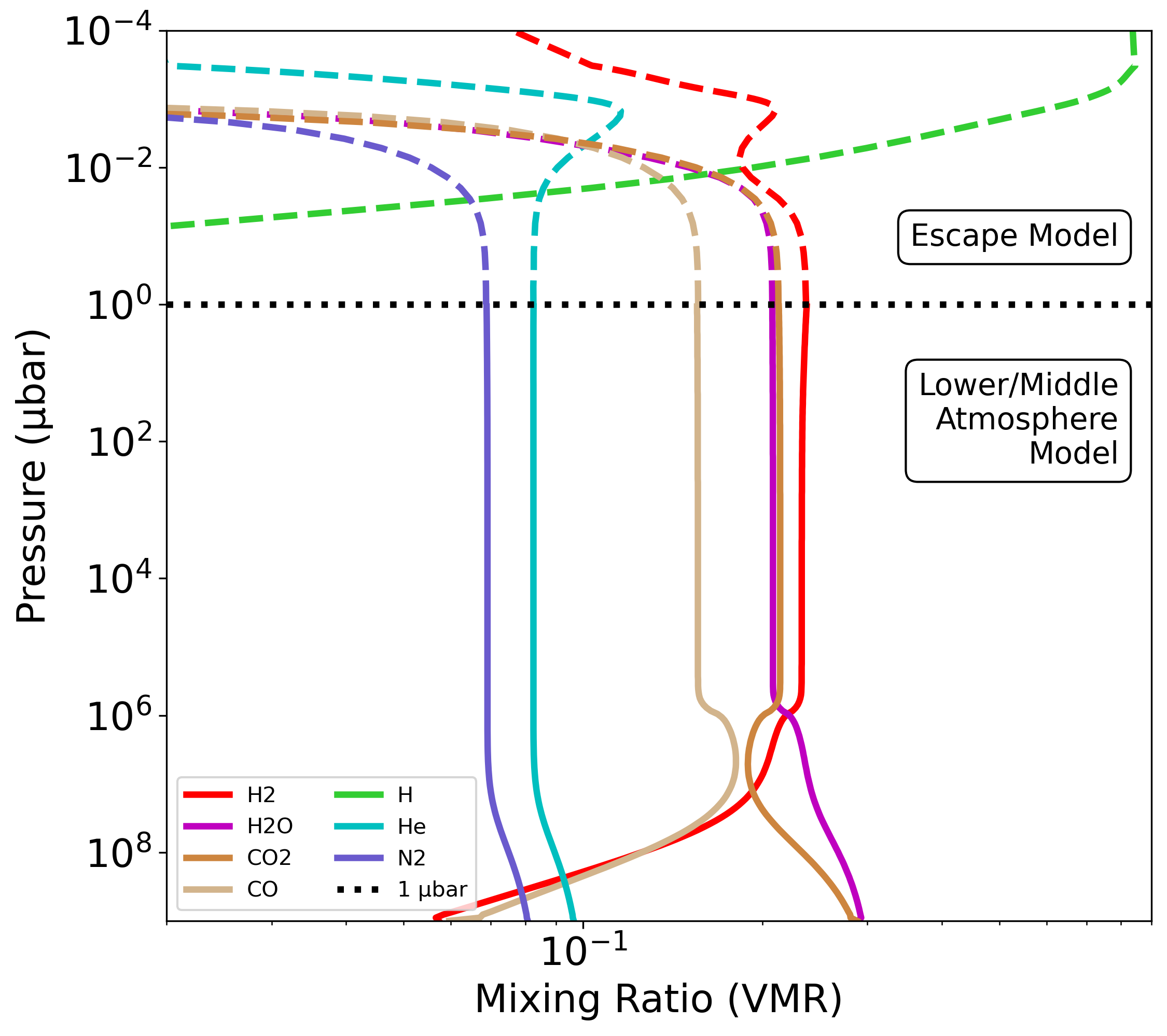}
    \caption{Lower/middle atmosphere model results for GJ~1214b \textcolor{black}{at 2000$\times$ solar metallicity} in solid lines, with the upper atmosphere model \textcolor{black}{(Model~3 at 2000$\times$ solar metallicity, Sect.~\ref{sec:gj1214_water})} in dotted lines above the 1 $\mu$bar level. \textit{Left:} Temperature-Pressure profile. \textit{Right:} Mixing ratio of dominant species as a function of pressure.}

    \label{fig:gj1214_lowmid}
\end{figure*}

\begin{figure*}[!htb]
    \centering
    \includegraphics[width=0.7\textwidth]{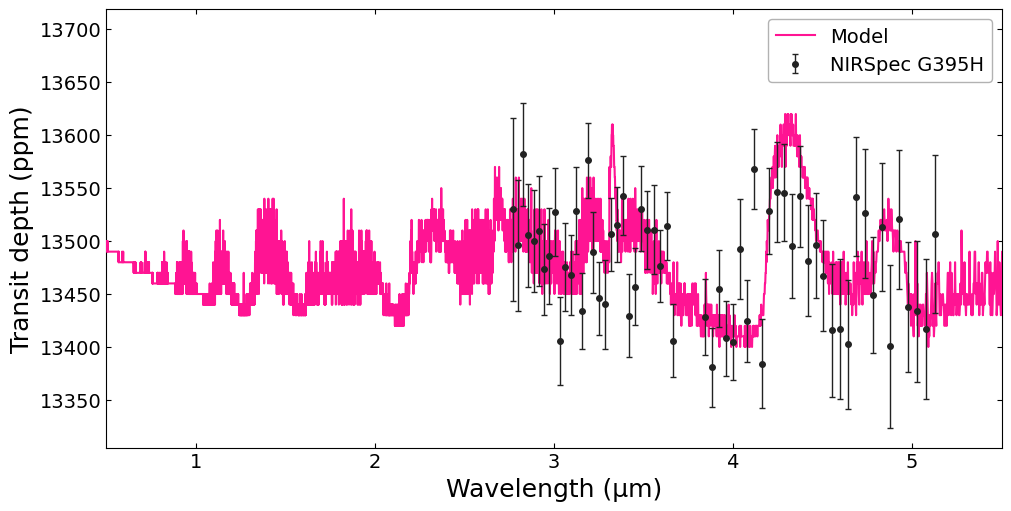}
    \caption{Predicted continuum transit spectrum for GJ~1214b from the lower/middle atmosphere model of \citet{Lavvas_Paraskevaidou_Arfaux_2024} at 2000$\times$ solar metallicity, \textcolor{black}{including haze/cloud opacity}. The continuum sets the baseline absorption level against which the upper atmosphere line depths are measured. \textcolor{black}{JWST data from \citet{schlawin_possible_2024}.}}

    \label{fig:gj1214_transit_cont}
\end{figure*}

\noindent
We begin with the lower and middle atmosphere structure for GJ~1214b shown in Fig.~\ref{fig:gj1214_lowmid}. We adopt the best-match model at 2000$\times$ solar metallicity, which provides the closest agreement with \textcolor{black}{both} the JWST thermal emission and transit observations among the models explored by \citet{Lavvas_Paraskevaidou_Arfaux_2024}. At this metallicity,  the atmosphere is heavily enriched in H$_2$O, CO$_2$, CO, and other molecular species.  The transit spectrum is shown in Fig.~\ref{fig:gj1214_transit_cont}. The high metallicity at the lower boundary of our escape model directly sets the species abundances in Model~3, making the choice of the 2000$\times$ solar model a key input to our escape calculations.

\subsubsection{H/He and H/He + \texorpdfstring{H$_2$}{H2} upper atmosphere models}
\begin{figure*}[!htb]
    \centering
    \includegraphics[width=0.95\textwidth]{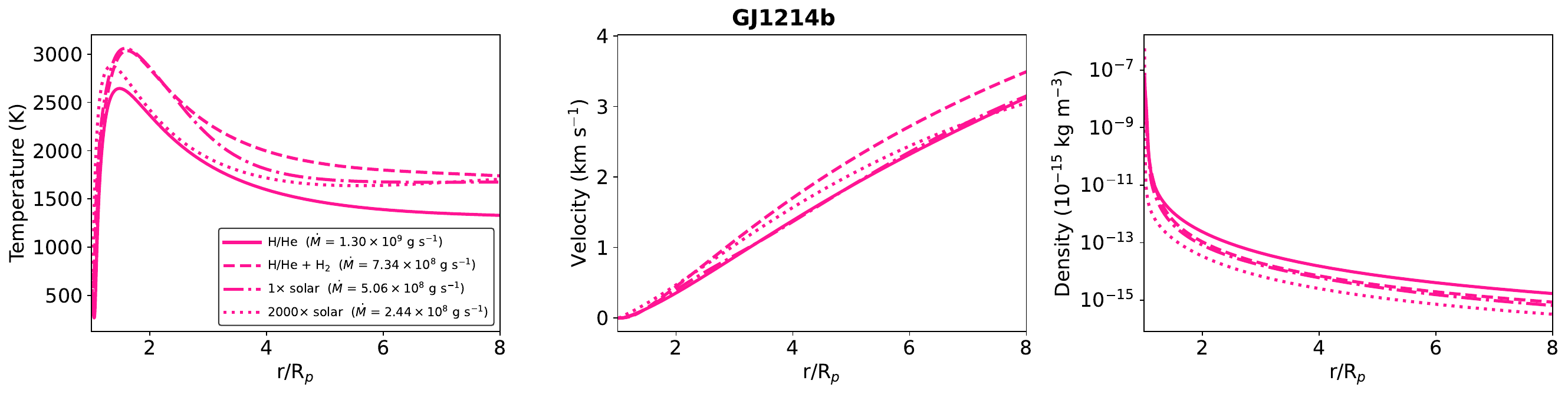}
    \caption{Temperature (left), outflow velocity (center), and density (right) profiles for GJ~1214b. \textcolor{black}{Model~1 (H/He) is shown as solid lines, Model~2 (H/He + H$_2$) as dashed lines, and Model~3 (H/He + H$_2$ + H$_2$O) at 1$\times$ and 2000$\times$ solar as dash-dot and dotted lines, respectively.} Mass-loss rates computed from the model output are shown in the legend.}

\label{fig:gj1214_tv}
\end{figure*}

\begin{figure*}[!t]
    \centering
    \includegraphics[width=0.95\textwidth]{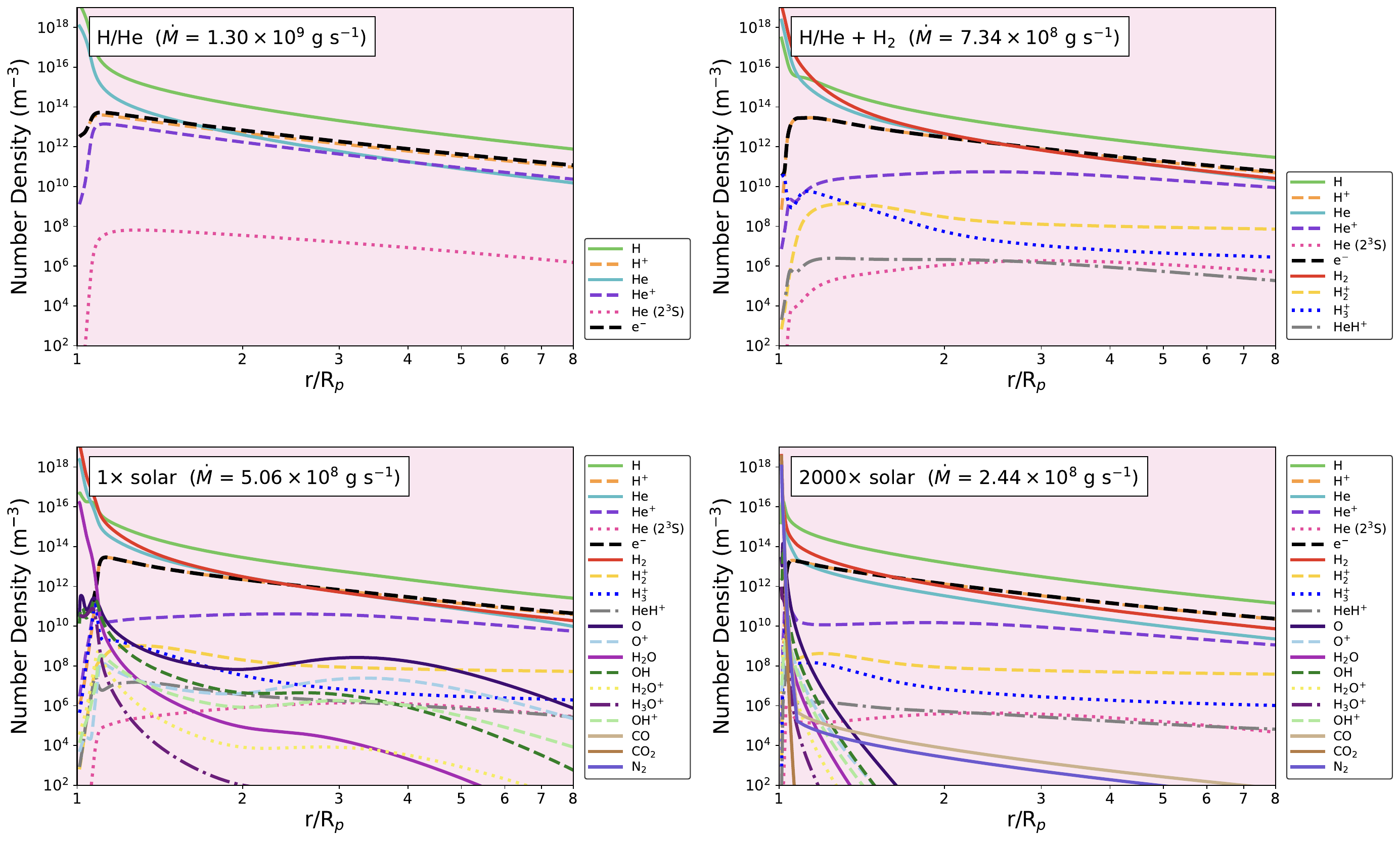}
   \caption{Number density profiles for GJ~1214b. \textit{Top left:} \textcolor{black}{Model~1.} \textit{Top right:} \textcolor{black}{Model~2.} \textit{Bottom left:} \textcolor{black}{Model~3} at 1$\times$ solar metallicity. \textit{Bottom right:} \textcolor{black}{Model~3} at 2000$\times$ solar metallicity, consistent with the best-match lower/middle atmosphere model of \citet{Lavvas_Paraskevaidou_Arfaux_2024}. The mass-loss rate for each model is indicated in the panel header. \textcolor{black}{In the 2000$\times$ solar case, the base of the thermosphere is rich in O-bearing species (H$_2$O, OH, and O) that are rapidly destroyed above $\sim$1.5~$\Rp$.}}

    \label{fig:gj1214_comp}
\end{figure*}

The H/He model \textcolor{black}{(Model 1)} treats the upper atmosphere as composed entirely of atomic and ionic hydrogen and helium, consistent with the Parker wind model fits to the \HeI\ observations for sub-Neptunes \textcolor{black}{\citep{Lampon2021, Dossantos2022A&A...659A..62D}}. The resulting mass-loss rate is $\mdot = 1.30 \times 10^9$~g~s$^{-1}$. Temperature and velocity profiles across all four cases are shown in Fig.~\ref{fig:gj1214_tv}; species number densities are shown in Fig.~\ref{fig:gj1214_comp}. For a more detailed analysis of this model and comparison with hot Jupiter models, see \citet{Taylor2026}.

Extending the network to include H$_2$, H$_2^+$, H$_3^+$, and HeH$^+$ \textcolor{black}{(Model 2)} modifies the thermal structure, ionization balance, and metastable helium population relative to the H/He model. The mass-loss rate decreases to $\dot{M} = 7.34 \times 10^8$~g~s$^{-1}$, a factor of $\sim$1.8 lower than in the H/He model. \textcolor{black}{The higher mean molecular weight of H$_2$ alone accounts for a small part of this: in a test of Model~2 without H$_3^+$ cooling, the mass-loss rate is $1.2\times10^9$~g~s$^{-1}$. Most of the mass-loss rate reduction is due to H$_3^+$ cooling, which removes about 40\% of the absorbed stellar power near the base of the thermosphere. Model~2 nevertheless has a higher peak temperature (3040~K) than Model~1, because temperature measures the energy per particle, whereas the expansion of the atmosphere depends on the energy per unit mass, through the scale height, $H = k_{\rm B}T/(\mu m_{\rm H} g)$, and the sound speed, which both scale with $T/\mu$. In the heavier gas of Model~2, the same energy per unit mass corresponds to a higher temperature, so the gas is hotter without being more extended; without H$_3^+$ cooling the peak would be $\sim$3700~K instead.} Because $\dot{M} = 4\pi r^2 \rho v$, the decrease in mass-loss rate across the model hierarchy \textcolor{black}{follows the density} rather than the temperature or velocity, which vary non-monotonically (\textcolor{black}{Fig.}~\ref{fig:gj1214_tv}).

\subsubsection{H/He + \texorpdfstring{H$_2$}{H2} + \texorpdfstring{H$_2$O}{H2O} upper atmosphere model} \label{sec:gj1214_water}
We now introduce the full water and oxygen chemistry network \textcolor{black}{(Model 3)} with lower boundary conditions set from our lower/middle atmosphere model. We present results for two metallicities: 1$\times$ solar, which serves as a baseline to isolate the effect of the water chemistry network itself at minimal enrichment, and 2000$\times$ solar, which corresponds to the best-match metallicity for GJ~1214b from \citet{Lavvas_Paraskevaidou_Arfaux_2024}.

At 1$\times$ solar metallicity, the water chemistry network introduces additional molecular cooling from H$_2$O, OH, OH$^+$, and H$_3$O$^+$ while adding oxygen-bearing species to the composition. The peak temperature is $\sim$3050~K, similar to the H/He + H$_2$ model. \textcolor{black}{The water network increases the absorbed stellar power, but most of the increase is radiated away, and the atmosphere is slightly cooler at high altitudes than in Model~2 (Fig.~\ref{fig:gj1214_tv}).} The mass-loss rate is $\mdot = 5.06 \times 10^8$~g~s$^{-1}$, a factor of $\sim$1.5 lower than the H/He + H$_2$ model. \textcolor{black}{Because the mean molecular weight changes little at 1$\times$ solar, the lower mass-loss rate relative to Model~2 is due mainly to the additional radiative cooling by the water-group species.} As shown in Fig.~\ref{fig:gj1214_comp} (bottom left), H$_2$ and H dominate the composition throughout the atmosphere. H$_2$O is rapidly photodissociated near the base of the model, producing OH and O; OH in turn dissociates to O + H at higher altitudes. Atomic O and OH persist at intermediate altitudes before declining, while the molecular ions H$_3$O$^+$, H$_2$O$^+$, and H$_2^+$ are present near the lower boundary and fall off rapidly with altitude as the density decreases.

At 2000$\times$ solar metallicity, consistent with the best-match lower/middle atmosphere model of \citet{Lavvas_Paraskevaidou_Arfaux_2024}, the thermosphere is dominated near the base by a rich mixture of molecular and oxygen-bearing species, H$_2$O, CO$_2$, CO, and N$_2$. The peak temperature drops to $\sim$2800~K, and the mass-loss rate falls to $\mdot = 2.44 \times 10^8$~g~s$^{-1}$, a factor of $\sim$5.3 lower than the H/He-only baseline and a factor of $\sim$2 lower than the 1$\times$ solar metallicity model. \textcolor{black}{As shown in Fig.~\ref{fig:gj1214_lowmid}, above 1~$\mu$bar, the temperature first rises because the photodissociation of H$_2$O and its products, and the exothermic chemistry that follows, heat the gas, a heating that we represent with the molecular line heating efficiency $\eta_{\rm ml}$. It drops near 0.001~$\mu$bar, where these molecules have been dissociated and OH cooling is strongest, and rises again where XUV absorption by H, He, and O exceeds the radiative cooling (Sect.~\ref{sec:energy}). The escape model does not include absorption of thermal radiation from deeper layers.} \textcolor{black}{The absorbed stellar power is slightly higher than at 1$\times$ solar, but the radiative cooling at the base of the thermosphere is much stronger (Sect.~\ref{sec:energy}), and together with the higher mean molecular weight, this \textcolor{black}{weakens} escape.} The He(2$^3$S) population is strongly \textcolor{black}{reduced} relative to all previous models: the combination of a relatively high mean molecular weight atmosphere and efficient molecular cooling \textcolor{black}{weakens} escape, resulting in stronger diffusive separation between He and H that collectively reduces the He(2$^3$S) population at high altitudes. The composition profile shown in Fig.~\ref{fig:gj1214_comp} (bottom right) reflects the dominant role of oxygen chemistry at this metallicity: unlike the 1$\times$ solar case where H and H$_2$ dominate throughout, here the base of the thermosphere contains a high concentration of O-bearing species, primarily H$_2$O,
CO$_2$, and CO, whose photodissociation and neutral exchange reactions
(e.g., H$_2$ + OH $\rightarrow$ H + H$_2$O) dominate the chemical throughput
near the lower boundary (Sect.~\ref{sec:reduced}), before these species are photolyzed at higher altitudes. The metastable He($2\,^3S$) population is set by a balance between production via radiative
recombination, He$^+$ + $e^-$ $\rightarrow$ He($2\,^3S$) + $h\nu$, and loss primarily through
collisional (Penning) ionization by neutral hydrogen, H + He($2\,^3S$) $\rightarrow$ H$^+$ + He + $e^-$,
which dominates over radiative decay and electron quenching in all four cases. This balance is unchanged by the water and oxygen chemistry network; the progressive \textcolor{black}{reduction} of the population instead reflects a shrinking He$^+$ and electron supply as increased mean molecular weight reduces the overall density in the escaping atmosphere.

\begin{figure*}[!htb]
    \centering

    \includegraphics[width=0.9\textwidth]{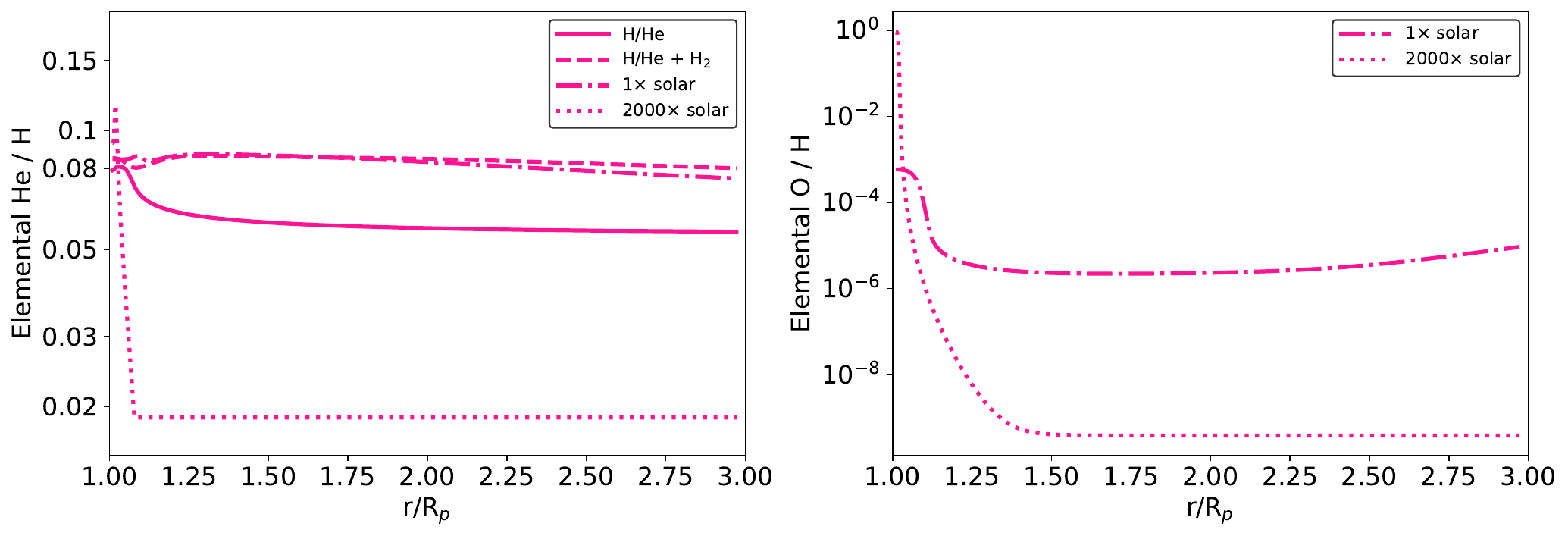}
    \caption{Elemental He/H (left) and O/H (right) ratios as a function of radius for GJ~1214b models, illustrating diffusive separation of both helium and oxygen. For the 2000$\times$ model, helium drops from its lower boundary value \textcolor{black}{to} a plateau of $\sim$0.018 above $\sim$1.1~$\Rp$, representing modest but significant depletion. Oxygen undergoes far more dramatic separation, falling by more than ten orders of magnitude within $\sim$0.5~$\Rp$ of the \textcolor{black}{lower boundary} and reaching a floor near $10^{-9}$ by 1.5~$\Rp$. In both cases the crossover mass criterion of \citet{HUNTEN1987532} is not met ($m_c \approx 2.6$~amu, well below the atomic masses of both He and O), and neither species is dragged out with the bulk hydrogen flow. \textcolor{black}{The escaping flux is therefore essentially pure hydrogen. The depleted He abundance at line-forming altitudes, together with the lower density of the \textcolor{black}{reduced} outflow, explains the near-zero predicted \HeI\ transit depth.
    }}
    \label{fig:gj1214_diffusion}
\end{figure*}

\begin{figure*}[!htb]
    \centering
    \includegraphics[width=0.8\textwidth]{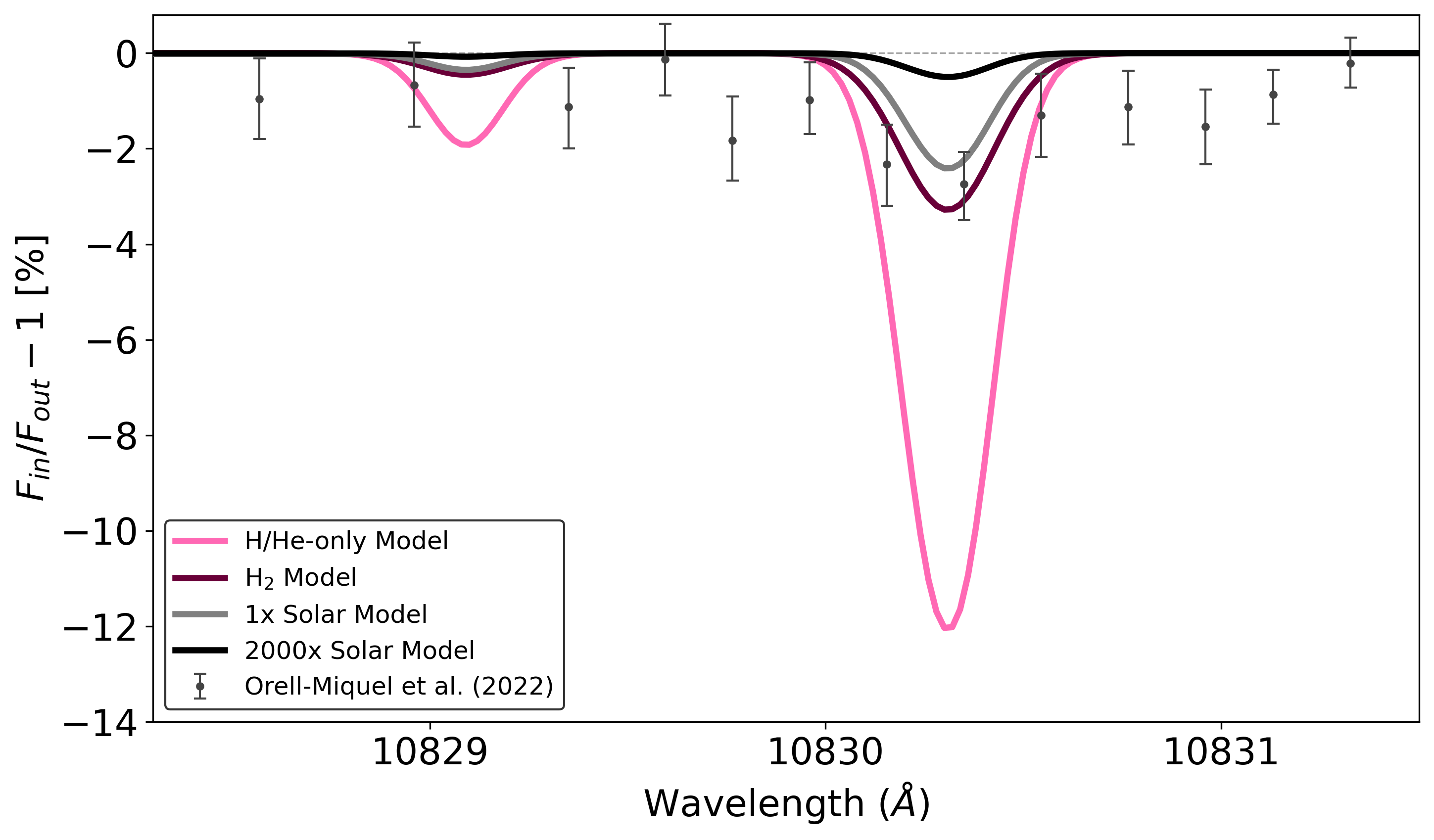}
    \caption{Predicted \HeI\ transit depth spectra for GJ~1214b \textcolor{black}{for Models~1 and~2 and for Model~3 at 1$\times$ and 2000$\times$ solar}, compared to the detection reported by \citet{Orell_2022}. The H/He-only model (pink) predicts a maximum line-core absorption of $\sim$12\%, far exceeding the observations. Each step of chemical and compositional complexity progressively suppresses the signal: the H/He + H$_2$ model (dark red) reduces the depth to $\sim$3\%, the 1$\times$ solar water model (gray) to $\sim$2\%, and the 2000$\times$ solar model (black), consistent with the metallicity of \citet{Lavvas_Paraskevaidou_Arfaux_2024}, produces a near-zero depth consistent with the majority of non-detections in the literature \citep{Kasper_2022, Allart_2023, masson2024probing}.}
    \label{fig:gj1214_hei}
\end{figure*}

The diffusive separation of both He and O species is shown explicitly in Fig.~\ref{fig:gj1214_diffusion}, consistent with the crossover mass criterion of \citet{HUNTEN1987532}: the crossover mass in this model is $m_c \approx 2.6$~amu, well below the atomic masses of both He (4~amu) and O (16~amu), requiring a hydrogen mass flux of at least $3.28 \times 10^8~\mathrm{g\,s^{-1}}$ to drag He out with the bulk flow, above the actual mass-loss rate of $\dot{M} = 2.44 \times 10^8~\mathrm{g\,s^{-1}}$. Helium drops from its lower boundary value to a plateau of $\sim$0.018 above $\sim$1.1~$R_p$, while oxygen undergoes far more dramatic separation, falling by more than ten orders of magnitude within $\sim$0.5~$R_p$ of the lower boundary. The predicted \HeI\ transit depth for the 2000$\times$ solar model is essentially zero, consistent with the majority of non-detections in the literature \citep{Kasper_2022, masson2024probing, Allart_2023}. Figure~\ref{fig:gj1214_hei} shows the full progression of predicted transit depths across all four cases, illustrating how each step of added chemical complexity monotonically suppresses the \HeI\ signal from $\sim$12\% in the H/He-only case to an undetectable level at the \textcolor{black}{JWST-inferred} metallicity. The largest drop occurs between H/He-only and H/He~+~H$_2$ ($\sim$12\% to $\sim$3\%), despite only a $\sim$1.8$\times$ decrease in mass-loss rate. This is because the metastable He(2$^3$S) population itself drops by roughly two orders of magnitude between the H/He-only and H/He~+~H$_2$ models (Fig.~\ref{fig:gj1214_comp}, pink curve), a much larger change than the $\sim$1.8$\times$ decrease in mass-loss rate alone would suggest. This population drop is driven primarily by a \textcolor{black}{reduction} of the He$^+$ reservoir available to recombine into He($2\,^3S$): comparing the H/He-only and H/He~+~H$_2$ density profiles (Fig.~\ref{fig:gj1214_comp}), the He$^+$ density itself falls by roughly three orders of magnitude between the two models, consistent with the additional loss channels for He$^+$ introduced by the ion-molecule chemistry of H$_2$ (e.g., charge exchange forming H$_2^+$ and HeH$^+$). We note that reproducing this suppression by lowering $\eta_{\rm pe}$ alone within the H/He-only model would require an implausibly low efficiency of $<5\%$. This is not physically achievable: even in a nearly fully neutral gas ($x_e \sim 10^{-6}$), well below the ionization levels in our models, the photoelectron heating efficiency saturates near 15--20\% \citep{cecchi-pestellini_relative_2009}. 

\subsection{GJ~3470b} \label{sec:gj3470}
GJ~3470b is a warm Neptune ($M_p = 0.035~M_{\text{Jup}}$, $R_p = 0.388~R_{\text{Jup}}$) with an equilibrium temperature of $\sim$673 K orbiting an M2 dwarf, making it one of the most favorable targets for atmospheric escape observations among sub-Jovian planets. It hosts a large escaping hydrogen exosphere, detected in Ly$\alpha$ at high significance \citep{bourrier_hubble_2018}. \HeI\ absorption has been robustly detected by multiple independent groups \citep{ninan_evidence_2020, palle_he_2020, Allart_2023, masson2024probing}, though the inferred depths vary across epochs, suggesting either variability or systematic differences between instruments. \textcolor{black}{Parker wind fits require a highly sub-solar He/H ratio in the escaping gas to reproduce the observed \HeI\ depths \citep{Lampon2021}, and the degeneracy between temperature, mass-loss rate, and He/H in these models leaves open whether this ratio is physical.} JWST NIRCam observations reveal H$_2$O, CO$_2$, SO$_2$, and CH$_4$ features \citep{beatty2024sulfur}, confirming that GJ~3470b hosts a metal-enriched, water-bearing atmosphere. This combination of a robust \HeI\ detection and a well-constrained high metallicity makes GJ~3470b a particularly powerful test case for our water chemistry escape model. We present results for GJ~3470b  \textcolor{black}{across the same hierarchy: an H/He baseline (Model~1), an H/He + H$_2$ model following \citet{Taylor2026} (Model~2), and the new H/He + H$_2$ + H$_2$O model (Model~3) at 1$\times$ and 200$\times$ solar.}  We use a photoelectron heating efficiency of 70\% for all models of GJ~3470b and GJ~3090b, selected to match the observed \HeI\ line depths. While values of 25--50\% are more commonly adopted in the literature, we note that the photoelectron heating efficiency is degenerate with the incident XUV/EUV flux, which is itself highly uncertain for both systems given that we rely on a proxy stellar spectrum (Sect.~\ref{sec:stellar}). A factor of $\sim$2 increase in $\eta_{\rm pe}$ is therefore physically equivalent to an increase in the stellar XUV flux, which is well within the systematic uncertainty of the GJ~649 analog spectrum scaled to GJ~3470 and GJ~3090.

\subsubsection{Lower/middle atmosphere model}
\begin{figure*}[!htb]
    \centering
    \includegraphics[width=0.45\textwidth]{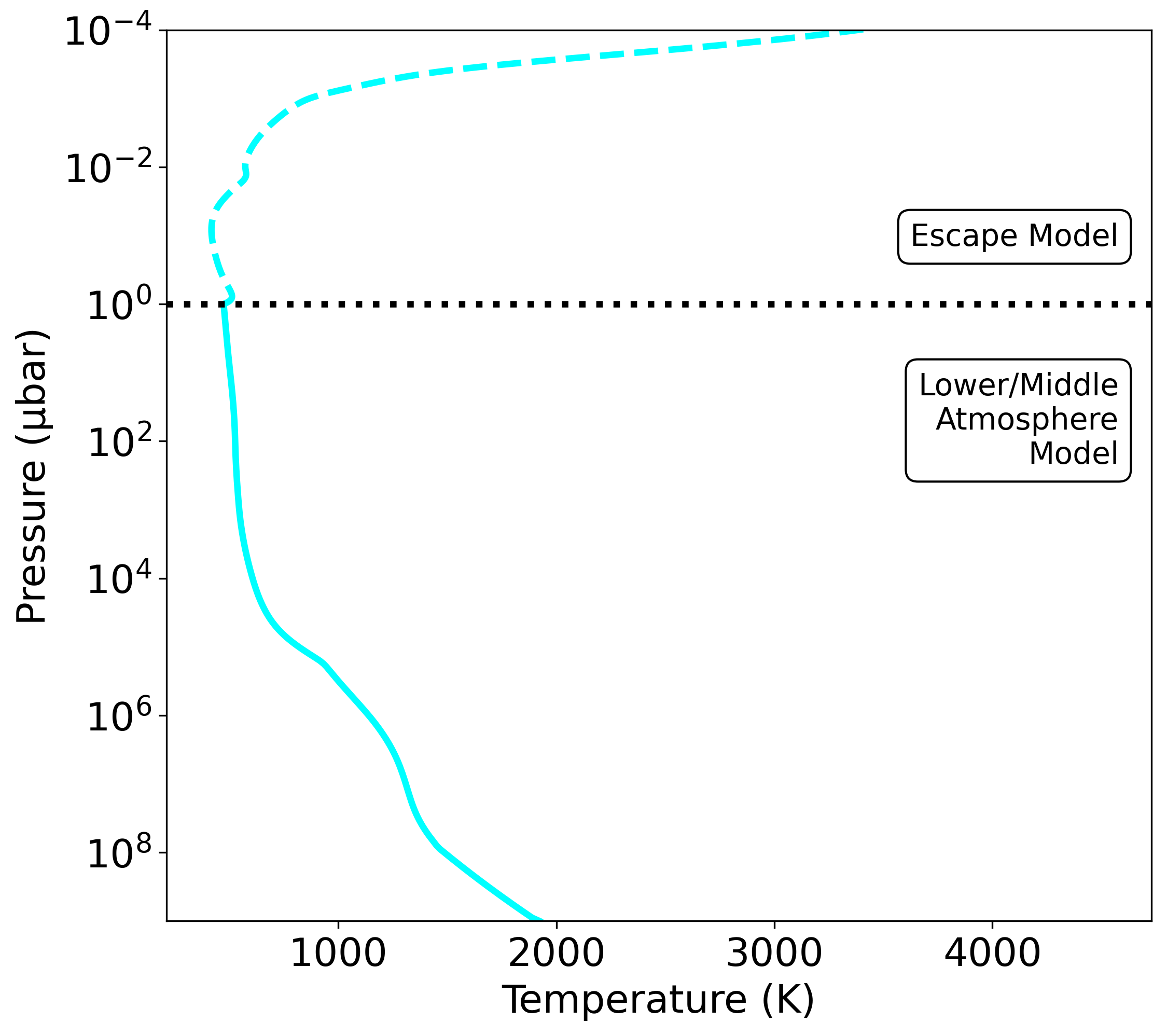}
    \includegraphics[width=0.45\textwidth]{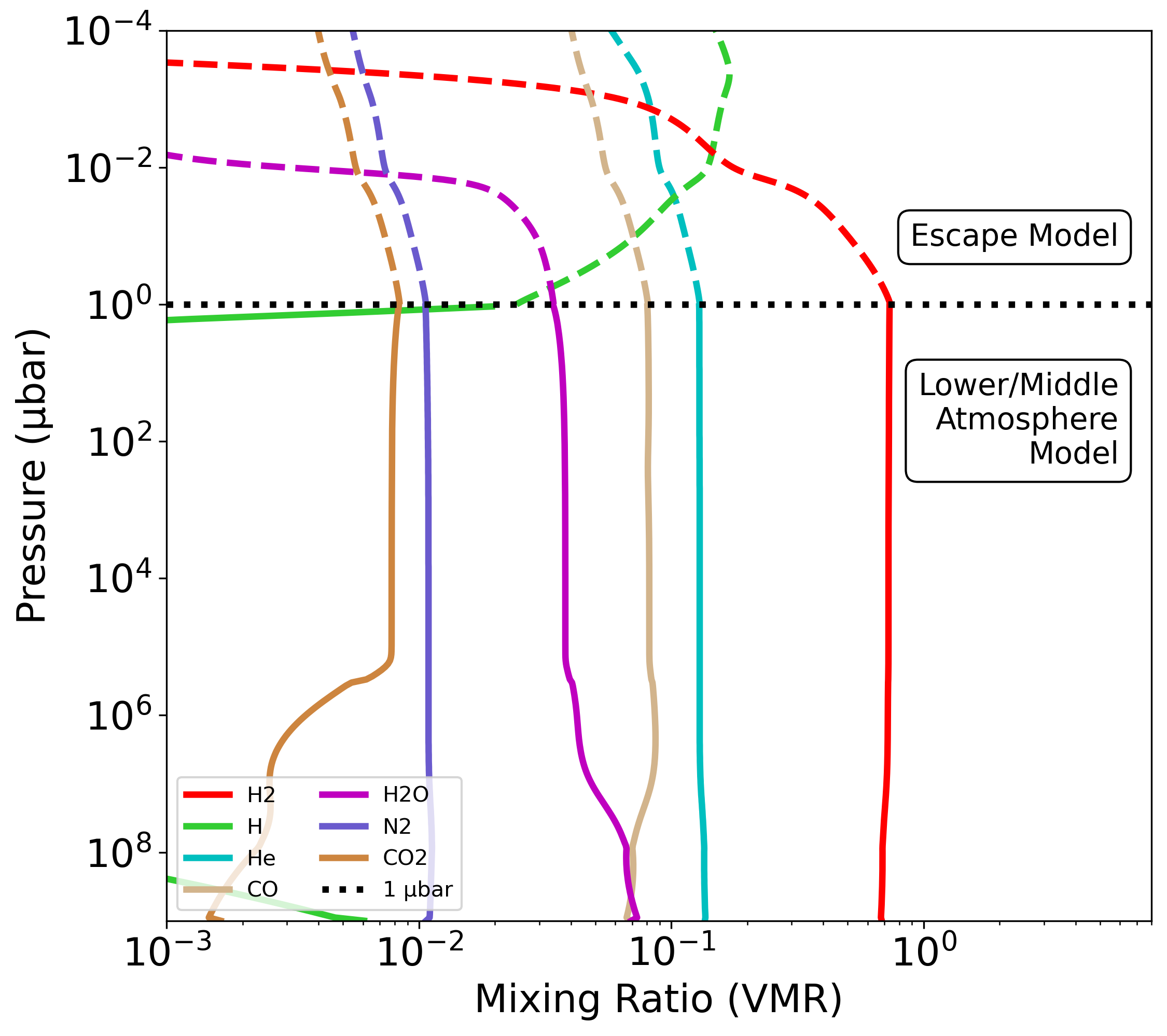}
    \caption{Lower/middle atmosphere model results for GJ~3470b \textcolor{black}{at 200$\times$ solar metallicity} in solid lines, with the upper atmosphere model \textcolor{black}{(Model~3 at 200$\times$ solar metallicity, Sect.~\ref{sec:gj3470_water})} in dotted lines above the 1 $\mu$bar level. \textit{Left:} Temperature-Pressure profile. \textit{Right:} Mixing ratio of dominant species as a function of pressure.}

    \label{fig:gj3470_lowmid}
\end{figure*}

\begin{figure*}[!htb]
    \centering
    \includegraphics[width=0.7\textwidth]{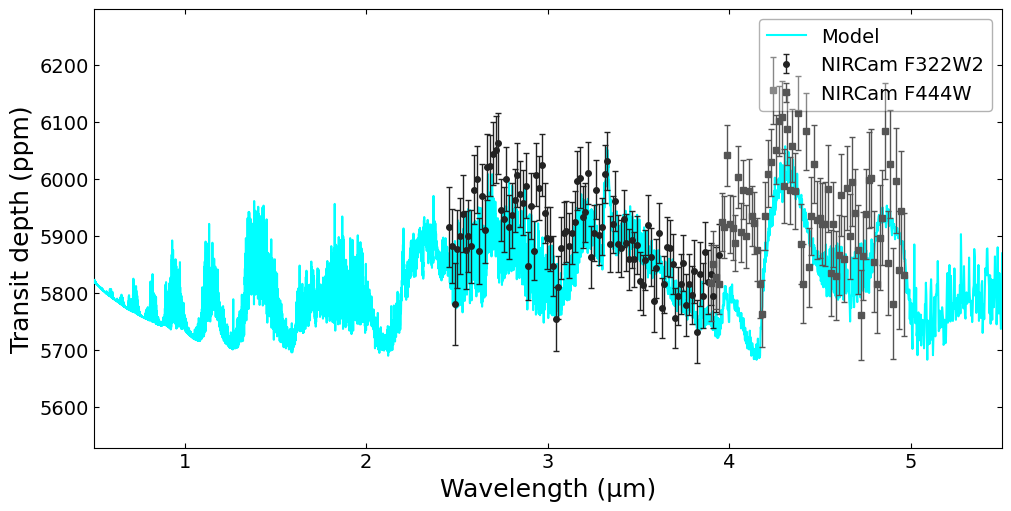}
    \caption{Predicted continuum transit spectrum for GJ~3470b from the lower/middle atmosphere model at 200$\times$ solar metallicity.}

    \label{fig:gj3470_transit_cont}
\end{figure*}

We begin with the lower and middle atmosphere structure for GJ 3470b shown
in Fig.~\ref{fig:gj3470_lowmid}. We adopt our best-match photochemical model, which has 200$\times$ solar metallicity and provides the
closest agreement with the JWST NIRCam observations of \citet{beatty2024sulfur}, who detect H$_2$O,
CO$_2$, SO$_2$, and CH$_4$, as shown in Fig.~\ref{fig:gj3470_transit_cont}.

\subsubsection{H/He and H/He + \texorpdfstring{H$_2$}{H2} upper atmosphere models}
\begin{figure*}[!htb]
    \centering
    \includegraphics[width=0.98\textwidth]{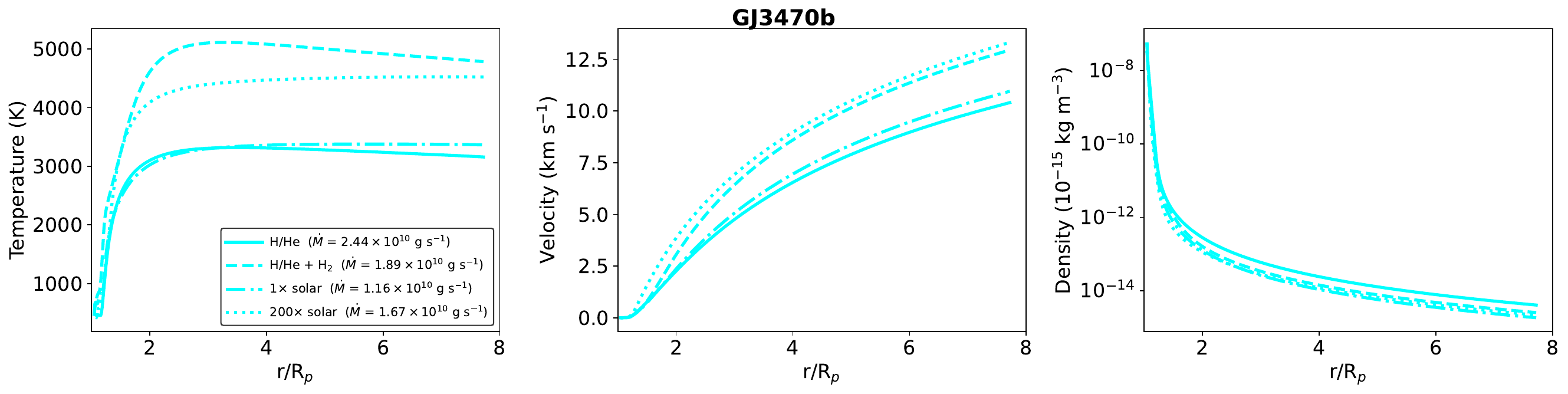}
   \caption{\textcolor{black}{Same as Fig.~\ref{fig:gj1214_tv} but for GJ~3470b, with Model~3 at 1$\times$ and 200$\times$ solar.} Mass-loss rates computed from the model output are shown in the legend.}

\label{fig:gj3470_tv}
\end{figure*}

\begin{figure*}[!htb]
    \centering
    \includegraphics[width=0.95\textwidth]{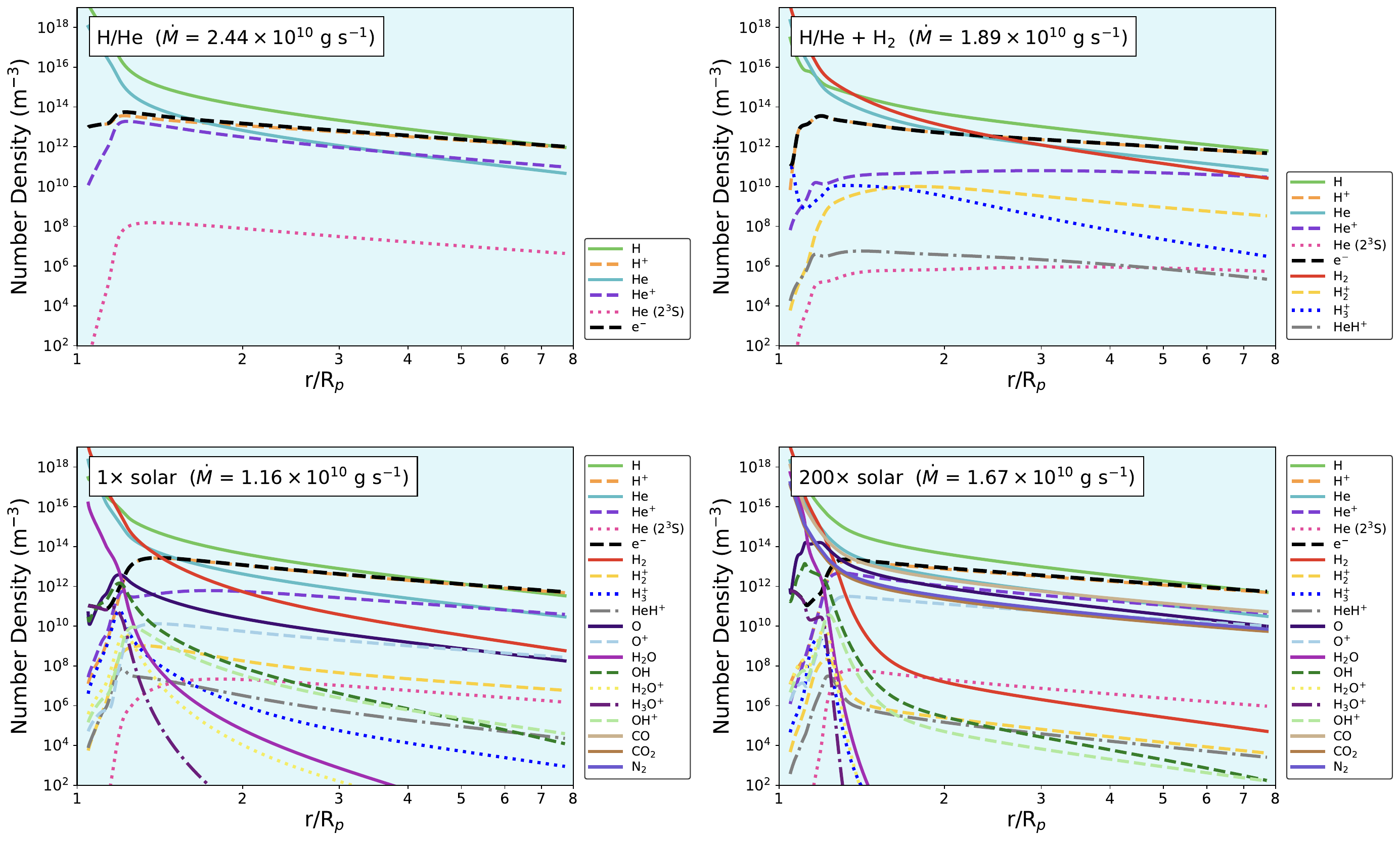}
 \caption{\textcolor{black}{Same as Fig.~\ref{fig:gj1214_comp} but for GJ~3470b, with Model~3 at 1$\times$ (bottom left) and 200$\times$ solar (bottom right).} In contrast to GJ~1214b, H$_2$ and H dominate throughout the atmosphere at both metallicities, reflecting the stronger outflow driven by GJ~3470's more active M2 host star. The oxygen-bearing species introduced by the water chemistry network are present near the lower boundary but decline less steeply with altitude than in GJ~1214b, consistent with the higher escape rate and weaker diffusive separation.}

    \label{fig:gj3470_comp}
\end{figure*}

The H/He model \textcolor{black}{(Model 1)} for GJ~3470b produces a significantly stronger outflow than for GJ~1214b, reflecting the higher incident XUV flux from GJ~3470's more active M2 host star. The temperature profile peaks at $\sim$3300~K and the mass-loss rate is $\mdot = 2.44 \times 10^{10}$~g~s$^{-1}$, roughly 20 times higher than for GJ~1214b. Temperature and velocity profiles across all four cases are shown in Fig.~\ref{fig:gj3470_tv}; species number densities are shown in Fig.~\ref{fig:gj3470_comp}. \textcolor{black}{As for GJ~1214b, the peak temperature is higher in Model~2 than in Model~1, while the mass-loss rate is lower. The stellar heating per unit mass in the outflow is about twice as high in Model~2 as in Model~1 ($1.0\times10^4$ versus $4.8\times10^3$~W~kg$^{-1}$ at 2~$R_{\rm p}$), and the heavier gas reaches a higher temperature for the same energy per unit mass (Sect.~\ref{sec:gj1214}). H$_3^+$ cooling, which removes about 20\% of the absorbed stellar power, and the higher mean molecular weight in the lower thermosphere reduce the density of the outflow, which outweighs the higher velocity, so the mass-loss rate decreases.}

\subsubsection{H/He + \texorpdfstring{H$_2$}{H2} + \texorpdfstring{H$_2$}{H2}O upper atmosphere model} \label{sec:gj3470_water}
\begin{figure*}[!htb]
    \centering
    \includegraphics[width=0.45\textwidth]{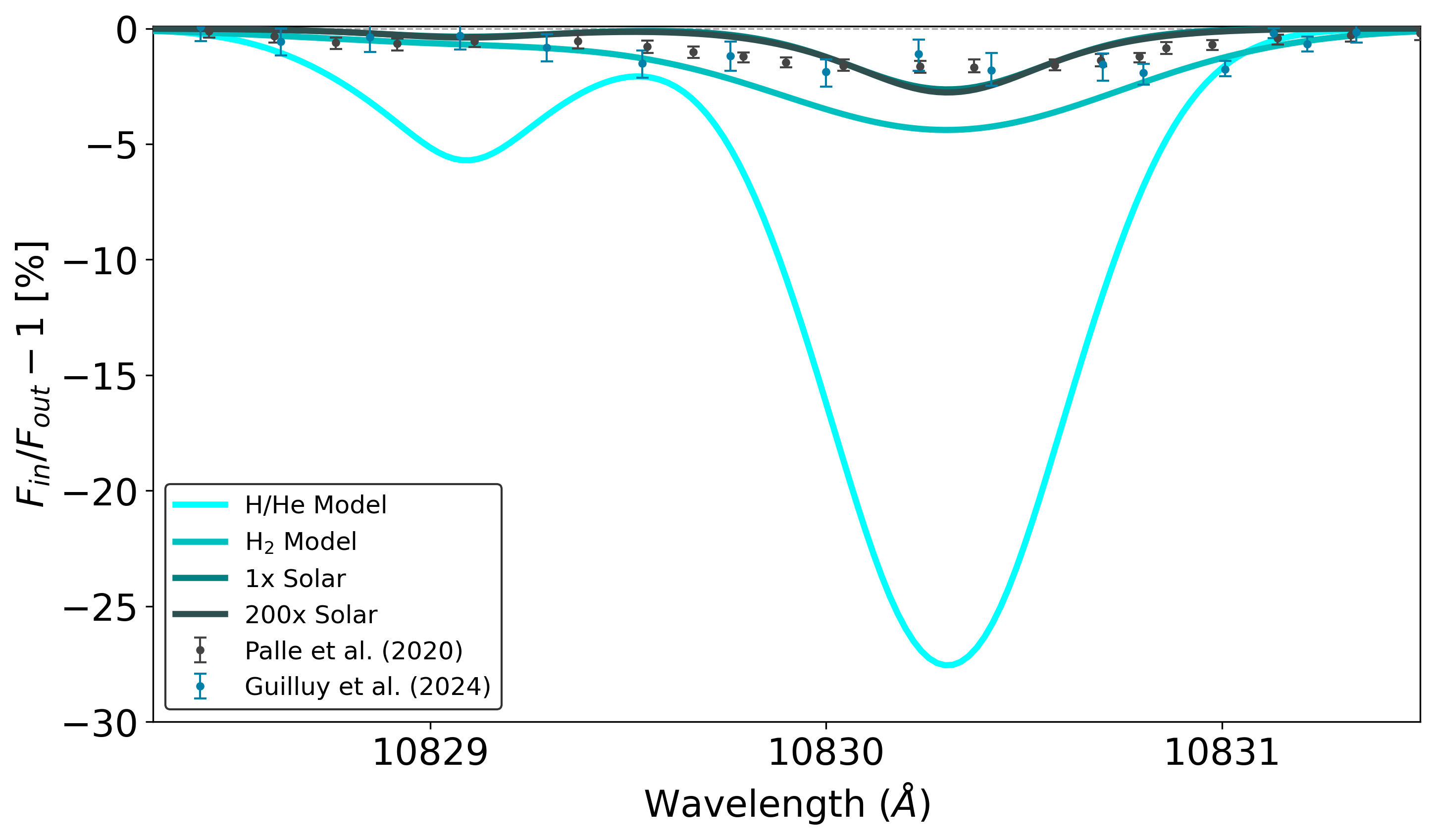}
    \includegraphics[width=0.45\textwidth]{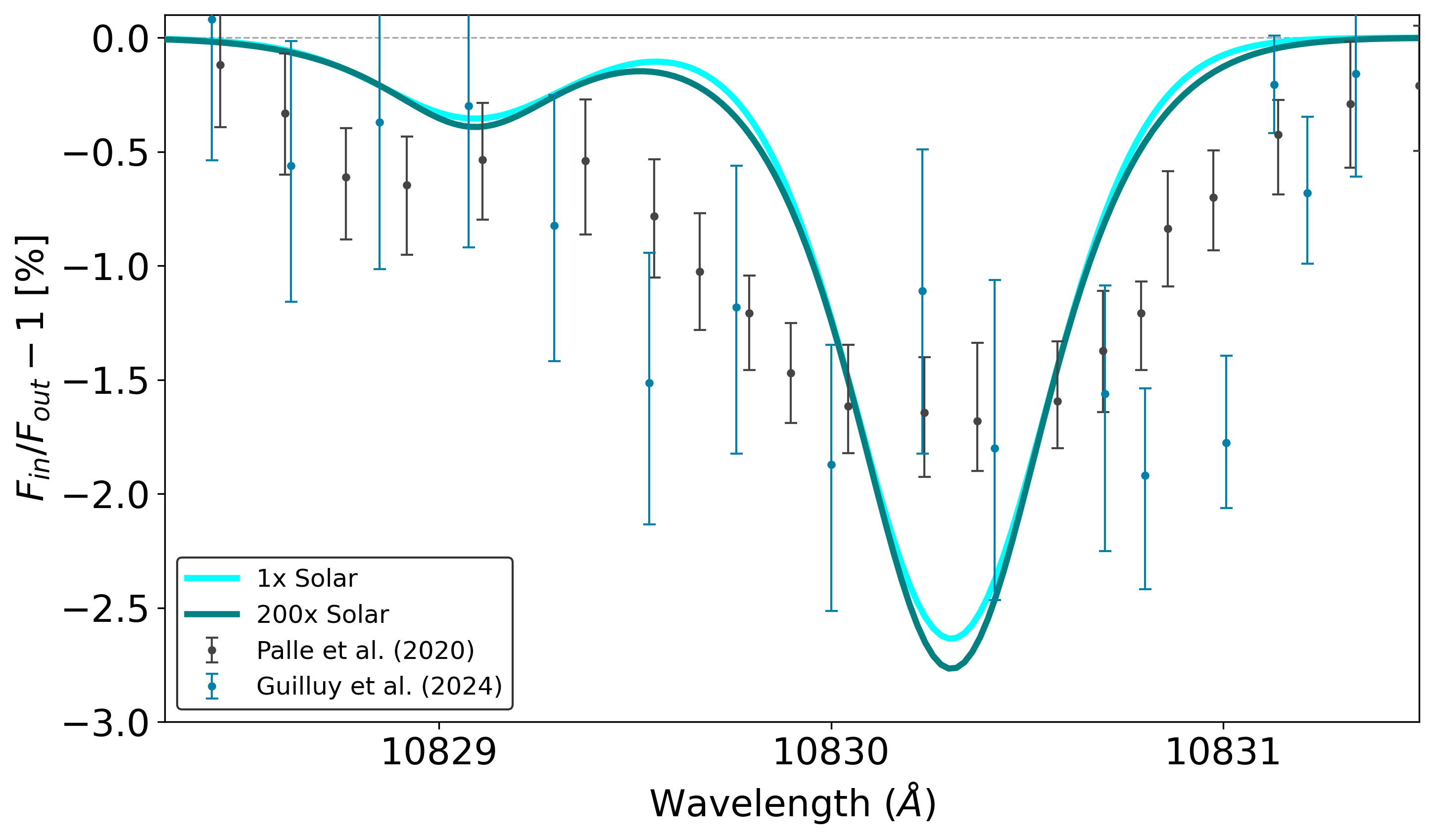}
    \caption{Predicted \HeI\ transit depth spectra for GJ~3470b \textcolor{black}{for Models~1 and~2 and for Model~3 at 1$\times$ and 200$\times$ solar}, compared to observations from \citet{palle_he_2020} and \citet{guilluy_gaps_2024}. \textcolor{black}{Model~3 at 1$\times$ and 200$\times$ solar} (cyan curves) both predict $\sim$2.6\%, consistent with the observed detections and in contrast to the H/He-only model which dramatically overpredicts the signal.}
    \label{fig:gj3470_hei}
\end{figure*}

We present water chemistry model \textcolor{black}{(Model 3)} results for GJ~3470b at two metallicities: 1$\times$ solar metallicity as a network baseline, and 200$\times$ solar metallicity consistent with our best-match lower/middle atmosphere model. At 1$\times$ solar metallicity, the water and oxygen chemistry network \textcolor{black}{yields a peak temperature of $\sim$3400~K and a mass-loss rate of} $\mdot = 1.16 \times 10^{10}$~g~s$^{-1}$, a factor of $\sim$2.1 lower than the H/He-only baseline (and $\sim$1.6 lower than the H/He + H$_2$ model). The composition at this metallicity is shown in Fig.~\ref{fig:gj3470_comp} (bottom left). The predicted \HeI\ transit depth is $\sim$2.6\%, consistent with the detections of \citet{palle_he_2020} and \citet{guilluy_gaps_2024}, as shown in Fig.~\ref{fig:gj3470_hei}.

At 200$\times$ solar metallicity, the peak temperature rises dramatically to $\sim$4500~K and the mass-loss rate increases to $\mdot = 1.67 \times 10^{10}$~g~s$^{-1}$, as shown in Figs.~\ref{fig:gj3470_tv} and~\ref{fig:gj3470_comp} (bottom right). \textcolor{black}{This increase reflects a different response to metallicity than for GJ~1214b. At 200$\times$ solar, the densities of OH$^+$ and H$_3$O$^+$, which dominate the radiative cooling above the base of the thermosphere at 1$\times$ solar, are much lower, due to changes in ion chemistry for higher metallicity. The radiative cooling rate therefore decreases, and the hotter, more extended atmosphere also absorbs more stellar energy per unit mass at high altitudes. Both effects raise the net heating and the temperature, which outweighs the effect of the higher mean molecular weight, so the mass-loss rate increases.}

\begin{figure*}[!htb]
    \centering
    \includegraphics[width=0.9\textwidth]{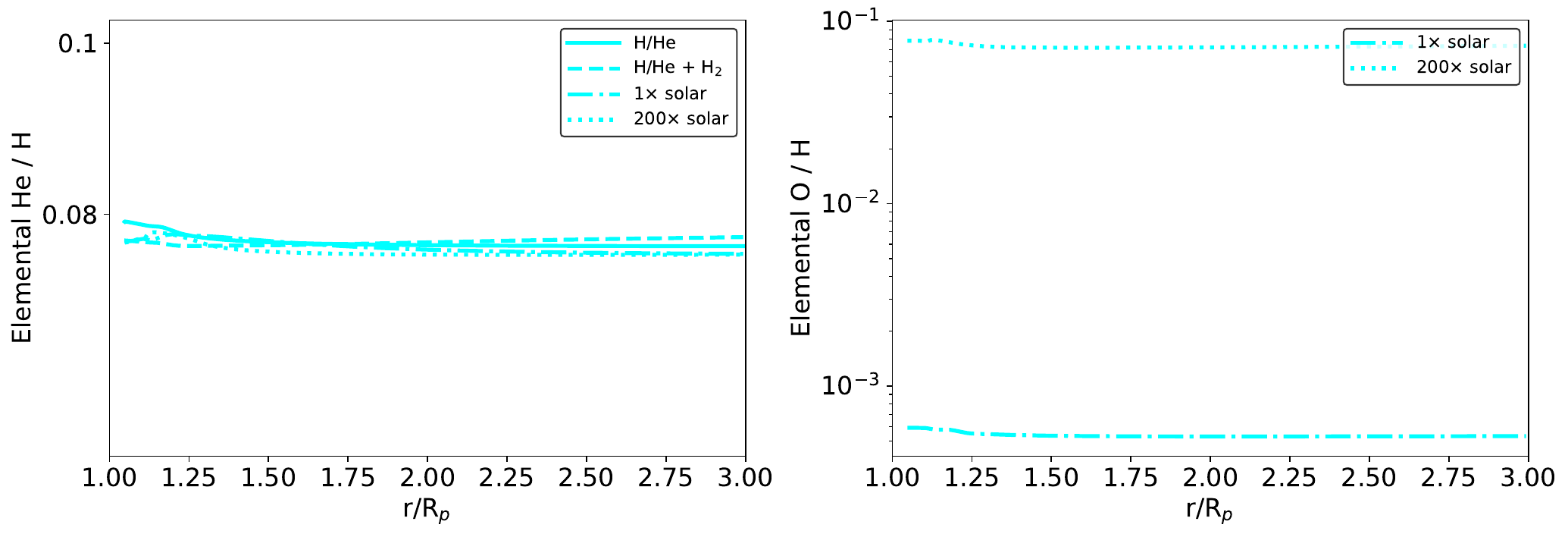}
    \caption{Elemental He/H (left) and O/H (right) ratios as a function of radius for GJ~3470b models. The crossover mass of $\sim$47~amu exceeds the atomic masses of both He and O, so both species are advected out with the bulk hydrogen flow rather than diffusively settling. This contrasts with GJ~1214b (Fig.~\ref{fig:gj1214_diffusion}), where both species undergo strong diffusive separation.}

    \label{fig:gj3470_diffusion}
\end{figure*}

The diffusive separation behavior for GJ~3470b contrasts sharply with GJ~1214b. The crossover mass in the 200$\times$ solar model is $\sim$47~amu (requiring only $4.11\times10^8$ g s$^{-1}$ to drag He), well above the atomic masses of both He and O. Both species are therefore dragged out with the bulk hydrogen outflow rather than undergoing diffusive separation, as shown in Fig.~\ref{fig:gj3470_diffusion}.    \textcolor{black}{The elemental He/H ratio stays at its lower-boundary value of $\approx$0.08 (Fig.~\ref{fig:gj3470_diffusion}, left); the escaping gas therefore has the same He/H as the base of the thermosphere.} This result is physically important: the \HeI\ signal is maintained because vigorous outflow carries He to line-forming altitudes as part of the bulk flow. The predicted \HeI\ depth remains $\sim$2.6\% across both metallicities, as shown in Fig.~\ref{fig:gj3470_hei}, consistent with the observations of \citet{palle_he_2020} and \citet{guilluy_gaps_2024} \textcolor{black}{without imposing a sub-solar He/H ratio on the escaping gas, as is done in Parker wind models \citep{Lampon2021}.} This near-identical depth across a factor of 200 in metallicity reflects the crossover mass
remaining well above the He and O masses at both metallicities (Sect.~\ref{sec:dis}),
so the vigorous, XUV-dominated escape regime sets the signal rather than the mean-molecular-weight impacts. This contrasts with GJ~1214b, where the predicted depth changes by more than an order of magnitude across the same metallicity range because that planet sits in the diffusive
settling regime instead (Sect.~\ref{sec:gj1214}). We note that the predicted line profile in Fig.~\ref{fig:gj3470_hei} is somewhat narrower
than the observed absorption reported by \citet{palle_he_2020} and \citet{guilluy_gaps_2024}, even
though the peak depth is well matched. \textcolor{black}{Matching the observed width requires about 10~km~s$^{-1}$ of velocity broadening beyond that in our model, which exceeds the sound speed at the radii where the line forms. Its origin cannot be identified with a 1D model; possible contributions include day-to-night flows and other 3D effects, which can only be captured by multidimensional models.}

\subsection{GJ~3090b} \label{sec:gj3090}
GJ~3090b is a sub-Neptune ($M_p = 0.0142~M_{\text{Jup}} \approx 4.5~M_\oplus$, $R_p = 0.1945~R_{\text{Jup}}$) orbiting an M3 dwarf with an equilibrium temperature of $\sim$723~K. \citet{ahrer_escaping_2025} recently presented four JWST transits using NIRISS/SOSS and NIRSpec/G395H, detecting \HeI\ with 5.5$\sigma$ significance and an amplitude of $434 \pm 79$~ppm, the first \HeI\ detection in a sub-Neptune with JWST. Crucially, this amplitude is substantially weaker than solar-metallicity escape model predictions, which the authors interpret as evidence for a metal-enriched atmosphere \textcolor{black}{reducing} the mass-loss rate. Ground-based CRIRES+ \textcolor{black}{$K$-band} transit observations find no molecular detections despite sensitivity to CH$_4$, H$_2$O, NH$_3$, and H$_2$S, with injection-recovery tests constraining the metallicity to $>$150$\times$ solar or requiring a high-altitude cloud deck at pressures $<3.3 \times 10^{-5}$~bar \citep{parker_limits_2025}. GJ~3090b is the least massive planet in our sample, and the combination of its low gravity and high equilibrium temperature means that even modest XUV irradiation could drive significant escape. The muted \HeI\ signal relative to solar-metallicity predictions, combined with the strong metallicity constraints, makes GJ~3090b an excellent observational test of whether high metallicity can explain \textcolor{black}{weak} \HeI\ escape signatures in sub-Neptunes. We present results for GJ~3090b  \textcolor{black}{across the same hierarchy: an H/He baseline (Model~1), an H/He + H$_2$ model following \citet{Taylor2026} (Model~2), and the new H/He + H$_2$ + H$_2$O model (Model~3) at 1$\times$ and 200$\times$ solar.} Similar to GJ~3470b, we use a photoelectron heating efficiency of 70\% for all models of GJ~3090b.

\subsubsection{Lower/middle atmosphere model}
\begin{figure*}[!htb]
    \centering
    \includegraphics[width=0.45\textwidth]{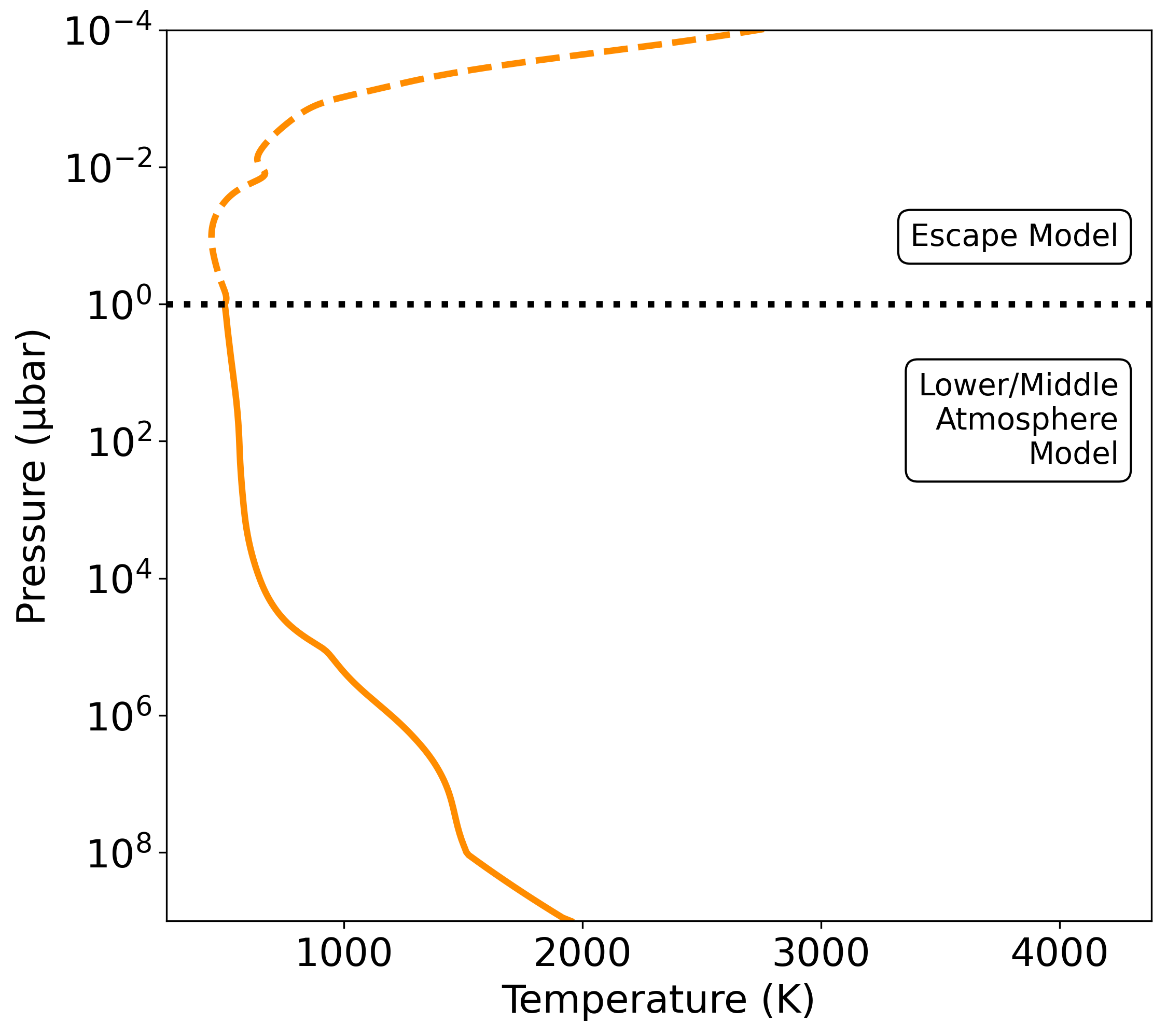}
    \includegraphics[width=0.45\textwidth]{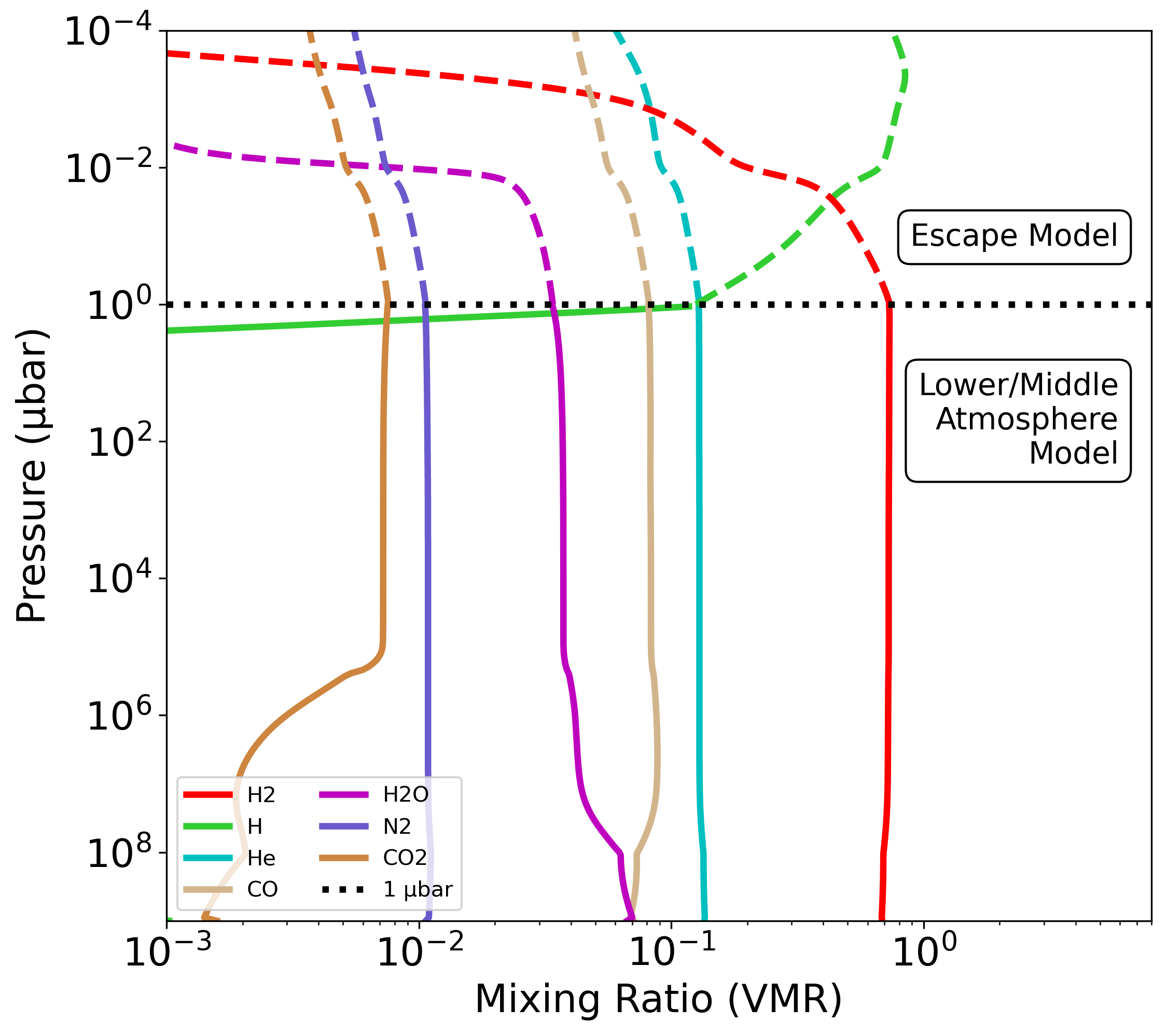}
    \caption{Lower/middle atmosphere model results for GJ~3090b \textcolor{black}{at 200$\times$ solar metallicity} in solid lines, with the upper atmosphere model \textcolor{black}{(Model~3 at 200$\times$ solar metallicity, Sect.~\ref{sec:gj3090_water})} in dotted lines above the 1 $\mu$bar level. \textit{Left:} Temperature-Pressure profile. \textit{Right:} Mixing ratio of dominant species as a function of pressure.}

    \label{fig:gj3090_lowmid}
\end{figure*}

We begin with the lower and middle atmosphere structure for GJ~3090b shown in Fig.~\ref{fig:gj3090_lowmid}. We adopt our best-match photochemical model, which has 200$\times$ solar metallicity, generally consistent with the metallicity constraints from \citet{ahrer_escaping_2025} and \citet{parker_limits_2025}, who find metallicities exceeding 100--150$\times$ solar from JWST transit spectroscopy and CRIRES+ ground-based observations, respectively.

\begin{figure*}[!htb]
    \centering
    \includegraphics[width=0.7\textwidth]{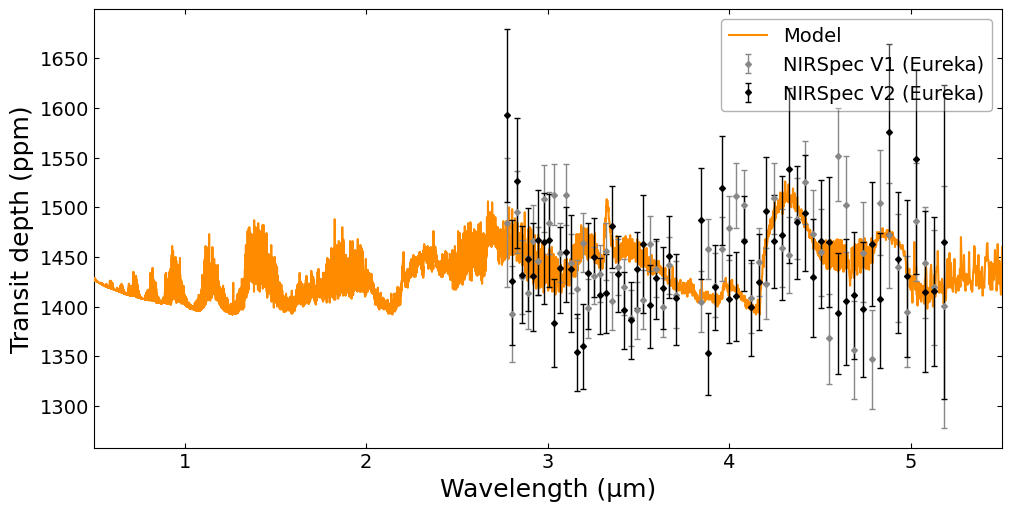}
    \caption{Predicted continuum transit spectrum for GJ~3090b from the lower/middle atmosphere model at 200$\times$ solar metallicity.}

    \label{fig:gj3090_transit_cont}
\end{figure*}

Similar to GJ~3470b, the atmosphere is enriched in H$_2$O, CO$_2$, CO, and CH$_4$, with H$_2$ remaining the dominant species throughout the lower and middle atmosphere. The transit spectrum is shown in
Fig.~\ref{fig:gj3090_transit_cont}.

\subsubsection{H/He and H/He + \texorpdfstring{H$_2$}{H2} upper atmosphere models}
\begin{figure*}[!htb]
    \centering
    \includegraphics[width=0.95\textwidth]{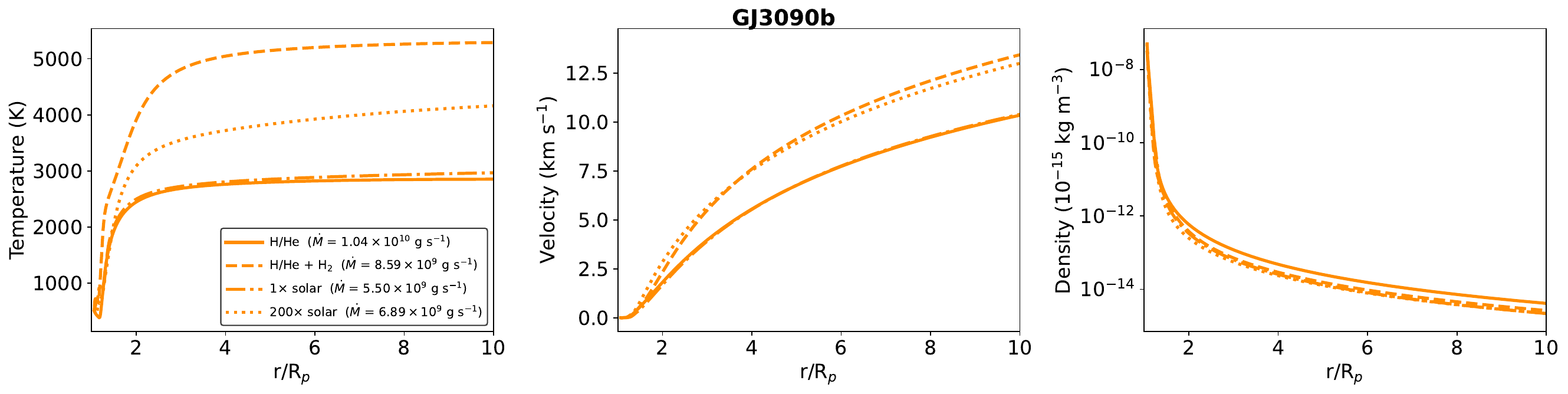}
    \caption{\textcolor{black}{Same as Fig.~\ref{fig:gj1214_tv} but for GJ~3090b, with Model~3 at 1$\times$ and 200$\times$ solar.} Mass-loss rates computed from the model output are shown in the legend.}

\label{fig:gj3090_tv}
\end{figure*}

\begin{figure*}[!htb]
    \centering
    \includegraphics[width=0.95\textwidth]{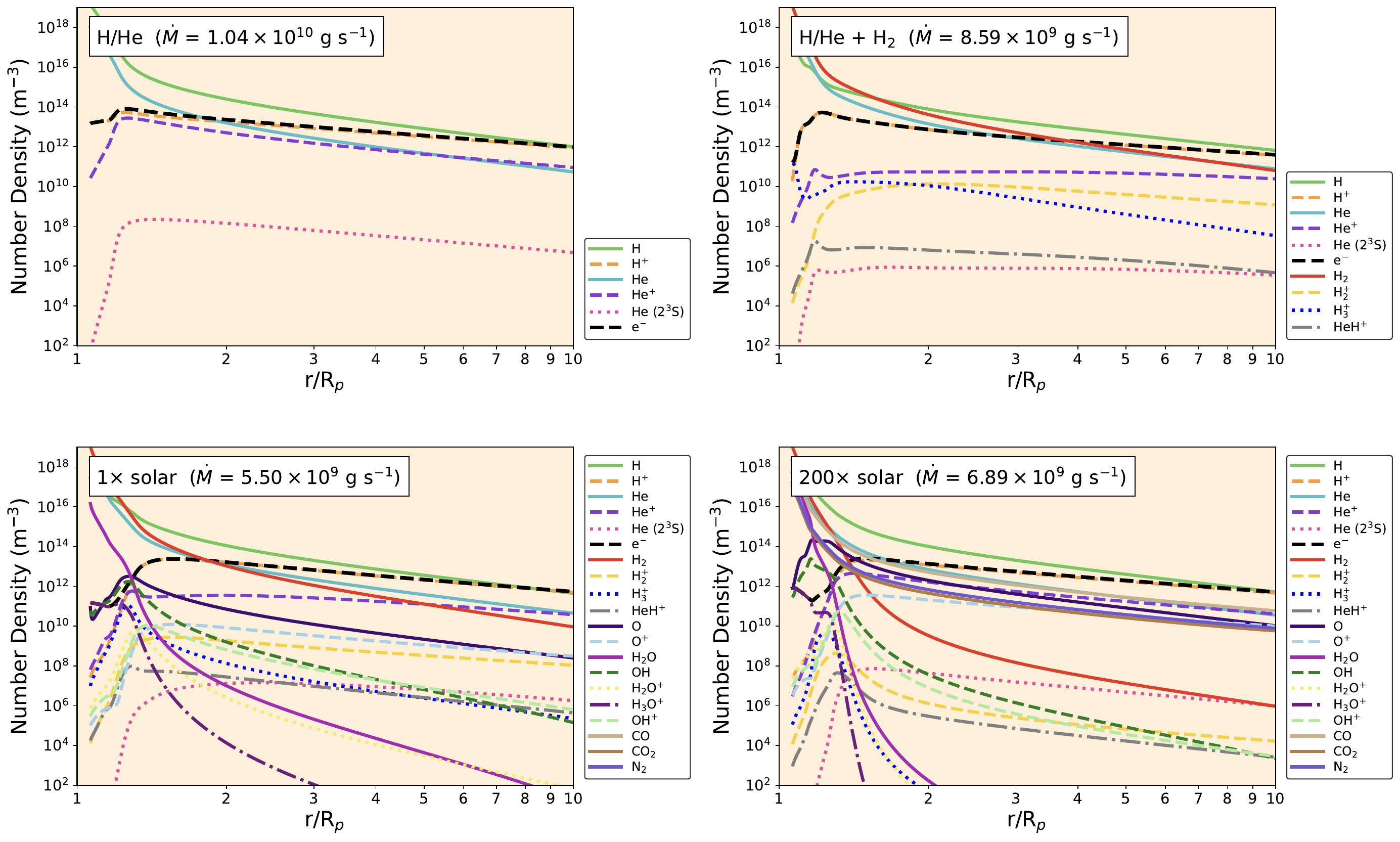}
    \caption{\textcolor{black}{Same as Fig.~\ref{fig:gj1214_comp} but for GJ~3090b, with Model~3 at 1$\times$ (bottom left) and 200$\times$ solar (bottom right).} The composition structure closely resembles GJ~3470b at both metallicities, reflecting the similar host star XUV environment and the weak diffusive separation regime ($m_{\rm cross} \sim 47$~amu) shared by both planets.}

    \label{fig:gj3090_comp}
\end{figure*}

The H/He model \textcolor{black}{(Model 1)} for GJ~3090b produces a vigorous outflow given the planet's low mass ($M_p \approx 4.5~M_\oplus$), driven by the relatively high incident XUV flux from GJ~3090's M3 host star. The temperature profile peaks at $\sim$2700~K, and the mass-loss rate is $\mdot = 1.04 \times 10^{10}$~g~s$^{-1}$. Similar to the other two planets, the atmosphere remains dominated by neutral hydrogen throughout. Temperature and velocity profiles across all four cases are shown in Fig.~\ref{fig:gj3090_tv}; species number densities are shown in Fig.~\ref{fig:gj3090_comp}.

The inclusion of H$_2$ and associated molecular ions \textcolor{black}{(Model 2)} raises the mean molecular weight and \textcolor{black}{weakens} the escape rate. The mass-loss rate decreases to $\mdot = 8.59 \times 10^{9}$~g~s$^{-1}$, a factor of $\sim$1.2 lower than the H/He model. The relatively modest \textcolor{black}{reduction} reflects the strong escape driven by GJ~3090b's low gravity and high host star XUV flux, which limits the effectiveness of the additional mean molecular weight \textcolor{black}{and H$_3^+$ cooling} in reducing the mass-loss rate.

\subsubsection{H/He + \texorpdfstring{H$_2$}{H2} + \texorpdfstring{H$_2$}{H2}O upper atmosphere model} \label{sec:gj3090_water}
We present water chemistry model \textcolor{black}{(Model 3)} results for GJ~3090b at two metallicities: 1$\times$ solar metallicity as a network baseline, and 200$\times$ solar metallicity, consistent with our best-match lower/middle atmosphere model and the metallicity constraints from \citet{ahrer_escaping_2025} and \citet{parker_limits_2025}. At 1$\times$ solar metallicity, the water chemistry network yields a peak temperature of $\sim$3000~K and a mass-loss rate of $\mdot = 5.50 \times 10^9$~g~s$^{-1}$, as shown in Fig.~\ref{fig:gj3090_comp} (bottom left).

At 200$\times$ solar metallicity, the peak temperature rises to $\sim$4000~K and the mass-loss rate increases to $\mdot = 6.89 \times 10^9$~g~s$^{-1}$, as shown in Figs.~\ref{fig:gj3090_tv} and~\ref{fig:gj3090_comp} (bottom right), again reflecting the same behavior as GJ~3470b, where \textcolor{black}{lower densities of OH$^+$ and H$_3$O$^+$ reduce the radiative cooling, which} offsets the increased mean molecular weight. This is reflected by the density profiles
(Fig.~\ref{fig:gj3090_tv}, right panel), which fall from the H/He-only case to a minimum at
1$\times$ solar before partially recovering at 200$\times$ solar, allowing the mass-loss rate
to rise between the two water models despite the higher mean molecular weight. The predicted \HeI\ transit depths produced by the 1$\times$ and 200$\times$ solar metallicity models convolved to the NIRISS/SOSS instrumental resolution are $\sim$0.05\%, or approximately 500~ppm, in good agreement with the JWST detection of $434 \pm 79$~ppm from \citet{ahrer_escaping_2025}. As for GJ~3470b (Sect.~\ref{sec:gj3470}), the near-identical predicted depth across both
metallicities reflects the vigorous, XUV-dominated escape
regime setting the signal rather than the metallicity itself.

\begin{figure*}[!htb]
    \centering
    \includegraphics[width=0.9\textwidth]{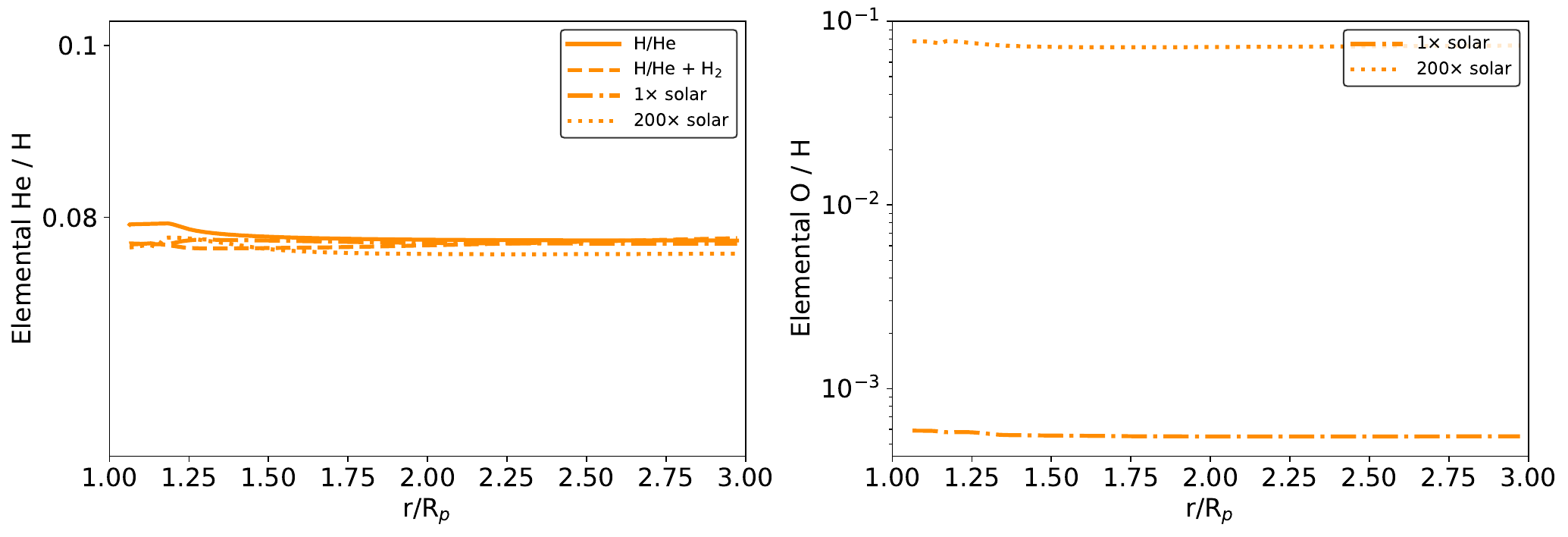}
    \caption{Elemental He/H (left) and O/H (right) ratios as a function of radius for GJ~3090b models. The crossover mass of $\sim$47~amu exceeds the atomic masses of both He and O, so both species are advected outward with the bulk flow, analogous to GJ~3470b (Fig.~\ref{fig:gj3470_diffusion}).}

    \label{fig:gj3090_diffusion}
\end{figure*}

As for GJ~3470b, the crossover mass in the 200$\times$ solar metallicity model is $\sim$47 amu (requiring only $1.71\times10^8$ g s$^{-1}$ to entrain He), and both He and O are dragged out with the bulk flow rather than diffusively settling, as shown in Fig.~\ref{fig:gj3090_diffusion}. He/H and O/H show only weak variation with altitude, reflecting the vigorous outflow that entrains both species.   \textcolor{black}{The elemental He/H ratio stays at its lower-boundary value of $\approx$0.08 (Fig.~\ref{fig:gj3090_diffusion}, left); the escaping gas therefore has the same He/H as the base of the thermosphere.}

\subsection{Energy balance} \label{sec:energy}
\begin{figure*}[!htb]
    \centering
    \includegraphics[width=\textwidth]{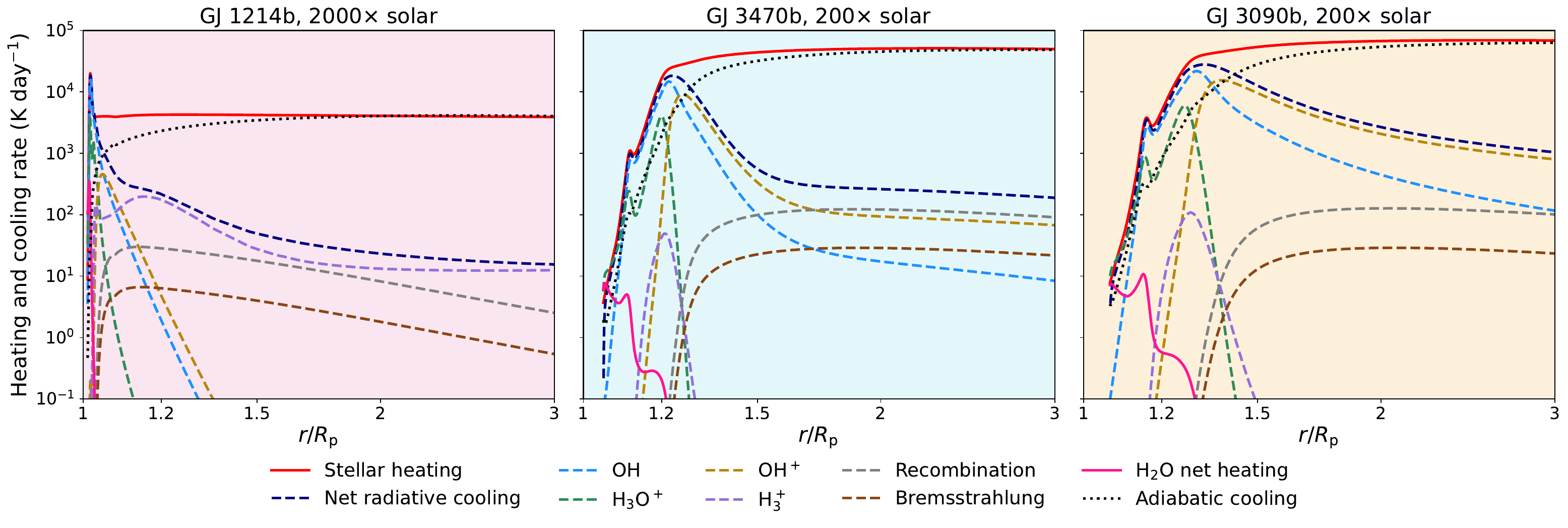}
    \caption{\textcolor{black}{Heating (solid lines) and cooling (dashed lines) rates per unit mass, in K~day$^{-1}$ (the volumetric rates divided by $\rho c_p$), as a function of radius} in Model~3 at the JWST-consistent metallicity for GJ~1214b (left), GJ~3470b (middle), and GJ~3090b (right). The H$_2$O infrared emission is balanced by the parameterized near-infrared heating near the lower boundary (Sect.~\ref{sec:h2ocooling}); the pink line shows the resulting net H$_2$O heating. The navy line shows the net radiative cooling, that is, the sum of the cooling terms minus the net H$_2$O heating, and the black dotted line shows the adiabatic cooling. H line cooling is below the range of the plot.}
    \label{fig:energy}
\end{figure*}

\textcolor{black}{Figure~\ref{fig:energy} shows the heating and cooling rates \textcolor{black}{per unit mass} of Model~3 at the JWST-consistent metallicity for the three planets. In all three, radiative cooling is concentrated at the base of the thermosphere, where it removes much of the absorbed stellar energy, and is dominated by OH and H$_3$O$^+$, with a smaller contribution from OH$^+$ at higher altitudes. \textcolor{black}{OH dominates the cooling at the base of the thermosphere in all three planets, while the difference between the 1$\times$ and 200$\times$ solar models of GJ~3470b and GJ~3090b comes mainly from OH$^+$ and H$_3$O$^+$, which radiate in the hotter gas above the base (Sect.~\ref{sec:gj3470_water}).} Integrated over the model domain, the net radiative cooling (the sum of the cooling terms minus the net H$_2$O heating) removes 67\% of the absorbed stellar power for GJ~1214b, compared with 36\% and 38\% for GJ~3470b and GJ~3090b. OH alone accounts for 57\%, 23\%, and 23\%, and H$_3$O$^+$ for 21\%, 11\%, and 10\%, respectively, while H$_3^+$, recombination, bremsstrahlung, and H line emission each contribute less than 1\%. The H$_2$O emission is nearly balanced by the near-infrared heating near the lower boundary, leaving a small net heating\textcolor{black}{, which is confined to the base of the thermosphere: above 1.2~$R_{\rm p}$ it is less than $\sim$10$^{-4}$ of the stellar heating in all three planets}. Above $\sim$1.3~$R_{\rm p}$ ($\sim$1.05~$R_{\rm p}$ for GJ~1214b), the radiative cooling falls well below the stellar heating, and the absorbed energy is instead removed by the adiabatic expansion of the outflow; less than 2\% of the absorbed stellar power is radiated above 1.5~$R_{\rm p}$. The larger fraction of the absorbed energy radiated by GJ~1214b, whose lower boundary is far more enriched in H$_2$O, contributes to its \textcolor{black}{reduced} outflow (Sect.~\ref{sec:dis}).}

\subsection{Chemical network analysis and reduced network}
\label{sec:reduced}
Our water and oxygen chemistry network includes 26 species and \textcolor{black}{149} reactions, but not all of these contribute meaningfully to the network's behavior. To provide guidance on the minimum
reaction set required to reproduce these models, we compute the column-integrated rate of each reaction in the water and oxygen
network (Sect.~\ref{sec:chem}; the H/He and H/He~+~H$_2$ reactions are not included
in this analysis, as their forms \textcolor{black}{were} fixed by \citealt{2022ApJ...929...52K} \textcolor{black}{and} \citealt{Taylor2025ApJ...989...68T}),
\begin{equation}
    \mathcal{I} = \int \, \Gamma \, dr \quad [\text{cm}^{-2}~\text{s}^{-1}],
\end{equation}
where $\Gamma$ is the volumetric rate (cm$^{-3}$~s$^{-1}$), integrated over the full radial
grid to rank reactions by how much they process overall rather than their local rate at a
single altitude. We apply this to the high-metallicity water chemistry run for each planet
(2000$\times$ solar metallicity for GJ~1214b, 200$\times$ solar metallicity for GJ~3470b and GJ~3090b).
The results reveal two distinct regimes: GJ~3470b and GJ~3090b require 9
and 11 reactions, respectively, to capture 90\% of the total
column-integrated throughput, while GJ~1214b requires $\sim$22 reactions to
reach the same coverage. The union of the highest-rate reactions
across all three planets yields a reduced network of 37 reactions (from a full active water/oxygen network of \textcolor{black}{149}) that reproduces the essential chemistry across all three planets; this reduced network, with
per-planet contribution fractions, is given in Table~\ref{tab:reduced_network}. \textcolor{black}{This reduced set captures $\geq$99\% of the net production and loss for GJ~3470b and GJ~3090b, and $\geq$95\% for GJ~1214b.}

\begin{table*}
\centering
\begin{threeparttable}
\caption{Reduced water and oxygen chemistry network.}
\label{tab:reduced_network}
\begin{tabular}{lcccc}
\hline\hline
Reaction & GJ~3470b (\%) & GJ~3090b (\%) & GJ~1214b (\%) & Involves H$_2$O or OH \\
\hline
O$^+$ + H $\rightarrow$ H$^+$ + O                                     & 39.3 & 35.7 &  1.3   \\
H$^+$ + O $\rightarrow$ O$^+$ + H                                     & 39.1 & 35.5 &  1.4 \\
H$_2$ + OH $\rightarrow$ H + H$_2$O                                   &  4.0 &  5.6 & 27.6 & \checkmark\\
H$_2$O + $h\nu$ $\rightarrow$ H + OH                                  &  1.6 &  2.6 & 16.4 & \checkmark\\
OH + O $\rightarrow$ H + O$_2$                                        &  1.1 &  1.6 &  6.4 & \checkmark\\
H$_2$ + O $\rightarrow$ H + OH                                        &  1.0 &  1.7 &  6.0 & \checkmark\\
H + O$_2$ $\rightarrow$ OH + O                                        &  0.8 &  1.1 &  4.1 & \checkmark\\
H$_3$O$^+$ + e$^-$ $\rightarrow$ 2H + OH                             &  1.2 &  1.5 &  3.5 & \checkmark\\
H$_2$O + $h\nu$ $\rightarrow$ 2H + O                                  &  0.1 &  0.3 &  3.3 & \checkmark\\
H$_2$O$^+$ + H$_2$ $\rightarrow$ H$_3$O$^+$ + H                     &  1.9 &  2.3 &  2.7 \\
H$_2$O$^+$ + H$_2$O $\rightarrow$ H$_3$O$^+$ + OH                   &  0.2 &  0.2 &  2.5 & \checkmark\\
H$^+$ + H$_2$O $\rightarrow$ H$_2$O$^+$ + H                         &  0.5 &  0.6 &  1.8 & \checkmark\\
H + $h\nu$ $\rightarrow$ H$^+$ + e$^-$                               &  1.2 &  1.6 &  1.7 \\
H + OH $\rightarrow$ H$_2$ + O                                        &  0.4 &  0.8 &  1.5 & \checkmark\\
He + $h\nu$ $\rightarrow$ He$^+$ + e$^-$                             &  0.4 &  0.5 &  1.5 \\
H$_3$O$^+$ + e$^-$ $\rightarrow$ H + H$_2$O                         &  0.5 &  0.6 &  1.5 & \checkmark\\
H$_2$O + $h\nu$ $\rightarrow$ H$_2$ + O                             &  0.1 &  0.2 &  1.4 & \checkmark\\
H$_2$O + $h\nu$ $\rightarrow$ H$_2$O$^+$ + e$^-$                    &  0.6 &  0.8 &  1.3 & \checkmark\\
OH$^+$ + H$_2$ $\rightarrow$ H$_2$O$^+$ + H                         &  0.9 &  1.1 &  1.2 \\
H + H $\rightarrow$ H$_2$                                        &  1.2 &  0.7 &  0.0 \\
H$_2$O + $h\nu$ $\rightarrow$ OH$^+$ + H + e$^-$                    &  0.5 &  0.6 &  1.1 & \checkmark\\
H + H$_2$O $\rightarrow$ H$_2$ + OH                                  &  0.1 &  0.1 &  1.0 & \checkmark\\
H$_2$ + $h\nu$ $\rightarrow$ H$_2^+$ + e$^-$                        &  0.0 &  0.1 &  0.9 \\
H$_3$O$^+$ + e$^-$ $\rightarrow$ H$_2$ + OH                         &  0.3 &  0.4 &  0.8 & \checkmark\\
H$_2$O + $h\nu$ $\rightarrow$ H$^+$ + OH + e$^-$                    &  0.4 &  0.5 &  0.8 & \checkmark\\
O$^+$ + H$_2$ $\rightarrow$ OH$^+$ + H                               &  0.5 &  0.7 &  0.8 \\
H$_2$O + $h\nu$ $\rightarrow$ O$^+$ + H$_2$ + e$^-$                 &  0.4 &  0.5 &  0.8 & \checkmark\\
OH$^+$ + H$_2$O $\rightarrow$ H$_2$O$^+$ + OH                       &  0.0 &  0.1 &  0.5 & \checkmark\\
H$^+$ + e$^-$ $\rightarrow$ H                                         &  0.1 &  0.1 &  0.5 \\
O$^+$ + H$_2$O $\rightarrow$ H$_2$O$^+$ + O                         &  0.0 &  0.0 &  0.5 & \checkmark\\
H + H$_2^+$ $\rightarrow$ H$^+$ + H$_2$                             &  0.0 &  0.1 &  0.5 \\
O$_2^+$ + e$^-$ $\rightarrow$ 2O                                     &  0.3 &  0.4 &  0.2 \\
O + $h\nu$ $\rightarrow$ O$^+$ + e$^-$                               &  0.3 &  0.3 &  0.0 \\
He$^+$ + O$_2$ $\rightarrow$ He + O$^+$ + O                          &  0.1 &  0.2 &  0.3 \\
H$^+$ + O$_2$ $\rightarrow$ O$_2^+$ + H                             &  0.2 &  0.3 &  0.1 \\
H$_2$ + $h\nu$ $\rightarrow$ 2H                                       &  0.2 &  0.2 &  0.3 \\
OH$^+$ + e$^-$ $\rightarrow$ H + O                                   &  0.1 &  0.2 &  0.1 \\
\hline
\end{tabular}

\end{threeparttable}
\end{table*}

\section{Discussion} \label{sec:dis}
\noindent
Our models reveal a consistent picture across three M dwarf sub-Neptunes: H/He-only escape models fail to reproduce escaping helium observations for all three planets, and the inclusion of realistic molecular chemistry with JWST-constrained lower boundary conditions brings predictions closer to agreement with observations in each case. Here we discuss the physical mechanisms driving the results, the implications for interpreting \HeI\ observations, as well as the limitations of our current results.

The three planets in our sample respond differently to higher metallicity, revealing a transition in how atmospheric composition controls the escape rate. For GJ~1214b, moving from the H/He-only baseline to the metallicity-consistent (2000$\times$ solar) water model \textcolor{black}{reduces} the mass-loss rate by more than a factor of five, from $1.30 \times 10^9$ to $2.44 \times 10^8$~g~s$^{-1}$, reflecting the combined effect of the added molecular chemistry and the high metallicity. \textcolor{black}{Including the water species in both cases}, increasing metallicity from 1$\times$ to 2000$\times$ solar \textcolor{black}{reduces} the mass-loss rate by roughly a factor of two, from $5.06 \times 10^8$ to $2.44 \times 10^8$~g~s$^{-1}$. \textcolor{black}{Two effects contribute. The large H$_2$O, CO$_2$, and CO abundances at the lower boundary raise the mean molecular weight at the base of the thermosphere, and the products of H$_2$O, mainly OH and H$_3$O$^+$, radiate efficiently and lower the temperature there. Both effects compress the atmosphere and reduce the density where the outflow is launched, which \textcolor{black}{weakens} escape. Radiative cooling removes about two thirds of the absorbed stellar power in GJ~1214b, compared with about one third in GJ~3470b and GJ~3090b (Sect.~\ref{sec:energy}).} For GJ~3470b and GJ~3090b, increasing metallicity produces the opposite result: the mass-loss rate increases with metallicity, reaching $1.67 \times 10^{10}$ and $6.89 \times 10^9$~g~s$^{-1}$ respectively at 200$\times$ solar metallicity. \textcolor{black}{For these planets, the densities of the main coolants above the base of the thermosphere, OH$^+$ and H$_3$O$^+$, are lower at high metallicity, and the hotter, more extended atmosphere absorbs more stellar energy per unit mass at high altitudes. Both effects raise the net heating and the temperature, which offsets the reduction in escape induced by the higher mean molecular weight, so the escape rate increases.} \textcolor{black}{Two differences between the planets explain the opposite behaviors. First, GJ~1214b receives about seven times less XUV flux than the other two planets (Table~\ref{tab:params}), while its gravitational potential is similar to that of GJ~3470b, so its outflow is weaker to begin with. Second, its lower boundary is far more water-rich: at 2000$\times$ solar, H$_2$O is about as abundant as H$_2$, whereas at 200$\times$ solar H$_2$ dominates (Table~\ref{tab:vmr}). \textcolor{black}{In GJ~1214b, the main coolant, OH, forms directly by photodissociation of the abundant H$_2$O, and H$_3$O$^+$ forms from H$_2$O$^+$ through reactions with both H$_2$ and H$_2$O (Table~\ref{tab:reduced_network}), so adding metals increases the cooling rate. In GJ~3470b and GJ~3090b, OH$^+$ and H$_3$O$^+$ above the base of the thermosphere also derive their oxygen from H$_2$O, but they form mainly through O$^+$ + H$_2$ $\rightarrow$ OH$^+$ + H and H$_2$O$^+$ + H$_2$ $\rightarrow$ H$_3$O$^+$ + H. These reactions require H$_2$, which the additional oxygen removes, mainly through H$_2$ + OH $\rightarrow$ H + H$_2$O followed by photodissociation of H$_2$O. With less H$_2$, fewer OH$^+$ and H$_3$O$^+$ ions form, and because the cooling rate of each species is proportional to its number density, adding metals reduces the cooling rate.} The same two factors explain why helium separates diffusively only on GJ~1214b. At 1$\times$ solar, its outflow still entrains helium, and only the combination of a low XUV flux with the stronger cooling and higher mean molecular weight at 2000$\times$ solar lowers the hydrogen escape flux below the value needed to drag helium with the flow.}

A striking result of our models is the difference in diffusive separation in the atmospheres of the three planets. For GJ~1214b at 2000$\times$ solar metallicity, the \textcolor{black}{reduced} outflow places the crossover mass \citep{HUNTEN1987532} well below 16 amu ($m_c \approx 2.6$~amu, requiring a hydrogen mass flux of at least $3.28\times10^8$ g s$^{-1}$ to drag He out with the bulk flow) meaning that both He (4~amu) and O (16~amu) undergo diffusive separation, \textcolor{black}{leading to significant depletion of He and heavy species in the escaping gas.} The depleted He abundance at line-forming altitudes directly explains the near-zero \HeI\ transit depth: the He$^+$ reservoir needed to populate the He(2$^3$S) state via recombination is removed by diffusive separation. \textcolor{black}{For GJ~1214b, the strongly depleted He/H in the escaping gas is consistent with the sub-solar He/H adopted in Parker wind studies; here it arises self-consistently from diffusive separation, because the mass-loss rate is low, partly as a result of the coupling to the lower and middle atmosphere.} For GJ~3470b and GJ~3090b, the crossover mass in the metallicity-consistent water models is $\sim$47~amu, well above the masses of both He and O. Both species are therefore dragged outward with the bulk hydrogen flow, and their elemental ratios show only weak variation with altitude. This explains why the \HeI\ signal is maintained at $\sim$2.6\% for GJ~3470b across both metallicities, and why the GJ~3090b signal remains detectable: the vigorous outflow carries He to line-forming altitudes as part of the bulk escape flux.

The diffusive separation pattern is therefore a direct fingerprint of the escape rate: a vigorous outflow entrains all species and maintains the \HeI\ signal, while a \textcolor{black}{reduced} outflow leads to diffusive separation of both He and O, depleting the line-forming column and driving the \HeI\ depth toward zero. \textcolor{black}{The He/H ratio in the escaping upper atmosphere is therefore an output of the model: $\sim$0.018 for GJ~1214b, where it is strongly depleted relative to the lower boundary, and close to the lower-boundary value for GJ~3470b ($\approx$0.08) and GJ~3090b ($\approx$0.08), where helium is entrained in the outflow.} This physical connection between mass-loss rate, diffusive separation, and \HeI\ transit depth provides a framework for interpreting population-level trends in \HeI\ observations of sub-Neptunes. \textcolor{black}{For use in simpler models, our results suggest that the He/H ratio of the escaping gas is close to its lower-atmosphere value when the hydrogen escape flux is large enough to drag helium with the flow (a crossover mass above the He mass), as for GJ~3470b and GJ~3090b, and strongly depleted when it is not, as for GJ~1214b at high metallicity. In the latter case, the degree of depletion depends on $K_{zz}$ and the details of the energy and momentum balance that determine the temperature and velocity profiles \citep{Taylor2025ApJ...989...68T}.}

\textcolor{black}{The eddy diffusion coefficient $K_{zz}$ is an uncertain input of our models that controls how far mixing keeps helium and the other species together before molecular diffusion takes over. We tested the sensitivity of the predicted \HeI\ signal to $K_{zz}$ for each planet. For GJ~3470b and GJ~3090b the transit depth is essentially insensitive to $K_{zz}$, including in the high-metallicity models, because the outflow is vigorous enough to entrain helium regardless of the mixing, so no diffusive separation takes place. For GJ~1214b at 2000$\times$ solar metallicity the predicted depth does depend noticeably on $K_{zz}$, because the weaker outflow places the model in the regime where helium separates diffusively, and $K_{zz}$ then controls where this separation sets in. The sensitivity to $K_{zz}$ is therefore not a general property of our models: it appears only when the outflow is too weak to fully entrain helium, which in our sample is the case for GJ~1214b at 2000$\times$ solar metallicity. In that regime, the uncertainty in $K_{zz}$ adds to the uncertainty in the predicted depth and should be considered together with metallicity when interpreting observations. However, $K_{zz}$ does not substitute for the metallicity: changing it cannot restore the \HeI\ depth to an extent comparable to that of the H/He models.}

\textcolor{black}{Our results demonstrate that the \HeI\ transit depth is degenerate with atmospheric composition, XUV flux, and diffusive separation, in ways that only models coupling escape to the lower atmosphere, with the temperature, composition, and mass-loss rate computed self-consistently, can capture.} \textcolor{black}{As a consequence, the \HeI\ transit depth cannot by itself constrain the metallicity of the lower atmosphere. For GJ~3470b and GJ~3090b, the predicted depths at 1$\times$ and 200$\times$ solar metallicity are nearly identical, because the vigorous outflow entrains helium in both cases. For GJ~1214b, the depth does depend on metallicity, but beyond that, \textcolor{black}{reduction} can also be produced by a lower XUV flux, a lower heating efficiency, or a different $K_{zz}$, all of which change the escape rate or the diffusive separation of helium. A weak \HeI\ signal is therefore not, on its own, evidence for a metal-rich atmosphere. In this work, the metallicity is taken from the JWST observations and the lower/middle atmosphere models (Sect.~\ref{sec:lowmid}), and the \HeI\ line tests the escape model for that composition rather than constraining the composition itself.} 

For GJ~1214b, the same XUV flux that produces a $\sim$12\% signal in the H/He model produces essentially zero signal in the metallicity-consistent water model, a factor of more than twenty suppression arising entirely from molecular chemistry and diffusive separation, not from a change in the assumed irradiation. However, an epoch of enhanced stellar XUV
activity, which is common among active M dwarfs, could transiently boost
photoionization and the metastable He population above the near-zero
baseline predicted here, offering a plausible window during which the
signal could become marginally detectable, which is a possible route to reconciling the tentative detection reported by \citet{Orell_2022} with our models. 

We note that the degeneracy between metallicity and XUV irradiation means that \HeI\ observations alone cannot constrain the escape rate without additional information about atmospheric composition. Coordinated campaigns pairing \HeI\ transits with JWST transmission spectroscopy, which constrain the lower atmosphere metallicity, and excited hydrogen observations like Ly$\alpha$ and the Balmer lines, which constrain the hydrogen escape rate directly, would provide the multi-diagnostic leverage needed to break these degeneracies and fully characterize escape from metal-enriched sub-Neptunes. Population-level scaling relations between \HeI\ depth and XUV flux \citep{Sanz-Forcada2025A&A...693A.285S, Ballabio2025MNRAS.537.1305B} will inevitably show large scatter for M dwarf sub-Neptunes precisely because of the composition-dependent physics demonstrated here. GJ 3470b's escaping hydrogen exosphere has also been detected in Lyman-alpha
\citep{bourrier_hubble_2018}. A self-consistent treatment of the Lyman-alpha transit
would require modeling the reconstructed stellar line profile, interstellar
medium absorption along the line of sight, and the detailed velocity
structure of the escaping exosphere at the several hundred
$\mathrm{km\,s^{-1}}$ velocities relevant to Lyman-alpha, and is beyond the
scope of the present work.

\textcolor{black}{Our treatment of molecular cooling assumes LTE and optically thin emission (Sect.~\ref{sec:h2ocooling}). LTE can overestimate vibrational emission by large factors at low densities \citep{LopezPuertas2001}, but in our models this has little effect. The radiative cooling is provided mainly by OH and H$_3$O$^+$ (Sect.~\ref{sec:energy}), which emit at the base of the thermosphere, where the temperature is mostly below 1000--1500~K. In this range, the LTE emission of OH is dominated by purely rotational transitions: vibrational transitions carry only 4--12\% of the OH emission in our models, or less than 3\% of the absorbed stellar power, so even their complete suppression would barely change the energy balance. Rotational levels of molecules with large dipole moments, such as OH and H$_2$O, are thermalized at densities far below those in this region \citep{garcia_munoz_nlte_2024}. Less than 2\% of the absorbed stellar power is radiated above 1.5~$R_{\rm p}$, where the gas is hotter and vibrational bands dominate. H$_3^+$ contributes less than 1\% of the cooling in all three models, and its cooling includes departures from LTE \citep{2022ApJ...929...52K}. \textcolor{black}{H$_3$O$^+$, the second most important coolant after OH (Sect.~\ref{sec:energy}), emits mainly in rovibrational bands, and the rate coefficients for its vibrational quenching by H$_2$ and H have not been measured, so we cannot determine whether it is in LTE where it radiates. Its cooling is therefore an upper limit. A lower H$_3$O$^+$ cooling would slightly increase the net heating near the base of the thermosphere and the mass-loss rates, while OH would remain the main coolant.} LTE therefore remains an upper limit on the molecular cooling, but not one that changes our conclusions.}

\citet{kubyshkina_escape_2026} recently modeled
water- and metal-enriched escape from two K-dwarf sub-Neptunes using the
\textcolor{black}{\texttt{CHAIN}} model, which couples a hydrodynamic escape code to the NLTE
photochemical solver Cloudy. Their key result, that mass-loss rates are
\textcolor{black}{reduced} at high water or metal enrichment and mildly enhanced at low
enrichment relative to H/He baselines, is qualitatively consistent with
the metallicity-dependent behavior we find. However, \citet{kubyshkina_escape_2026} do not report predicted He~\textsc{i}~
transit depths or track the metastable He($2\,^3S$) population central to
this diagnostic; their focus is on the bulk thermal structure and mass-loss
rate rather than the ionization balance at line-forming altitudes that
determines the He~\textsc{i} signal. \citet{munoz_vibrationally_2025} propose that vibrationally excited H$_2$ depletes the He$^+$ precursor of the
metastable He($2\,^3S$) state and describe this process as severely muting the predicted
He~\textsc{i}~ signal on GJ 3470b. We note, however, that \textcolor{black}{their own synthetic spectra (their Fig.~B.4)} show predicted depths that vary only slightly across the full range of rate coefficients they consider, \textcolor{black}{which spans} roughly two orders of magnitude; given the scatter in current observations, we do not consider this difference significant at present data quality. We do not include vibrationally-resolved H$_2$ chemistry in our model, and given the above, we do not expect this omission to affect our conclusions at the precision current observations allow. Furthermore, a full treatment of the NLTE H$_2$ vibrational levels would be difficult given the current amount of data on the relevant reaction rates.

\section{Conclusions} \label{sec:conclusions}
\noindent
We \textcolor{black}{presented} self-consistent hydrodynamic escape models for three M dwarf
sub-Neptunes, GJ~1214b, GJ~3470b, and GJ~3090b, using a three-model hierarchy
of increasing chemical complexity, H/He-only, H/He + H$_2$, and a new
H/He + H$_2$ + H$_2$O model including a full ion-molecule water and oxygen
chemistry network coupled to LTE infrared radiative cooling from H$_2$O, OH,
OH$^+$, and H$_3$O$^+$, with lower boundary conditions set directly from
self-consistent photochemical models constrained by JWST at 2000$\times$ solar
for GJ~1214b \citep{Lavvas_Paraskevaidou_Arfaux_2024} and 200$\times$ solar
for GJ~3470b and GJ~3090b. H/He-only models dramatically overpredict the
\HeI\ signal for all three planets, with line-core absorptions of
$\sim$12\%, $\sim$26\%, and $\sim$13\% respectively, confirming that H/He-only
frameworks are insufficient for sub-Neptunes with metal-enriched atmospheres.
The three planets respond differently to increasing metallicity: for GJ~3470b
and GJ~3090b, \textcolor{black}{the high-metallicity models contain less of the molecular coolants OH$^+$ and H$_3$O$^+$ at high altitudes, which} \textcolor{black}{increases the net radiative heating and slightly raises} the mass-loss rate and the \HeI\ signal, while for GJ~1214b the opposite is true,
molecular cooling and increased mean molecular weight dominate, \textcolor{black}{reducing} escape and driving the He~I depth to near zero, a contrast that cannot be
captured by simple scaling relations that do not account for the thermospheric
energy balance. \textcolor{black}{The difference arises from the lower XUV flux of GJ~1214b and its much more water-rich lower boundary, in which the main coolant, OH, forms directly from H$_2$O, whereas OH$^+$ and H$_3$O$^+$ in the other two planets form mainly through reactions with H$_2$.}  The water chemistry models bring predicted \HeI\ depths into
agreement with observations for all three planets: GJ~1214b is consistent with
the majority of non-detections \citep{Kasper_2022, Allart_2023,
masson2024probing}, GJ~3090b predicts $\sim$500~ppm convolved to the
NIRISS/SOSS resolution in good agreement with the JWST detection of $434 \pm
79$~ppm \citep{ahrer_escaping_2025}, and GJ~3470b predicts $\sim$2.6\%
consistent with ground-based detections \citep{palle_he_2020,
guilluy_gaps_2024} without \textcolor{black}{imposing} a sub-solar He/H ratio on the escaping gas. Coupling escape
models to lower atmosphere photochemical models drives factors of $\sim$5
differences in mass-loss rates relative to \textcolor{black}{escape models that include only H and He}, and the
diffusive separation behavior, with GJ~1214b's \textcolor{black}{reduced} outflow placing
the crossover mass \citep{HUNTEN1987532} below 16~amu so that both He and O
gravitationally settle, while GJ~3470b and GJ~3090b maintain a crossover mass
of $\sim$47~amu keeping both species entrained in the bulk flow, provides a
direct physical fingerprint of the escape rate \textcolor{black}{and shows that the He/H ratio of the escaping gas of GJ~3470b is close to its lower-atmosphere value, in contrast to the strongly sub-solar ratio inferred from Parker wind fits, which correspondingly require a mass-loss rate about an order of magnitude higher than ours \citep{Lampon2021}}. These results demonstrate that the \HeI\ transit depth is
degenerate with atmospheric composition, XUV flux, and diffusive separation in
ways that only models coupling escape to the lower atmosphere with realistic
molecular chemistry can capture. \textcolor{black}{Because the \HeI\ depth is insensitive to metallicity when helium is entrained in the outflow, the \HeI\ line alone cannot constrain the metallicity of sub-Neptune atmospheres. The composition must be constrained independently, and} coordinated campaigns combining
\HeI\ observations with JWST transmission spectroscopy and Ly$\alpha$
measurements are needed to fully characterize atmospheric escape from
metal-enriched M dwarf sub-Neptunes.

\begin{acknowledgements}
A.R.T. and T.T.K. acknowledge support by NASA/XRP 80NSSC23K0260. C.H. is sponsored by Shanghai Pujiang Program (grant NO. 23PJ1414900). P.L. acknowledges support from the Programme National de Plan\'etologie of CNRS/INSU under the project ``Temperate Exoplanets''.  This work made use of Astropy \citep{2018AJ....156..123A, 2022ApJ...935..167A}, Matplotlib \citep{Hunter2007}, NumPy and SciPy \citep{2020NatMe..17..261V}, and Pandas \citep{mckinney-proc-scipy-2010}. \textcolor{black}{We thank Prof. Manuel L\'opez-Puertas for the expert report and constructive comments that greatly improved this manuscript.}
\end{acknowledgements}

\bibliographystyle{aa}
\bibliography{refs_clean}

\clearpage

\begin{appendix}
\section{Water chemistry reaction rate coefficients} \label{app:waterchem}
\nolinenumbers
\noindent
Table~\ref{table:waterchem} lists all reactions comprising the water and oxygen chemistry network described in Sect.~\ref{sec:uppermodel}, along with their rate coefficients and references. Rates of the form $A(T/300)^\alpha \exp(\gamma/T)$ are written explicitly; ``SC'' denotes rates calculated self-consistently from the model's ionization cross-sections, stellar flux, and density profiles. \textcolor{black}{Rate coefficients are in cm$^3$~s$^{-1}$ for two-body reactions, cm$^6$~s$^{-1}$ for termolecular (three-body) reactions, and s$^{-1}$ for photolysis. Termolecular reactions are evaluated in the low-pressure limit, $k = k_0[\mathrm{M}]$, where $[\mathrm{M}]$ is the total number density, with all colliders assigned unit efficiency. At the densities of the escape model, $k_0[\mathrm{M}]$ is smaller than the high-pressure limit $k_\infty$ by at least six orders of magnitude, so fall-off corrections of the Lindemann--Hinshelwood \citep{Lindemann1922, Hinshelwood1926} or Troe \citep{Troe1983, Gilbert1983} form are negligible. The radiative association reactions are two-body processes and are listed separately from the termolecular reactions.}

\onecolumn
\begin{longtable}{l c l}
\caption{Chemical reaction network of the escape model.} \label{table:waterchem} \\
\hline\hline
Reaction & Rate  & Reference \\\hline
\endfirsthead
\multicolumn{3}{c}{Table~\ref{table:waterchem} -- continued} \\
\hline\hline
Reaction & Rate  & Reference \\\hline
\endhead
\hline
\endfoot
\endlastfoot
\multicolumn{3}{l}{\textit{Photoionization and photodissociation} (s$^{-1}$)} \\
\hline
O + $h\nu$ $\rightarrow$ O$^+$ + e$^-$                                     & SC & \citet{1996ApJS..103..467V} \\
H$_2$O + $h\nu$ $\rightarrow$ OH + H                                        & SC & \citet{An2021} \\
H$_2$O + $h\nu$ $\rightarrow$ O + H$_2$                                     & SC & \citet{An2021} \\
H$_2$O + $h\nu$ $\rightarrow$ O + H + H                                     & SC & \citet{An2021} \\
H$_2$O + $h\nu$ $\rightarrow$ H$_2$O$^+$ + e$^-$                           & SC & \citet{Ranjan2020} \\
H$_2$O + $h\nu$ $\rightarrow$ OH$^+$ + H + e$^-$                           & SC & \citet{Ranjan2020} \\
H$_2$O + $h\nu$ $\rightarrow$ O$^+$ + H$_2$ + e$^-$                        & SC & \citet{Ranjan2020} \\
H$_2$O + $h\nu$ $\rightarrow$ H$^+$ + OH + e$^-$                           & SC & \citet{Ranjan2020} \\
OH + $h\nu$ $\rightarrow$ OH$^+$ + e$^-$                                    & SC & \citet{huebner_photoionization_2015, Heays2017} \\
OH + $h\nu$ $\rightarrow$ O + H                                              & SC & \citet{huebner_photoionization_2015, Heays2017} \\
\hline
\multicolumn{3}{l}{\textit{Recombination and charge exchange} (cm$^3$~s$^{-1}$)} \\
\hline
O$^+$ + e$^-$ $\rightarrow$ O                                               & $3.25 \times 10^{-12}(T/300)^{-0.66}$ & \citet{Millar_2024} \\
O + H$^+$ $\rightarrow$ O$^+$ + H                                           & $6.86 \times 10^{-10}(T/300)^{0.26}\exp(-224.3/T)$ & \citet{Stancil1998ApJ...509....1S} \\
H + O$^+$ $\rightarrow$ O + H$^+$                                           & $5.66 \times 10^{-10}(T/300)^{0.36}\exp(8.60/T)$ & \citet{Stancil1998ApJ...509....1S} \\
\hline
\multicolumn{3}{l}{\textit{Ion-molecule reactions} (cm$^3$~s$^{-1}$)} \\
\hline
H$_2$O$^+$ + H$_2$ $\rightarrow$ H$_3$O$^+$ + H                            & $9.70 \times 10^{-10}$ & \citet{Tran2018} \\
H$_2$O + H$_2^+$ $\rightarrow$ H$_3$O$^+$ + H                              & $3.40 \times 10^{-9}(T/300)^{-0.50}$ & \citet{kim_ion_1975} \\
H$_2$O + H$_2^+$ $\rightarrow$ H$_2$O$^+$ + H$_2$                          & $3.90 \times 10^{-9}(T/300)^{-0.50}$ & \citet{kim_ion_1975} \\
H$^+$ + H$_2$O $\rightarrow$ H + H$_2$O$^+$                                & $6.90 \times 10^{-9}(T/300)^{-0.50}$ & \citet{woon_quantum_2009} \\
H$_2$O$^+$ + H$_2$O $\rightarrow$ H$_3$O$^+$ + OH                          & $2.10 \times 10^{-9}(T/300)^{-0.50}$ & \citet{HuntressPinizzotto1973} \\
OH$^+$ + H$_2$O $\rightarrow$ H$_2$O$^+$ + OH                              & $1.59 \times 10^{-9}(T/300)^{-0.50}$ & \citet{HuntressPinizzotto1973} \\
OH$^+$ + H$_2$O $\rightarrow$ H$_3$O$^+$ + O                               & $1.30 \times 10^{-9}(T/300)^{-0.50}$ & \citet{HuntressPinizzotto1973} \\
He$^+$ + H$_2$O $\rightarrow$ H$_2$O$^+$ + He                              & $6.05 \times 10^{-11}(T/300)^{-0.50}$ & \citet{Mauclaire_1978} \\
He$^+$ + H$_2$O $\rightarrow$ OH$^+$ + He + H                              & $2.86 \times 10^{-10}(T/300)^{-0.50}$ & \citet{Mauclaire_1978} \\
He$^+$ + H$_2$O $\rightarrow$ OH + He + H$^+$                              & $2.04 \times 10^{-10}(T/300)^{-0.50}$ & \citet{Mauclaire_1978} \\
O$^+$ + H$_2$O $\rightarrow$ H$_2$O$^+$ + O                                & $3.20 \times 10^{-9}(T/300)^{-0.50}$ & \citet{Millar_2024} \\
H$_3^+$ + H$_2$O $\rightarrow$ H$_3$O$^+$ + H$_2$                          & $5.90 \times 10^{-9}(T/300)^{-0.50}$ & \citet{kim_ion_1975} \\
OH + H$_2$O$^+$ $\rightarrow$ H$_3$O$^+$ + O                               & $6.90 \times 10^{-10}(T/300)^{-0.50}$ & \citet{PrasadHuntress1980} \\
OH$^+$ + OH $\rightarrow$ H$_2$O$^+$ + O                                   & $7.00 \times 10^{-10}(T/300)^{-0.50}$ & \citet{PrasadHuntress1980} \\
H$^+$ + OH $\rightarrow$ OH$^+$ + H                                         & $2.10 \times 10^{-9}(T/300)^{-0.50}$ & \citet{PrasadHuntress1980} \\
O$^+$ + OH $\rightarrow$ OH$^+$ + O                                         & $3.60 \times 10^{-10}(T/300)^{-0.50}$ & \citet{PrasadHuntress1980} \\
H$_3^+$ + OH $\rightarrow$ H$_2$O$^+$ + H$_2$                              & $1.30 \times 10^{-9}(T/300)^{-0.50}$ & \citet{PrasadHuntress1980} \\
He$^+$ + OH $\rightarrow$ O$^+$ + He + H                                    & $1.10 \times 10^{-9}(T/300)^{-0.50}$ & \citet{PrasadHuntress1980} \\
H$_2$ + OH$^+$ $\rightarrow$ H$_2$O$^+$ + H                                & $1.27 \times 10^{-9}(T/300)^{-0.18}$ & \citet{Tran2018} \\
H$_2$ + O$^+$ $\rightarrow$ OH$^+$ + H                                      & $1.35 \times 10^{-9}$ & \citet{kovalenko_oh_2018} \\
H$_3^+$ + O $\rightarrow$ H$_2$O$^+$ + H                                    & $2.08 \times 10^{-10}(T/300)^{-0.40}\exp(-4.86/T)$ & \citet{hillenbrand_branching_2022} \\
H$_3^+$ + O $\rightarrow$ OH$^+$ + H$_2$                                    & $4.65 \times 10^{-10}(T/300)^{-0.14}\exp(-0.67/T)$ & \citet{hillenbrand_branching_2022} \\
H$_2^+$ + OH $\rightarrow$ OH$^+$ + H$_2$                                   & $7.60 \times 10^{-10}(T/300)^{-0.50}$ & \citet{PrasadHuntress1980} \\
H$_2^+$ + OH $\rightarrow$ H$_2$O$^+$ + H                                   & $7.60 \times 10^{-10}(T/300)^{-0.50}$ & \citet{PrasadHuntress1980} \\
H$_2^+$ + O $\rightarrow$ OH$^+$ + H                                         & $1.50 \times 10^{-9}$ & \citet{PrasadHuntress1980} \\
H$_2^+$ + He $\rightarrow$ HeH$^+$ + H                                       & $1.30 \times 10^{-10}$ & \citet{theard_ionmolecule_1974} \\
H$_2^+$ + O$_2$ $\rightarrow$ O$_2^+$ + H$_2$                               & $8.00 \times 10^{-10}$ & \citet{kim_ion_1975} \\
H$_2^+$ + O$_2$ $\rightarrow$ HO$_2^+$ + H                                  & $1.90 \times 10^{-9}$ & \citet{kim_ion_1975} \\
OH$^+$ + O$_2$ $\rightarrow$ O$_2^+$ + OH                                   & $5.90 \times 10^{-10}$ & \citet{jones_rate_1981} \\
H$_2$O$^+$ + O$_2$ $\rightarrow$ O$_2^+$ + H$_2$O                           & $4.60 \times 10^{-10}$ & \citet{rakshit_reactions_1980} \\
O + H$_2$O$^+$ $\rightarrow$ O$_2^+$ + H$_2$                                & $4.00 \times 10^{-11}$ & \citet{viggiano_laboratory_1980} \\
H$^+$ + O$_2$ $\rightarrow$ O$_2^+$ + H                                     & $2.00 \times 10^{-9}$ & \citet{smith_selected_1992} \\
He$^+$ + O$_2$ $\rightarrow$ He + O + O$^+$                                  & $1.10 \times 10^{-9}$ & \citet{adams_selected_1976} \\
He$^+$ + O$_2$ $\rightarrow$ He + O$_2^+$                                   & $3.30 \times 10^{-11}$ & \citet{adams_selected_1976} \\
O$^+$ + O$_2$ $\rightarrow$ O + O$_2^+$                                     & $1.90 \times 10^{-11}$ & \citet{adams_selected_1976} \\
H$_2$ + O$_2^+$ $\rightarrow$ H + H + O$_2^+$                               & $3.00 \times 10^{-11}(T/300)^{-0.50}\exp(-52000/T)$ & \citet{Harada2010} \\
O$^+$ + OH $\rightarrow$ O$_2^+$ + H                                         & $3.60 \times 10^{-10}(T/300)^{-0.50}$ & \citet{PrasadHuntress1980} \\
O + OH$^+$ $\rightarrow$ O$_2^+$ + H                                         & $7.00 \times 10^{-10}$ & \citet{PrasadHuntress1980} \\
H$_2$O + HO$_2^+$ $\rightarrow$ O$_2$ + H$_3$O$^+$                         & $8.20 \times 10^{-10}(T/300)^{-0.50}$ & \citet{PrasadHuntress1980} \\
H$_2$ + HO$_2^+$ $\rightarrow$ O$_2$ + H$_3^+$                             & $6.40 \times 10^{-10}$ & \citet{adams_further_1984} \\
OH + HO$_2^+$ $\rightarrow$ O$_2$ + H$_2$O$^+$                             & $6.10 \times 10^{-10}(T/300)^{-0.50}$ & \citet{PrasadHuntress1980} \\
O + HO$_2^+$ $\rightarrow$ O$_2$ + OH$^+$                                   & $6.20 \times 10^{-10}$ & \citet{PrasadHuntress1980} \\
H$^+$ + H$_2$ $\rightarrow$ H + H + H$^+$                                   & $3.00 \times 10^{-11}(T/300)^{-0.50}\exp(-52000/T)$ & \citet{Harada2010} \\
H$_2$ + He$^+$ $\rightarrow$ H + H + He$^+$                                 & $3.00 \times 10^{-11}(T/300)^{-0.50}\exp(-52000/T)$ & \citet{Harada2010} \\
H$_2$ + H$_3^+$ $\rightarrow$ H + H + H$_3^+$                               & $3.00 \times 10^{-11}(T/300)^{-0.50}\exp(-52000/T)$ & \citet{Harada2010} \\
H$_2$ + H$_3$O$^+$ $\rightarrow$ H + H + H$_3$O$^+$                         & $3.00 \times 10^{-11} (T/300)^{-0.50}\exp(-52000/T)$ & \citet{Harada2010} \\
\hline
\multicolumn{3}{l}{\textit{Dissociative recombination} (cm$^3$~s$^{-1}$)} \\
\hline
H$_3$O$^+$ + e$^-$ $\rightarrow$ H$_2$ + OH                                & $7.90 \times 10^{-8}(T/300)^{-0.74}$ & \citet{Hollenbach2012} \\
H$_3$O$^+$ + e$^-$ $\rightarrow$ H + H + OH                                & $3.40 \times 10^{-7}(T/300)^{-0.74}$ & \citet{Hollenbach2012} \\
H$_3$O$^+$ + e$^-$ $\rightarrow$ H$_2$O + H                                & $1.40 \times 10^{-7}(T/300)^{-0.74}$ & \citet{Hollenbach2012} \\
H$_3$O$^+$ + e$^-$ $\rightarrow$ O + H$_2$ + H                             & $7.40 \times 10^{-9}(T/300)^{-0.74}$ & \citet{Hollenbach2012} \\
OH$^+$ + e$^-$ $\rightarrow$ O + H                                          & $3.60 \times 10^{-8}(T/300)^{-0.50}$ & \citet{Novotny2019} \\
H$_2$O$^+$ + e$^-$ $\rightarrow$ O + H$_2$                                  & $3.90 \times 10^{-8}(T/300)^{-0.50}$ & \citet{Rosen2000} \\
H$_2$O$^+$ + e$^-$ $\rightarrow$ O + H + H                                  & $3.05 \times 10^{-7}(T/300)^{-0.50}$ & \citet{Rosen2000} \\
H$_2$O$^+$ + e$^-$ $\rightarrow$ OH + H                                     & $8.60 \times 10^{-8}(T/300)^{-0.50}$ & \citet{Rosen2000} \\
H$_2$O$_2^+$ + e$^-$ $\rightarrow$ HO$_2$ + H                              & $3.00 \times 10^{-7}(T/300)^{-0.50}$ & \citet{mcelroy_umist_2013} \\
HO$_2^+$ + e$^-$ $\rightarrow$ O$_2$ + H                                    & $3.20 \times 10^{-7}(T/300)^{-0.50}$ & \citet{PrasadHuntress1980} \\
O$_2^+$ + e$^-$ $\rightarrow$ O + O                                          & $1.95 \times 10^{-7}(T/300)^{-0.70}$ & \citet{mcelroy_umist_2013} \\
\hline
\multicolumn{3}{l}{\textit{Neutral thermal reactions} (cm$^3$~s$^{-1}$)} \\
\hline
H$_2$ + OH $\rightarrow$ H$_2$O + H                                         & $1.56 \times 10^{-12}(T/300)^{1.60}\exp(-1660/T)$ & \citet{baulch_evaluated_2005} \\
H$_2$ + O $\rightarrow$ OH + H                                               & $3.49 \times 10^{-13}(T/300)^{2.67}\exp(-3162/T)$ & \citet{baulch_evaluated_2005} \\
OH + H $\rightarrow$ H$_2$ + O                                               & $5.40 \times 10^{-14}(T/300)^{2.97}\exp(-1766/T)$ & \citet{baulch_evaluated_2005} \\
H + H$_2$O $\rightarrow$ OH + H$_2$                                         & $6.90 \times 10^{-12}(T/300)^{1.60}\exp(-9720/T)$ & \citet{baulch_evaluated_1992} \\
O + H$_2$O $\rightarrow$ OH + OH                                             & $1.85 \times 10^{-11}(T/300)^{0.95}\exp(-8571/T)$ & \citet{lifshitz_rate_1991} \\
H$_2$ + H$_2$O $\rightarrow$ OH + H$_2$ + H                                 & $5.80 \times 10^{-9}\exp(-52900/T)$ & \citet{Millar_2024} \\
H + H$_2$O $\rightarrow$ OH + H + H                                          & $5.80 \times 10^{-9}\exp(-52900/T)$ & \citet{Millar_2024} \\
H + OH $\rightarrow$ O + H + H                                               & $6.00 \times 10^{-9}\exp(-50900/T)$ & \citet{Millar_2024} \\
H + O$_2$ $\rightarrow$ O + OH                                               & $1.62 \times 10^{-10}\exp(-7470/T)$ & \citet{baulch_evaluated_1994} \\
H$_2$ + O$_2$ $\rightarrow$ O + O + H$_2$                                   & $6.00 \times 10^{-9}\exp(-52300/T)$ & \citet{Millar_2024} \\
H$_2$ + O$_2$ $\rightarrow$ HO$_2$ + H                                      & $2.40 \times 10^{-10}\exp(-28500/T)$ & \citet{tsang_chemical_1986} \\
H$_2$ + O$_2$ $\rightarrow$ OH + OH                                          & $2.82 \times 10^{-11}\exp(-24200/T)$ & \citet{jachimowski_shock-tube_1971} \\
OH + HO$_2$ $\rightarrow$ O$_2$ + H$_2$O                                    & $8.58 \times 10^{-11}(T/300)^{-0.56}\exp(-14.80/T)$ & \citet{rollig_refit_2011} \\
H + HO$_2$ $\rightarrow$ OH + OH                                             & $2.81 \times 10^{-10}\exp(-440/T)$ & \citet{baulch_evaluated_2005} \\
H + HO$_2$ $\rightarrow$ H$_2$ + O$_2$                                      & $7.11 \times 10^{-11}\exp(-710/T)$ & \citet{baulch_evaluated_2005} \\
O + HO$_2$ $\rightarrow$ O$_2$ + OH                                          & $5.76 \times 10^{-11}(T/300)^{-0.30}\exp(-7.50/T)$ & \citet{rollig_refit_2011} \\
H + HO$_2$ $\rightarrow$ O + H$_2$O                                         & $5.00 \times 10^{-11}\exp(-866/T)$ & \citet{baulch_evaluated_2005} \\
O + OH $\rightarrow$ O$_2$ + H                                               & $3.69 \times 10^{-11}(T/300)^{-0.27}\exp(-12.90/T)$ & \citet{wakelam_kinetic_2012} \\
H + O$_2$ $\rightarrow$ O + O + H                                            & $6.00 \times 10^{-9}\exp(-52300/T)$ & \citet{Millar_2024} \\
H$_2$O + HO$_2$ $\rightarrow$ H$_2$O$_2$ + OH                              & $4.65 \times 10^{-11}\exp(-16500/T)$ & \citet{lloyd_evaluated_1974} \\
OH + H$_2$O$_2$ $\rightarrow$ HO$_2$ + H$_2$O                              & $2.91 \times 10^{-12}\exp(-160/T)$ & \citet{tsang_chemical_1986} \\
H + H$_2$O$_2$ $\rightarrow$ H$_2$O + OH                                    & $1.70 \times 10^{-11}\exp(-1800/T)$ & \citet{baulch_evaluated_1992} \\
H + H$_2$O$_2$ $\rightarrow$ HO$_2$ + H$_2$                                & $8.00 \times 10^{-11}\exp(-4000/T)$ & \citet{tsang_chemical_1986} \\
O + H$_2$O$_2$ $\rightarrow$ HO$_2$ + OH                                    & $7.55 \times 10^{-14}(T/300)^{3.40}\exp(-1183/T)$ & \citet{yang_statistical_2021} \\
HO$_2$ + H$_2$O$_2$ $\rightarrow$ OH + H$_2$O + O$_2$                      & $1.00 \times 10^{-13}$ & \citet{vardanyan_kinetics_1974} \\
HO$_2$ + HO$_2$ $\rightarrow$ O$_2$ + H$_2$O$_2$                           & $7.01 \times 10^{-10}\exp(-6031/T)$ & \citet{baulch_evaluated_1992} \\
H$_2$ + OH $\rightarrow$ O + H$_2$ + H                                       & $6.00 \times 10^{-9}\exp(-50900/T)$ & \citet{Millar_2024} \\
H$_2$ + H$_2$ $\rightarrow$ H$_2$ + H + H                                   & $1.00 \times 10^{-8}\exp(-84100/T)$ & \citet{Millar_2024} \\
H + H$_2$ $\rightarrow$ H + H + H                                            & $4.67 \times 10^{-7}(T/300)^{-1.00}\exp(-55000/T)$ & \citet{Millar_2024} \\
H$_2$ + He $\rightarrow$ H + H + He                                          & $1.00 \times 10^{-11}\exp(-52000/T)$ & \citet{Harada2010} \\
\hline
\multicolumn{3}{l}{\textcolor{black}{\textit{Radiative association} (cm$^3$~s$^{-1}$)}} \\
\hline
\textcolor{black}{H + H$^+$ $\rightarrow$ H$_2^+$ + $h\nu$}      & \textcolor{black}{$1.15 \times 10^{-18}(T/300)^{1.49}\exp(-228/T)$} & \textcolor{black}{\citet{stancil_radiative_1993}} \\
\textcolor{black}{H + O $\rightarrow$ OH + $h\nu$}                & \textcolor{black}{$9.90 \times 10^{-19}(T/300)^{-0.38}$} & \textcolor{black}{\citet{Elitzur_1978}} \\
\textcolor{black}{O + O $\rightarrow$ O$_2$ + $h\nu$}             & \textcolor{black}{$4.90 \times 10^{-20}(T/300)^{1.58}$} & \textcolor{black}{\citet{PrasadHuntress1980}} \\
\textcolor{black}{OH + OH $\rightarrow$ H$_2$O$_2$ + $h\nu$}      & \textcolor{black}{$1.00 \times 10^{-18}(T/300)^{-2.00}$} & \textcolor{black}{\citet{wakelam_kinetic_2012}} \\
\hline
\multicolumn{3}{l}{\textcolor{black}{\textit{Termolecular reactions} (cm$^6$~s$^{-1}$)}} \\
\hline
\textcolor{black}{H + O$_2$ + M $\rightarrow$ HO$_2$ + M}         & \textcolor{black}{$5.71 \times 10^{-32}(T/300)^{-1.60}$} & \textcolor{black}{\citet{demore_nasa_nodate}} \\
\textcolor{black}{H + OH + M $\rightarrow$ H$_2$O + M}            & \textcolor{black}{$3.26 \times 10^{-30}(T/300)^{-3.06}\exp(-796/T)$} & \textcolor{black}{\citet{yang_statistical_2021}} \\
\textcolor{black}{O + O + M $\rightarrow$ O$_2$ + M}              & \textcolor{black}{$5.21 \times 10^{-35}\exp(900/T)$} & \textcolor{black}{\citet{tsang_chemical_1986}} \\
\textcolor{black}{H + O + M $\rightarrow$ OH + M}                 & \textcolor{black}{$4.36 \times 10^{-32}(T/300)^{-1.00}$} & \textcolor{black}{\citet{tsang_chemical_1986}} \\
\textcolor{black}{OH + OH + M $\rightarrow$ H$_2$O$_2$ + M}       & \textcolor{black}{$6.90 \times 10^{-31}(T/300)^{-1.00}$} & \textcolor{black}{\citet{burkholder_jpl_2019}} \\
\hline
\end{longtable}

\section{Infrared cooling rates} \label{app:cooling}
\begin{figure*}[!htb]
    \centering
    \includegraphics[width=0.45\textwidth]{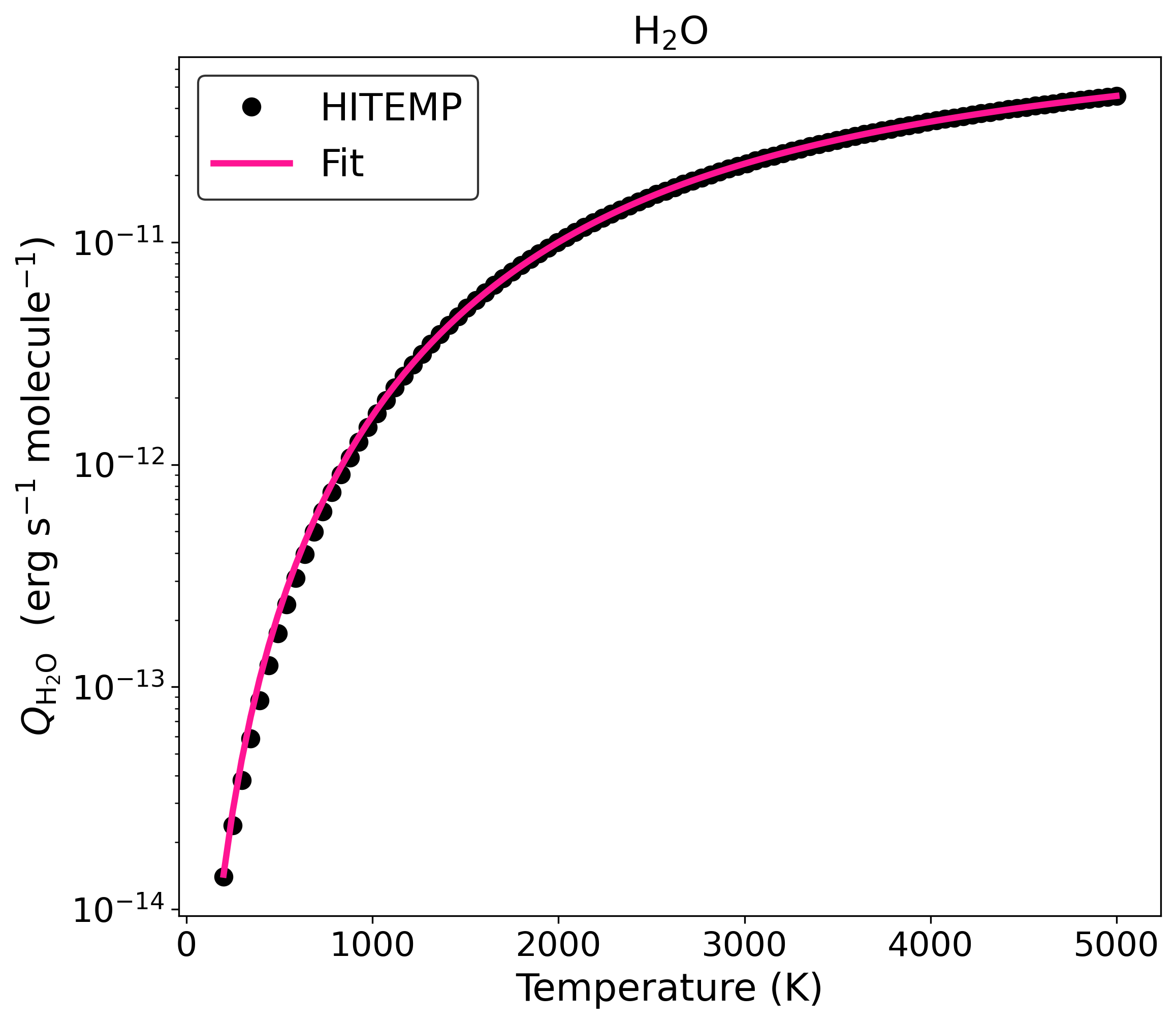}
    \includegraphics[width=0.45\textwidth]{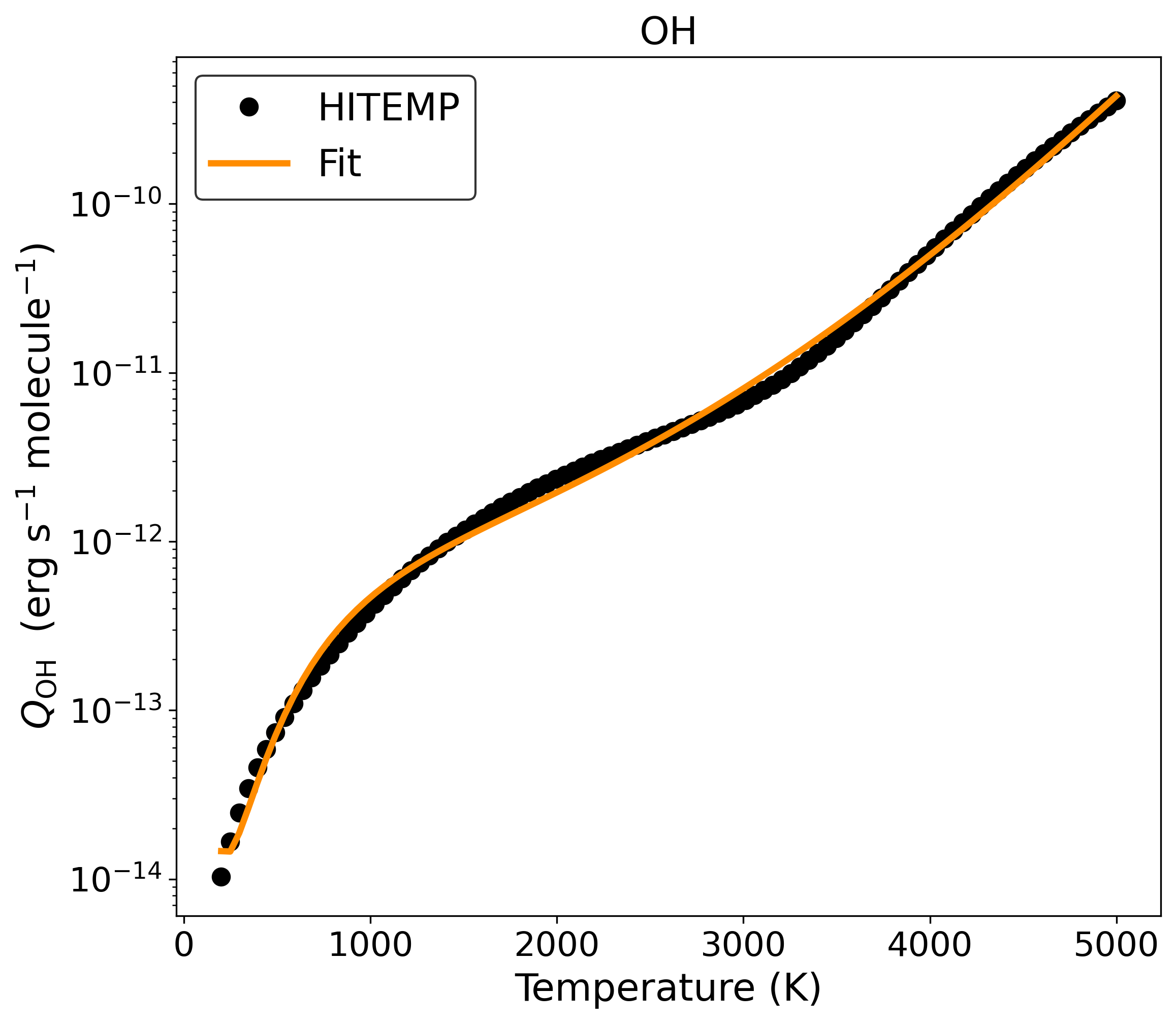}
    \includegraphics[width=0.45\textwidth]{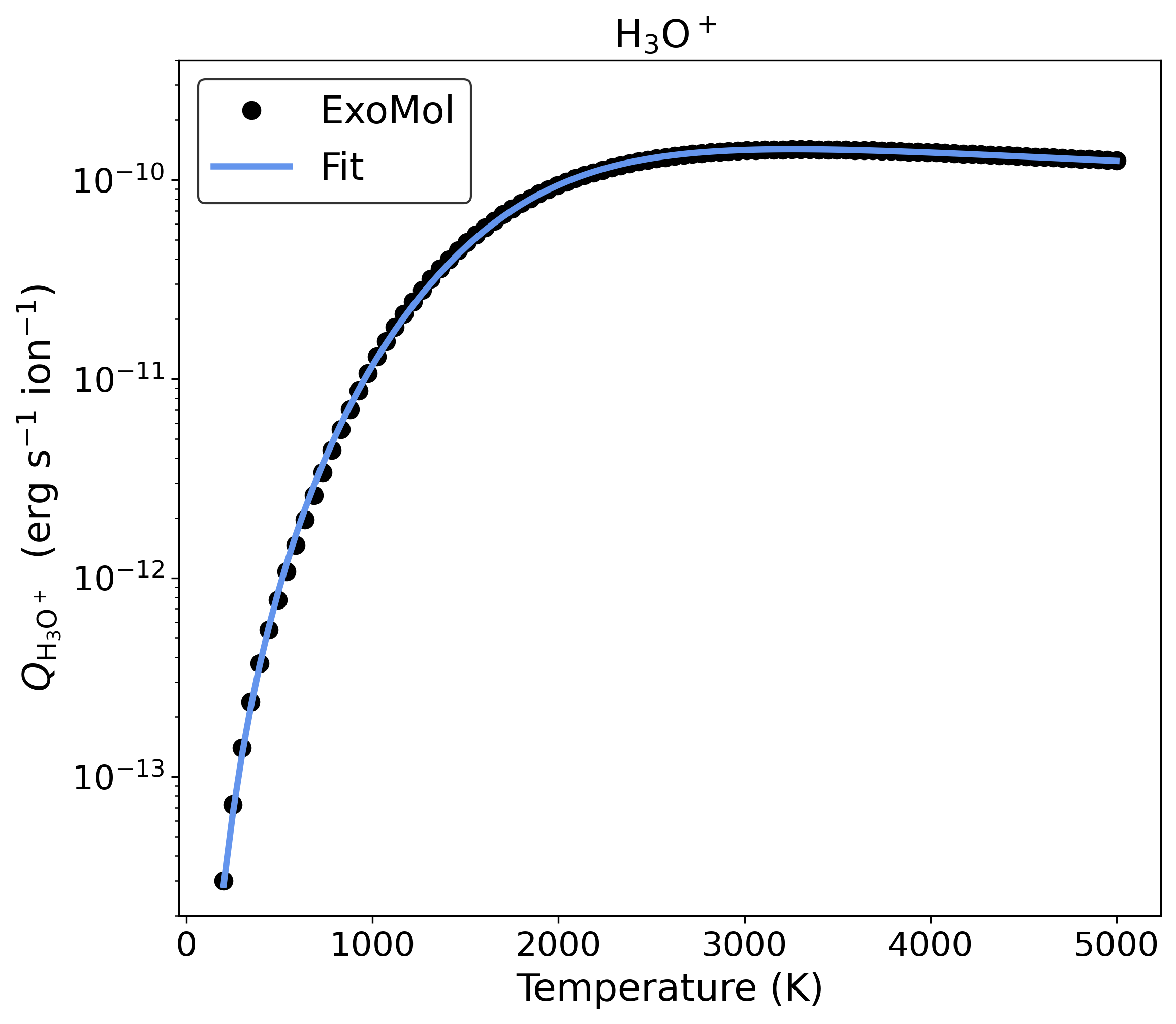}
    \includegraphics[width=0.45\textwidth]{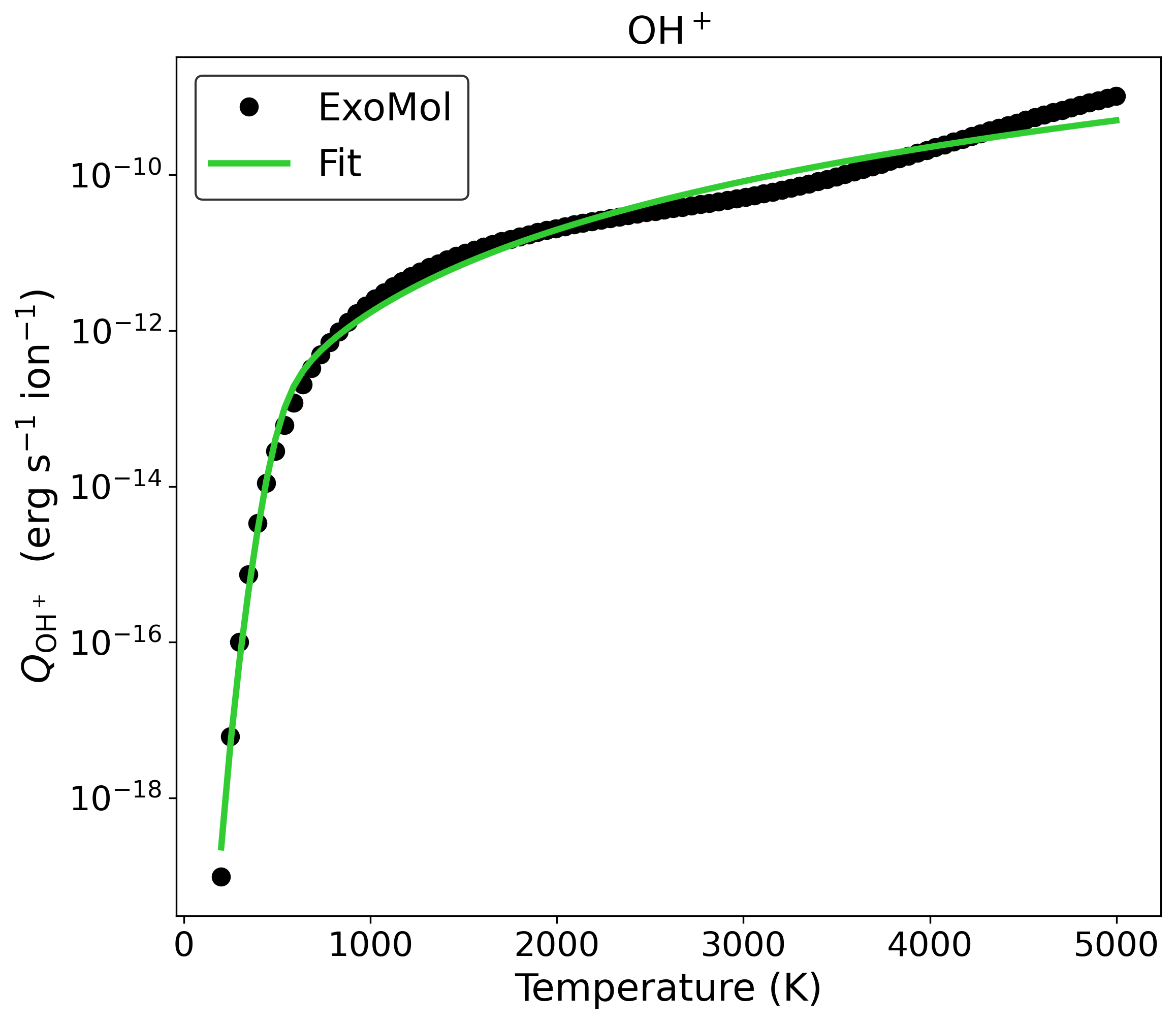}
    \caption{LTE infrared cooling rates $\Lambda(T)$ per molecule (or ion) as a function of temperature for the four molecular coolants included in Model~3. Points show values computed directly from the line lists, HITEMP \citep{Rothman_2010} for H$_2$O and OH and ExoMol \citep{tennyson_exomol_2016} for H$_3$O$^+$ and OH$^+$. Solid lines show the fits $\Lambda(T) = aT^b/(1 + cT^d)$ (Table~\ref{tab:cooling}). All four species are computed in the optically thin, total escape to space limit.}
    \label{fig:cooling_rates}
\end{figure*}

\textcolor{black}{Figure~\ref{fig:cooling_rates} shows the LTE cooling rates per molecule (or ion) computed from the line lists, together with the fits of Table~\ref{tab:cooling} used in the escape model (Sect.~\ref{sec:h2ocooling}).}

\end{appendix}

\end{document}